\documentclass[aps,prd,12pt,preprint,superscriptaddress,preprintnumbers,nofootinbib,floatfix,longbibliography]{revtex4-1}

\usepackage[T1]{fontenc}
\usepackage[utf8]{inputenc}
\usepackage[english]{babel}
\usepackage{amsmath,amsthm,amssymb,amsfonts,mathrsfs,amsbsy,bm}
\usepackage{mathtools}
\usepackage{comment}
\usepackage{tensor}
\usepackage{slashed}
\usepackage{tikz}
\usepackage{esint}
\usepackage[a4paper,margin=1.5cm]{geometry}
\usepackage{cancel}
\usepackage{graphicx}
\usepackage{multirow}
\usepackage{booktabs}
\usepackage{xcolor}
\usepackage{placeins}
\colorlet{BLUE}{blue}
\usetikzlibrary{quotes,angles,arrows,decorations.markings,decorations.pathmorphing,arrows.meta,patterns}
\usepackage{hyperref}
\hypersetup{colorlinks=true,breaklinks=true,citecolor=blue,linkcolor=[rgb]{0,0.5,0.9},urlcolor=blue,pdftitle={Exact halo black holes in bumblebee gravity},pdfauthor={A. A. Araujo Filho}}
\graphicspath{{figures/}}

\newcommand{\be}{\begin{equation}}
\newcommand{\ee}{\end{equation}}
\newcommand{\Be}{\begin{eqnarray}}
\newcommand{\Ee}{\end{eqnarray}}

\newcommand{\mincir}{\raise-3.truept\hbox{\rlap{\hbox{$\sim$}}\raise4.truept\hbox{$<$}\ }}
\newcommand{\magcir}{\raise-3.truept\hbox{\rlap{\hbox{$\sim$}}\raise4.truept\hbox{$>$}\ }}

\providecommand{\U}[1]{}
\newcommand{\dd}{\mathrm{d}}

\newcommand{\ie}{\begin{equation}}
\newcommand{\fe}{\end{equation}}
\newcommand{\se}{\begin{eqnarray}}
\newcommand{\ff}{\end{eqnarray}}

\providecommand{\doi}[1]{\href{https://doi.org/#1}{\nolinkurl{#1}}}

\begin{document}
\emergencystretch=4em

\title{Exact halo black holes in bumblebee gravity}

\author{A. A. Ara\'{u}jo Filho}
\email{dilto@fisica.ufc.br}
\affiliation{Departamento de F\'isica, Universidade Federal da Para\'iba, Caixa Postal 5008, 58051--970, Jo\~ao Pessoa, Para\'iba, Brazil.}
\affiliation{Departamento de F\'isica, Universidade Federal de Campina Grande, Caixa Postal 10071, 58429--900 Campina Grande, Para\'iba, Brazil.}
\affiliation{Center for Theoretical Physics, Khazar University, 41 Mehseti Street, Baku, AZ-1096, Azerbaijan.}
\date{\today}

\begin{abstract}
We obtain exact static and spherically symmetric black hole solutions with dark matter halos in metric bumblebee gravity. For the nonminimal coupling $\xi=\kappa/2$, where $\kappa=8\pi$, a first integral of the bumblebee equation allows us to determine the metric and the vector field for prescribed boundary data, density and radial pressure. For halos of particles on stable circular geodesics, we derive nine solutions admitting spacelike, timelike and null vector configurations. We also obtain the nine line elements in closed form to first order in the halo density. At fixed central mass $M_0$, the event horizon and the photon sphere remain at $2M_0$ and $3M_0$, respectively. Nevertheless, the halo redshift lowers the Hawking temperature of minimally coupled test fields and increases the critical impact parameter. It turns out that both effects are reversed when we fix the mass inferred from distant circular orbits. We show how the subluminal motion of the particles fixes the sign of these corrections. Moreover, the product of the Hawking temperature and the critical impact parameter depends only on the asymptotic solid angle.
\end{abstract}

\maketitle
\begingroup
\linespread{1.23}\selectfont
\tableofcontents
\endgroup
\clearpage

%%%%%%%%%%%%%%%%%%%%%%%%%%%%%%%%%%%%%%%%%%%%%%%%%%%%%%%%%%%%%%%%%%%%%%%%%%%%%%%%%%%%%%%%%%%%%%%%%%%%%%%%%%%%%%%%%%%%%%%%%%%%%%%%%%%%%%%%%%%%%%%%%%%%%%%%%%%%%%%%%%%%%%%%%%%%%%%%%%%%%%%%%%%%%%%%%%%%%%%%%%%%%%%%%%%%%%%%%%%%%%%%%%%%%%%%%%%%%%%%%%%%%%%%%%%%%%%%%%%%%%%%%%%%%%%%%%%%%%%%%%%%%%%%%%%%%%%%%%%%%%%%%%%%%%%%%%%%%%%%%%%%%%%%%%%%%%%%%%%%%%%%%%%%%%%%%%%%%%%%%%%%%%%%%%%%%%%%%%%%%%%%%%%%%%%%%%%%%%%%%%%%%%%%%%%%%%%%%%%%%%%%%%%%%%%%%%%%%%%%%%%%%%%%%%%%%%%%%%%%%%%%%%%%%%%%%%%%%%%%%%%%%%%%%%%%%%%%%%%%%%%%%%%%%%%%%%%%%%%%%%%%%%%%

\section{Introduction}\label{sec:introduction}

Matter surrounding a black hole can lower its Hawking temperature through the gravitational redshift, even when the area of the event horizon remains unchanged \cite{Visser1992Halo}. Likewise, if the photon sphere lies in the vacuum region between the black hole and the inner edge of a dark matter halo, the redshift across the halo can increase the critical impact parameter for photon capture without displacing the photon sphere \cite{Cardoso2022,Maeda2025,ToshmatovRahimovStuchlik2026}.

The comparison with a black hole in vacuum depends on which mass we keep fixed. Indeed, the mass $m_t$ inferred from circular orbits outside a finite spherical halo includes the contribution of the halo, whereas the inner vacuum is characterized by the central mass $M_0$. This distinction is particularly relevant when comparing stellar orbits with the angular size of the shadow \cite{GRAVITY2020,EHT2019M87,EHT2022SgrA}. For a Hernquist halo, Sadeghi et al.~\cite{SadeghiFirouzjaeeFakhry2026} showed how the bounds on the halo parameters depend on whether the observed mass is attributed to the black hole or to the system as a whole.

In general relativity (GR), Xu et al.~\cite{Xu2018} reconstructed black hole geometries from galactic rotation curves. Cardoso et al.~\cite{Cardoso2022} obtained an exact solution supported by anisotropic matter, and Konoplya and Zhidenko~\cite{KonoplyaZhidenko2022} considered several galactic profiles. In addition, Figueiredo et al.~\cite{Figueiredo2023} studied light propagation and gravitational radiation for black holes surrounded by more general distributions of matter. The influence of the environment on the gravitational waveform \cite{BarausseCardosoPani2014,Eda2013,Kavanagh2020,CardosoEMRI2022,ZhaoDaiGong2025} is also relevant to tests of GR with gravitational waves \cite{LIGO2016,LVK2026GWTC5}.

The density alone does not determine both metric coefficients \cite{CastilloAlarcon2026,Pantig2026Halo}. In Einstein's model \cite{Einstein1939Halo,BohmerHarko2007,Maeda2025}, particles moving along circular geodesics give rise to a tangential pressure, while the radial pressure $p_r$ vanishes. More general orbits can also contribute to the radial stress \cite{XiongLi2026}. In contrast, a constant product of the temporal and radial metric coefficients in areal coordinates implies $p_r=-\rho$ in GR, where $\rho$ is the energy density \cite{KonoplyaZhidenkoRegular2026,Bolokhov2026}. In other words, two halos with the same density can give rise to different redshifts. This dependence on the stresses enters our comparison with the Hernquist geometries used in studies of thermodynamics, gravitational lensing, particle creation, absorption and scattering \cite{Jha2025,Heidari2026}.

Besides the stresses, the inner boundary of the halo influences photon capture. The growth of the black hole can itself modify the density near the inner edge \cite{GondoloSilk1999,Sadeghian2013,YuWang2025}. For sufficiently compact distributions, additional circular null orbits may appear \cite{Fonseca2026}. The location of the inner edge has been investigated in connection with the energy conditions and the depletion of the halo \cite{ShenWangYin2025,HassanabadiZare2026}. More recently, Toshmatov et al.~\cite{ToshmatovRahimovStuchlik2026} obtained an exact solution for a Hernquist--type halo with an inner edge and examined the dependence of the shadow on the position of the observer.

In bumblebee gravity, the curvature sourced by matter enters the vector field equation \cite{BluhmKostelecky2005,BluhmFungKostelecky2008}. The vacuum expectation value of the vector selects a preferred local direction, giving rise to spontaneous Lorentz violation (LV) \cite{KosteleckySamuel1989,Kostelecky2004}. The effects of LV on weak gravitational fields, graviton propagation and radiation have been investigated in Refs.~\cite{BaileyKostelecky2006,MalufGraviton2014,AmariloAraujoWaves2024}. For experimental constraints, see Refs.~\cite{KosteleckyRussell2011,GW170817Speed2017}.

In the static solution of Casana et al.~\cite{Casana2018}, a purely radial spacelike field modifies the radial metric coefficient. Cosmological and noncommutative extensions were subsequently considered in Refs.~\cite{MalufNeves2021,AraujoFilho:2025rvn}. For a nonvanishing temporal component, the vector can be timelike, spacelike or null \cite{LiZhu2026,Liu2026}. Even a null field can modify the asymptotic geometry \cite{AraujoAspects2026}. Zhu and Li~\cite{ZhuLi2026} classified the static spherical vacuum solutions for the three choices of the norm. In the metric--affine formulation, the connection is varied independently \cite{AraujoMetricAffine2023,AraujoFilho:2024ykw}. Applications include light propagation, scattering, gravitational waves, evaporation and neutrino motion \cite{AraujoTraces2024,HeidariScattering2024,AraujoWaves2026,AraujoEvaporation2025,ShiAraujoNeutrinos2025}.

In the metric formulation, Capozziello et al.~\cite{Capozziello2023,Capozziello2025} studied dark matter spikes around static and rotating black holes. Yu and Wang~\cite{YuWang2025} examined how the distribution of dark matter changes as the black hole grows. Conversely, the response of the bumblebee field to orbiting particles and nonlinear electromagnetic fields has been investigated in Refs.~\cite{AraujoNeutralRadiation2026,AraujoBornInfeld2026}. In a related theory, Fernandes and Cardoso~\cite{FernandesCardoso2026} showed that a vector coupled to the Einstein tensor can reproduce the dynamics of particles on circular geodesics.

In the present work, we consider a finite halo of particles minimally coupled to the metric. The particles and the bumblebee field are independent sources. Since a vector configuration that solves the vacuum equations need not satisfy the bumblebee equation inside the halo, we determine the metric and the vector field simultaneously, subject to the norm constraint. We choose the nonminimal coupling $\xi=\kappa/2$, with $\kappa=8\pi$ in geometrized units, for which a first integral relates the temporal component of the vector to the redshift. In this manner, we can integrate the field equations for a prescribed density and radial pressure. For the halo solutions, the signed norm $s$ of the vector satisfies $1+\xi s>0$, excluding the degenerate vacuum case discussed by Zhu and Li~\cite{ZhuLi2026}. For particles on stable circular geodesics, we can separate the effect of the redshift from that of the mass contributed by the halo. At fixed $M_0$, the halo lowers the Hawking temperature and increases the critical impact parameter. On the other hand, at fixed $m_t$, the central mass decreases as we add matter to the halo. It turns out that the redshift compensates only part of this decrease, since the particles move with subluminal velocities. In this case, the temperature increases and the critical impact parameter decreases, independently of the density profile. Moreover, we investigate to what extent a rescaling of the density in GR can reproduce the effects of LV.

The paper is organized as follows. In Secs.~\ref{sec:theory} and~\ref{sec:exact}, we derive and integrate the field equations. In Sec.~\ref{sec:profiles}, we present the nine exact solutions for spacelike, timelike and null configurations. Sections~\ref{sec:matching} and~\ref{sec:effects} address the matching conditions, the event horizon, the Hawking temperature and photon capture. In Sec.~\ref{sec:weakhalo}, we obtain the nine line elements in closed form to first order in the halo density and compare their predictions with the exact results. In Sec.~\ref{sec:literature}, we recover the GR limit of each solution and compare our results with the literature. Section~\ref{sec:conclusion} contains our conclusions.
%%%%%%%%%%%%%%%%%%%%%%%%%%%%%%%%%%%%%%%%%%%%%%%%%%%%%%%%%%%%%%%%%%%%%%%%%%%%%%%%%%%%%%%%%%%%%%%%%%%%%%%%%%%%%%%%%%%%%%%%%%%%%%%%%%%%%%%%%%%%%%%%%%%%%%%%%%%%%%%%%%%%%%%%%%%%%%%%%%%%%%%%%%%%%%%%%%%%%%%%%%%%%%%%%%%%%%%%%%%%%%%%%%%%%%%%%%%%%%%%%%%%%%%%%%%%%%%%%%%%%%%%%%%%%%%%%%%%%%%%%%%%%%%%%%%%%%%%%%%%%%%%%%%%%%%%%%%%%%%%%%%%%%%%%%%%%%%%%%%%%%%%%%%%%%%%%%%%%%%%%%%%%%%%%

\section{Bumblebee gravity in the presence of matter}\label{sec:theory}

\subsection{Action and field equations}

We adopt the signature $(-,+,+,+)$ and work in units $G=c=\hbar=k_B=1$, with $\kappa=8\pi$. We write the bumblebee one-form as $\boldsymbol{b}=b_\mu\dd x^\mu$ and its field strength as $f_{\mu\nu}=\partial_\mu b_\nu-\partial_\nu b_\mu$. The action reads
\begin{equation}
 S=\int \dd^4x\,\sqrt{-g}\left[\frac{R+\xi b^\mu b^\nu R_{\mu\nu}}{2\kappa}
 -\frac14 f_{\mu\nu}f^{\mu\nu}-V(X)+\mathscr L_{\rm h}\right],
 \label{eq:action}
\end{equation}
where $g=\det(g_{\mu\nu})$, $\xi$ is the nonminimal coupling and $\mathscr L_{\rm h}$ is the matter Lagrangian. The covariant derivative $\nabla$ is associated with the Levi--Civita connection. We define the curvature tensor by $[\nabla_\alpha,\nabla_\beta]v^\mu=R^\mu{}_{\nu\alpha\beta}v^\nu$ and use the contractions $R_{\mu\nu}=R^\alpha{}_{\mu\alpha\nu}$ and $R=g^{\mu\nu}R_{\mu\nu}$.

The potential depends on $X=b^\mu b_\mu-s$, where $s$ is the prescribed signed norm. For a spacelike field we take $s=b^2$ and for a timelike field $s=-b^2$, with $b>0$ in both cases. A null field has $s=0$. For the solutions with matter we choose $V(X)=\lambda(x)X/2$ and vary the metric $g_{\mu\nu}$, the covector $b_\mu$ and the Lagrange multiplier $\lambda$ independently.

Variation with respect to $\lambda$ gives $X=0$. Writing $V_X=\partial V/\partial X$, we see that $V$ vanishes on the constraint surface, whereas $2V_X=\lambda$ need not vanish. For a smooth potential normalized to vanish at its minimum, we have $V=V_X=0$ there \cite{BluhmFungKostelecky2008,LiLu2026}. Variation with respect to $b_\nu$ gives
\begin{equation}
 \mathcal V^\nu\equiv\nabla_\mu f^{\mu\nu}+\frac{\xi}{\kappa}b^\mu R_\mu{}^\nu-\lambda b^\nu=0.
 \label{eq:vector}
\end{equation}
The metric equation, written before imposing $X=0$, reads
\begin{equation}
 \mathcal E_{\mu\nu}\equiv G_{\mu\nu}-\kappa T^{\rm h}_{\mu\nu}-\kappa T^f_{\mu\nu}
 -\xi K_{\mu\nu}-\kappa\lambda b_\mu b_\nu+\frac{\kappa\lambda X}{2}g_{\mu\nu}=0,
 \label{eq:metric}
\end{equation}
where $G_{\mu\nu}=R_{\mu\nu}-g_{\mu\nu}R/2$ is the Einstein tensor. The matter part $S_{\rm h}$ of Eq.~\eqref{eq:action} gives $T^{\rm h}_{\mu\nu}=-(2/\sqrt{-g})\,\delta S_{\rm h}/\delta g^{\mu\nu}$. The kinetic term contributes $T^f_{\mu\nu}=f_{\mu\alpha}f_\nu{}^\alpha-\tfrac14g_{\mu\nu}f_{\alpha\beta}f^{\alpha\beta}$, while the nonminimal coupling gives
\begin{equation}
\begin{aligned}
K_{\mu\nu}={}&\frac12g_{\mu\nu}b^\alpha b^\beta R_{\alpha\beta}-b_\mu b^\alpha R_{\alpha\nu}-b_\nu b^\alpha R_{\alpha\mu}\\
&+\frac12\nabla_\alpha\nabla_\mu(b^\alpha b_\nu)+\frac12\nabla_\alpha\nabla_\nu(b^\alpha b_\mu)\\
 &-\frac12\nabla^\alpha\nabla_\alpha(b_\mu b_\nu)-\frac12g_{\mu\nu}\nabla_\alpha\nabla_\beta(b^\alpha b^\beta).
\end{aligned}\label{eq:K}
\end{equation}
For a smooth potential, the last two terms of Eq.~\eqref{eq:metric} become $-2\kappa V_Xb_\mu b_\nu+\kappa Vg_{\mu\nu}$, and $\lambda$ in Eq.~\eqref{eq:vector} becomes $2V_X$. Substituting $X=0$ directly into the action would remove the contribution of the multiplier to both field equations \cite{Casana2018,MalufNeves2021,LiLu2026}.
%%%%%%%%%%%%%%%%%%%%%%%%%%%%%%%%%%%%%%%%%%%%%%%%%%%%%%%%%%%%%%%%%%%%%%%%%%%%%%%%%%%%%%%%%%%%%%%%%%%%%%%%%%%%%%%%%%%%%%%%%%%%%%%%%%%%%%%%%%%%%%%%%%%%%%%%%%%%%%%%%%%%%%%%%%%%%%%%%%%%%%%%%%%%%%%%%%%%%%%%%%%%%%%%%%%%%%%%%%%%%%%%%%%%%%%%%%%%%%%%%%%%%%%%%%%%%%%%%%%%%%%%%%%%%%%%%%%%%%%%%%%%%%%%%%%%%%%%%%%%%%%%%%%%%%%%%%%%%%%%%%%%%%%%%%%%%%%%%%%%%%%%%%%%%%%%%%%%%%%%%%%%%%%%%

\subsection{Spherical symmetry and circular motion}\label{sec:AB}

For a static and spherically symmetric spacetime, we write the line element in terms of the areal radius $r$ as
\begin{equation}
 \dd s^2=-A(r)\dd t^2+B(r)\dd r^2+r^2\dd\Omega^2,
 \label{eq:AB}
\end{equation}
where $\dd\Omega^2=\dd\theta^2+\sin^2\theta\,\dd\phi^2$ is the line element of the unit two-sphere. We call $A=-g_{tt}$ the lapse function and keep it independent of $B=g_{rr}$. A static clock measures the proper time $\dd\tau=\sqrt A\,\dd t$. A prime denotes differentiation with respect to $r$, unless the argument is specified otherwise.

Spherical symmetry allows the one-form $\boldsymbol{b}=U(r)\dd t+W(r)\dd r$, with $U=b_t$ and $W=b_r$. We refer to a field with both $U$ and $W$ nonzero as a mixed configuration. In a static region with $A,B>0$, the norm constraint gives
\begin{equation}
 W=\sigma_b\sqrt{\frac BA}\sqrt{U^2+sA},
 \label{eq:W}
\end{equation}
where the reality of the field demands $U^2+sA\geq0$. Wherever the square root is nonzero, $\sigma_b=\pm1$ selects the radial sign. Regularity at the future horizon will fix this sign.

Let $\rho$, $p_r$ and $p_t$ be the energy density, radial pressure and tangential pressure measured in the local static frame. The minimally coupled matter tensor is $(T^{\rm h})^\mu{}_\nu=\mathrm{diag}(-\rho,p_r,p_t,p_t)$. Its conservation gives
\begin{equation}
 p_r'+\frac{A'}{2A}(\rho+p_r)+\frac{2}{r}(p_r-p_t)=0.
 \label{eq:conserve}
\end{equation}
For the particle halos we adopt Einstein's model \cite{Einstein1939Halo,BohmerHarko2007,Maeda2025}. The particles follow circular geodesics, so that $p_r=0$. An isotropic distribution of orbital planes with equal populations in opposite senses of rotation gives zero total angular momentum. The radial geodesic equation yields the squared speed $v_{\rm circ}^2=rA'/(2A)$ measured by a static observer. For timelike circular motion we take $0<v_{\rm circ}^2<1$. Substitution into Eq.~\eqref{eq:conserve} gives
\begin{equation}
 p_t=\frac{\rho rA'}{4A}=\frac{\rho v_{\rm circ}^2}{2}.
 \label{eq:clusterstress}
\end{equation}
The factor $1/2$ arises from averaging over the two tangential directions. Throughout this work the profiles specify the total energy density in the static frame. To obtain this quantity from a rest mass density inferred from a distribution function, one must include the kinetic contribution \cite{Sadeghian2013,XiongLi2026,YuWang2025}.

%%%%%%%%%%%%%%%%%%%%%%%%%%%%%%%%%%%%%%%%%%%%%%%%%%%%%%%%%%%%%%%%%%%%%%%%%%%%%%%%%%%%%%%%%%%%%%%%%%%%%%%%%%%%%%%%%%%%%%%%%%%%%%%%%%%%%%%%%%%%%%%%%%%%%%%%%%%%%%%%%%%%%%%%%%%%%%%%%%%%%%%%%%%%%%%%%%%%%%%%%%%%%%%%%%%%%%%%%%%%%%%%%%%%%%%%%%%%%%%%%%%%%%%%%%%%%%%%%%%%%%%%%%%%%%%%%%%%%%%%%%%%%%%%%%%%%%%%%%%%%%%%%%%%%%%%%%%%%%%%%%%%%%%%%%%%%%%%%%%%%%%%%%%%%%%%%%%%%%%%%%%%%%%%%

\subsection{Independent radial equations}

We introduce $\mathcal L=1+\xi s$ and the logarithmic derivative $\Pi=A'/A+B'/B$ of the metric product $AB$. The radial component of the Ricci tensor is
\begin{equation}
 R_{rr}=-\frac{A''}{2A}+\frac{(A')^2}{4A^2}+\frac{A'B'}{4AB}+\frac{B'}{rB}.
 \label{eq:Ricci}
\end{equation}
On any interval where $W\ne0$, the radial component of Eq.~\eqref{eq:vector} fixes $\lambda$. Using $R^t{}_t-R^r{}_r=-\Pi/(rB)$ to eliminate the multiplier from the temporal component, we obtain
\begin{equation}
\begin{aligned}
 \lambda&=\frac{\xi R_{rr}}{\kappa B},\\
 0&=U''+\left(\frac2r-\frac\Pi2\right)U'-\frac{\xi\Pi}{\kappa r}U.
\end{aligned}\label{eq:reducedvector}
\end{equation}
The off-diagonal metric equation is automatically satisfied since $\mathcal E_{tr}=\kappa B U\mathcal V^r$. Combining the temporal and radial metric equations, we find
\begin{equation}
 \frac{\mathcal L}{rB}\Pi=\kappa(\rho+p_r).
 \label{eq:product}
\end{equation}
The radial equation itself reads
\begin{equation}
 \mathcal L(A+rA')+\xi(U^2+2rUU')+\frac{\kappa r^2}{2}(U')^2=AB(1+\kappa r^2p_r).
 \label{eq:radial}
\end{equation}
For $\mathcal L\ne0$, Eq.~\eqref{eq:product} shows that $p_r=-\rho$ gives a constant $AB$, whereas a particle halo with $p_r=0$ and $\rho>0$ makes $AB$ vary with radius. Once the vector and the two radial metric equations hold, the angular equation is equivalent to Eq.~\eqref{eq:conserve}.\footnote{We derived the radial field equations using xCoba, a package of the xAct suite. For related packages, see Refs.~\cite{MartinGarcia2008,Nutma2014}.} Appendix~\ref{app:fieldcheck} gives an independent derivation of this reduction.

%%%%%%%%%%%%%%%%%%%%%%%%%%%%%%%%%%%%%%%%%%%%%%%%%%%%%%%%%%%%%%%%%%%%%%%%%%%%%%%%%%%%%%%%%%%%%%%%%%%%%%%%%%%%%%%%%%%%%%%%%%%%%%%%%%%%%%%%%%%%%%%%%%%%%%%%%%%%%%%%%%%%%%%%%%%%%%%%%%%%%%%%%%%%%%%%%%%%%%%%%%%%%%%%%%%%%%%%%%%%%%%%%%%%%%%%%%%%%%%%%%%%%%%%%%%%%%%%%%%%%%%%%%%%%%%%%%%%%%%%%%%%%%%%%%%%%%%%%%%%%%%%%%%%%%%%%%%%%%%%%%%%%%%%%%%%%%%%%%%%%%%%%%%%%%%%%%%%%%%%%%%%%%%%%

\section{Exact integration in the presence of a halo}\label{sec:exact}

\subsection{First integral of the bumblebee equation}

Let us now set $\xi=\kappa/2$ and introduce $N=\sqrt{AB}$ and $Y=rU$. Since $\Pi=2N'/N$, the temporal equation in Eq.~\eqref{eq:reducedvector} reduces to $(Y'/N)'=0$. Its first integral is $Y'=j_b N$, where $j_b$ is a dimensionless integration constant. At this coupling the last two terms on the left-hand side of Eq.~\eqref{eq:radial} combine into a perfect square,
\begin{equation}
 \xi(U^2+2rUU')+\frac{\kappa r^2}{2}(U')^2
 =\frac{\kappa}{2}(Y')^2=\frac{\kappa j_b^2}{2}AB.
 \label{eq:firstint}
\end{equation}
The vector enters the radial equation only through $j_b$ and $AB$. For $\mathcal L>0$, let $f=\mathcal L/B$ and $\omega=1-\kappa j_b^2/2$. The radial equation and Eq.~\eqref{eq:product} give
\begin{equation}
\begin{aligned}
 \frac{A'}A&=\frac{\omega-f+\kappa r^2p_r}{rf},\\
 (rf)'&=\omega-\kappa r^2\rho.
\end{aligned}\label{eq:linearfirst}
\end{equation}
The second equation is linear in $rf$ and can be integrated for any prescribed density.

We normalize the Killing time by $A\to1$ and set $U\to q$ at infinity. In the exterior vacuum, $rf$ is linear in $r$ and $AB$ is constant. Let $C=B(\infty)$. The first integral gives $j_b=q/\sqrt C$. Moreover, $f\to\omega$ as $r\to\infty$, so that $\omega=\mathcal L/C$. It follows that
\begin{equation}
 C=\mathcal L+\frac{\kappa q^2}{2}.
 \label{eq:normalization}
\end{equation}
For later convenience, we define $\chi=C/\mathcal L$. Equation~\eqref{eq:product} excludes a nonempty particle halo at $\mathcal L=0$ in the sector with $W\ne0$. We discuss the exceptional vacuum solutions in Appendix~\ref{app:exceptional}.

%%%%%%%%%%%%%%%%%%%%%%%%%%%%%%%%%%%%%%%%%%%%%%%%%%%%%%%%%%%%%%%%%%%%%%%%%%%%%%%%%%%%%%%%%%%%%%%%%%%%%%%%%%%%%%%%%%%%%%%%%%%%%%%%%%%%%%%%%%%%%%%%%%%%%%%%%%%%%%%%%%%%%%%%%%%%%%%%%%%%%%%%%%%%%%%%%%%%%%%%%%%%%%%%%%%%%%%%%%%%%%%%%%%%%%%%%%%%%%%%%%%%%%%%%%%%%%%%%%%%%%%%%%%%%%%%%%%%%%%%%%%%%%%%%%%%%%%%%%%%%%%%%%%%%%%%%%%%%%%%%%%%%%%%%%%%%%%%%%%%%%%%%%%%%%%%%%%%%%%%%%%%%%%%%

\subsection{Metric, vector and stresses for prescribed density and radial pressure}

Let $R_0$ and $R_t$ denote the inner and outer areal radii of the material distribution, with $0<R_0<R_t$. The regions on either side are free of halo matter. Introducing $F=\chi f=C/B$ and $D=N/\sqrt C=\sqrt{AB/C}$, we can write the metric functions as $A=FD^2$ and $B=C/F$. We define the mass function $m(r)$ by $F(r)=1-2m(r)/r$ and denote the mass parameter of the inner vacuum by $M_0=m(R_0)>0$. The exterior mass is $m_t=m(R_t)$. For $R_0\leq r\leq R_t$, Eq.~\eqref{eq:linearfirst} gives
\begin{equation}
 m(r)=M_0+\frac{\kappa\chi}{2}\int_{R_0}^{r}y^2\rho(y)\,\dd y.
 \label{eq:massExact}
\end{equation}
Notice that the geometric mass $r(1-g^{rr})/2=r(1-F/C)/2$ differs from $m$ when $C\ne1$.

With $F$ known, we integrate the equation for $D$ subject to $D(R_t)=1$. The first integral of the vector equation now reads $(rU)'=qD$. Integrating from the outer edge, we obtain
\begin{equation}
\begin{aligned}
 D(r)&=\exp\!\left[-\frac{\kappa\chi}{2}\int_r^{R_t}\frac{y[\rho(y)+p_r(y)]}{F(y)}\,\dd y\right],\\
 U(r)&=q+\frac{Q_{\rm out}}{r}+\frac qr\int_r^{R_t}[1-D(y)]\,\dd y,
\end{aligned}\label{eq:masterexact}
\end{equation}
where $Q_{\rm out}$ is the coefficient of $1/r$ in the outer temporal field. In our units $b$, $q$, $U$, $W$, $\xi$ and $s$ are dimensionless, whereas $Q_{\rm out}$ has dimensions of length. The density, pressures and multiplier have dimensions of inverse length squared. Given the central mass, the density determines $m$ and $F$, while $\rho+p_r$ determines the redshift $D$ and, in turn, the temporal field $U$. The radial component $W$ follows from Eq.~\eqref{eq:W}.

The tangential pressure and the multiplier are
\begin{equation}
\begin{aligned}
 p_t&=p_r+\frac r2p_r'+\frac{(\rho+p_r)(1-F+\kappa\chi r^2p_r)}{4F},\\
 \lambda&=\frac{\kappa}{4\mathcal L}(\rho+p_r-2p_t).
\end{aligned}\label{eq:exactmatter}
\end{equation}
For matching without surface stresses we impose $p_r(R_0^+)=p_r(R_t^-)=0$. On a static interval with $F>0$ and a smooth real vector with $W\ne0$, substitution of Eqs.~\eqref{eq:massExact}--\eqref{eq:exactmatter} into the full field equations gives zero for every component. A useful check is the identity
\begin{equation}
 (G^t{}_t,G^r{}_r,G^\theta{}_\theta)
 =\frac{1-C}{Cr^2}(1,1,0)+\frac{\kappa}{\mathcal L}(-\rho,p_r,p_t).
 \label{eq:einsteincheck}
\end{equation}
The first term cancels from $R^r{}_r=(G^r{}_r-G^t{}_t-2G^\theta{}_\theta)/2$. Since $\lambda=R^r{}_r/2$, the last equality in Eq.~\eqref{eq:exactmatter} follows directly.

%%%%%%%%%%%%%%%%%%%%%%%%%%%%%%%%%%%%%%%%%%%%%%%%%%%%%%%%%%%%%%%%%%%%%%%%%%%%%%%%%%%%%%%%%%%%%%%%%%%%%%%%%%%%%%%%%%%%%%%%%%%%%%%%%%%%%%%%%%%%%%%%%%%%%%%%%%%%%%%%%%%%%%%%%%%%%%%%%%%%%%%%%%%%%%%%%%%%%%%%%%%%%%%%%%%%%%%%%%%%%%%%%%%%%%%%%%%%%%%%%%%%%%%%%%%%%%%%%%%%%%%%%%%%%%%%%%%%%%%%%%%%%%%%%%%%%%%%%%%%%%%%%%%%%%%%%%%%%%%%%%%%%%%%%%%%%%%%%%%%%%%%%%%%%%%%%%%%%%%%%%%%%%%%%

\subsection{A halo supported by circular orbits}

For $p_r=0$, the squared circular speed reduces to $v_{\rm circ}^2=(1-F)/(2F)=m/(r-2m)$. The tangential pressure and the multiplier become
\begin{equation}
\begin{aligned}
 p_t&=\frac{\rho(1-F)}{4F},\\
 \lambda&=\frac{\kappa\rho(3F-1)}{8\mathcal LF}.
\end{aligned}\label{eq:exactcluster}
\end{equation}
Moreover, the logarithmic derivative of $D$ has a simple interpretation in terms of the orbital speed. It reads
\begin{equation}
 \frac{D'}D=\frac{m'}{r-2m}=v_{\rm circ}^2\,\frac{m'}m .
 \label{eq:trace}
\end{equation}
The trace of the matter tensor is $T_{\rm h}\equiv (T^{\rm h})^\mu{}_\mu=-\rho(1-v_{\rm circ}^2)$. Equation~\eqref{eq:exactcluster} gives $\lambda=-\kappa T_{\rm h}/(4\mathcal L)$. For $\mathcal L>0$ and timelike circular motion, the multiplier is positive wherever $\rho>0$. A smooth potential kept at $V=V_X=0$ throughout the halo would miss this contribution to the vector equation. Both prescriptions agree in the two adjoining vacua \cite{Liu2026,AraujoBornInfeld2026}. For comparison, $p_r=-\rho$ in Eq.~\eqref{eq:masterexact} gives $D=1$ throughout the source.

%%%%%%%%%%%%%%%%%%%%%%%%%%%%%%%%%%%%%%%%%%%%%%%%%%%%%%%%%%%%%%%%%%%%%%%%%%%%%%%%%%%%%%%%%%%%%%%%%%%%%%%%%%%%%%%%%%%%%%%%%%%%%%%%%%%%%%%%%%%%%%%%%%%%%%%%%%%%%%%%%%%%%%%%%%%%%%%%%%%%%%%%%%%%%%%%%%%%%%%%%%%%%%%%%%%%%%%%%%%%%%%%%%%%%%%%%%%%%%%%%%%%%%%%%%%%%%%%%%%%%%%%%%%%%%%%%%%%%%%%%%%%%%%%%%%%%%%%%%%%%%%%%%%%%%%%%%%%%%%%%%%%%%%%%%%%%%%%%%%%%%%%%%%%%%%%%%%%%%%%%%%%%%%%%

\subsection{Spacelike, timelike and null configurations}\label{sec:causal}

The index $c=+,-,\mathrm n$ distinguishes the spacelike, timelike and null norms, respectively. Table~\ref{tab:causal-response} gives $C_c$ from Eq.~\eqref{eq:normalization} and the corresponding ratio $\chi_c=C_c/\mathcal L_c$ for each choice. The constant $C_c$ fixes the radial metric coefficient at infinity. The density enters the mass equation through the combination $\mathcal K_c\rho$, where $\mathcal K_c=\kappa\chi_c$.
\begin{table}[htbp]
\centering
\caption{Norm choices and their gravitational response at $\xi=\kappa/2$. The factor $C_c$ fixes the vacuum radial coefficient and $\chi_c$ multiplies the halo contribution.}\label{tab:causal-response}
\renewcommand{\arraystretch}{1.5}
\begin{tabular}{lcccc}
\toprule
Configuration $c$ & $s_c$ & $\mathcal L_c$ & $C_c$ & $\chi_c$\\
\midrule
Spacelike $(+)$ & $b^2$ & $1+\kappa b^2/2$ & $1+\kappa(b^2+q^2)/2$ & $1+\dfrac{\kappa q^2}{2+\kappa b^2}$\\
Null $(\mathrm n)$ & $0$ & $1$ & $1+\kappa q^2/2$ & $1+\kappa q^2/2$\\
Timelike $(-)$ & $-b^2$ & $1-\kappa b^2/2$ & $1+\kappa(q^2-b^2)/2$ & $1+\dfrac{\kappa q^2}{2-\kappa b^2}$\\
\bottomrule
\end{tabular}
\end{table}

For $0<\kappa b^2<2$ and $q\geq b>0$, we have $\chi_->\chi_{\rm n}>\chi_+$ and $C_-<C_{\rm n}<C_+$. Notice that $q=b$ gives $C_-=1$ and $\chi_->1$. Accordingly, a timelike field can modify the halo geometry even when the exterior is asymptotically flat. A different limit is $s=0$, $q=0$ and $Q_{\rm out}>0$. In this case $C=\chi=1$ and $U=Q_{\rm out}/r$. This is a stealth null field, since its contribution to the metric equations vanishes.

%%%%%%%%%%%%%%%%%%%%%%%%%%%%%%%%%%%%%%%%%%%%%%%%%%%%%%%%%%%%%%%%%%%%%%%%%%%%%%%%%%%%%%%%%%%%%%%%%%%%%%%%%%%%%%%%%%%%%%%%%%%%%%%%%%%%%%%%%%%%%%%%%%%%%%%%%%%%%%%%%%%%%%%%%%%%%%%%%%%%%%%%%%%%%%%%%%%%%%%%%%%%%%%%%%%%%%%%%%%%%%%%%%%%%%%%%%%%%%%%%%%%%%%%%%%%%%%%%%%%%%%%%%%%%%%%%%%%%%%%%%%%%%%%%%%%%%%%%%%%%%%%%%%%%%%%%%%%%%%%%%%%%%%%%%%%%%%%%%%%%%%%%%%%%%%%%%%%%%%%%%%%%%%%%

\section{Exact black holes for nine halo profiles}\label{sec:profiles}

Throughout this section, the halo extends from the areal radius $R_0$ to $R_t$. The index $i$ labels the density profile and $c$ labels the norm in Table~\ref{tab:causal-response}. We omit either index when the corresponding choice is fixed. Let $a>0$ be the scale radius and $\rho_s>0$ the density scale, with dimensions of length and inverse length squared, respectively. We write $\rho_i(r)=\rho_s\mathfrak h_i(x)$, where $x=r/a$, $x_0=R_0/a$ and $x_t=R_t/a$.

For each density shape $\mathfrak h_i$, let $\mathcal H_i(x)=\int_0^x t^2\mathfrak h_i(t)\,\dd t$. The contribution of the matter between $R_0$ and $r$ to the mass is proportional to
\begin{equation}
 \mathcal M_i(r)=\int_{R_0}^{r}y^2\mathfrak h_i(y/a)\,\dd y
      =a^3[\mathcal H_i(x)-\mathcal H_i(x_0)] .
 \label{eq:profile-def}
\end{equation}
The subtraction at $x_0$ is important. Although the Hernquist density, for instance, has a cusp when extrapolated to the origin, the region between the horizon and $R_0$ is empty. In particular, $m_{i,c}(R_0)=M_0$ for every row of Table~\ref{tab:profile-moments}. The GR limit of each line element is given in Sec.~\ref{sec:all-gr} and Table~\ref{tab:grlimits}.

\begin{table}[htbp]
\caption{Summary of the nine solutions. The last three columns give the section, the exact metric and its first order expansion in the halo density. For Einasto, $\alpha_E>0$ is the shape parameter and $\gamma(u,z)=\int_0^z t^{u-1}e^{-t}\dd t$ is the lower incomplete gamma function.}\label{tab:profile-moments}
\centering
\renewcommand{\arraystretch}{2.0}
\setlength{\tabcolsep}{5pt}
\begin{tabular*}{\linewidth}{@{\extracolsep{\fill}}llclccc@{}}
\toprule
Halo & $i$ & $\mathfrak h_i(x)$ & $\mathcal H_i(x)$ & Sec. & Exact & Linear\\
\midrule
Hernquist & $H$ & $\dfrac{1}{x(1+x)^3}$ & $\dfrac{x^2}{2(1+x)^2}$ & \ref{sol:H} & \eqref{eq:metric-H} & \eqref{eq:linear-H}\\
Jaffe & $J$ & $\dfrac{1}{x^2(1+x)^2}$ & $\dfrac{x}{1+x}$ & \ref{sol:J} & \eqref{eq:metric-J} & \eqref{eq:linear-J}\\
Plummer & $P$ & $(1+x^2)^{-5/2}$ & $\dfrac{x^3}{3(1+x^2)^{3/2}}$ & \ref{sol:P} & \eqref{eq:metric-P} & \eqref{eq:linear-P}\\
Navarro--Frenk--White & $N$ & $\dfrac{1}{x(1+x)^2}$ & $\log(1+x)-\dfrac{x}{1+x}$ & \ref{sol:N} & \eqref{eq:metric-N} & \eqref{eq:linear-N}\\
Moore & $M$ & $\dfrac{1}{x^{3/2}(1+x^{3/2})}$ & $\dfrac23\log(1+x^{3/2})$ & \ref{sol:M} & \eqref{eq:metric-M} & \eqref{eq:linear-M}\\
King type & $K$ & $(1+x^2)^{-3/2}$ & $\operatorname{arsinh}x-\dfrac{x}{\sqrt{1+x^2}}$ & \ref{sol:K} & \eqref{eq:metric-K} & \eqref{eq:linear-K}\\
Pseudo-isothermal & $I$ & $(1+x^2)^{-1}$ & $x-\arctan x$ & \ref{sol:I} & \eqref{eq:metric-I} & \eqref{eq:linear-I}\\
Burkert & $B$ & $\dfrac{1}{(1+x)(1+x^2)}$ & $\dfrac14\log[(1+x)^2(1+x^2)]-\dfrac12\arctan x$ & \ref{sol:B} & \eqref{eq:metric-B} & \eqref{eq:linear-B}\\
Einasto & $E$ & $e^{-2(x^{\alpha_E}-1)/\alpha_E}$ & $\dfrac{e^{2/\alpha_E}}{\alpha_E}\left(\dfrac{\alpha_E}{2}\right)^{3/\alpha_E}
\gamma\!\left(\dfrac3{\alpha_E},\dfrac{2x^{\alpha_E}}{\alpha_E}\right)$ & \ref{sol:E} & \eqref{eq:metric-E} & \eqref{eq:linear-E}\\
\bottomrule
\end{tabular*}
\end{table}

Let $h=2M_0$ and $f_0(r)=1-h/r$. We use $h$ for the length fixed by the central mass and $r_H$ for the event horizon radius. Their equality follows from the matching in Sec.~\ref{sec:matching}. Once the mass $m_{i,c}=M_0+\mathcal K_c\rho_s\mathcal M_i/2$ is known, the radial function $F_{i,c}=1-2m_{i,c}/r$ follows immediately. In order to determine the temporal component of the metric, we integrate Eq.~\eqref{eq:trace} from the outer edge, where $D_{i,c}(R_t)=1$. We find
\begin{equation}
\begin{aligned}
 F_{i,c}(r)&=f_0(r)-\frac{\mathcal K_c\rho_s}{r}\mathcal M_i(r),\\
 D_{i,c}(r)&=\exp\!\left[-\frac{\mathcal K_c\rho_s}{2}
      \int_r^{R_t}\frac{y\mathfrak h_i(y/a)}{F_{i,c}(y)}\,\dd y\right],\\
 U_{i,c}(r)&=\frac{qR_t+Q_{\rm out}+q\int_{R_t}^{r}D_{i,c}(y)\,\dd y}{r}.
\end{aligned}\label{eq:profile-fields}
\end{equation}
In other words, $F_{i,c}(r)$ depends on the mass inside $r$, while $D_{i,c}(r)$ also depends on the matter between $r$ and $R_t$.

With the positive radial sign selected in Sec.~\ref{sec:regularity}, the line element and the bumblebee one-form read
\begin{equation}
\begin{aligned}
 \dd s^2_{i,c}&=-F_{i,c}D_{i,c}^2\,\dd t^2+\frac{C_c}{F_{i,c}}\,\dd r^2+r^2\dd\Omega^2,\\
 \boldsymbol{b}_{i,c}&=U_{i,c}\,\dd t+
 \frac{\sqrt{C_c}}{F_{i,c}D_{i,c}}\sqrt{U_{i,c}^2+s_cF_{i,c}D_{i,c}^2}\,\dd r .
\end{aligned}\label{eq:allfields}
\end{equation}
The stresses and the multiplier follow from Eq.~\eqref{eq:exactcluster}. For the Hernquist, Jaffe and Plummer profiles, the redshift can be expressed in terms of polynomial roots. We suppress the norm index on the coefficients $K_i$, the shifted mass parameters $\widehat M_i$, the polynomials $\mathcal P_i$, their roots $z_{i,j}$ and the residues $\alpha_{i,j}$. For the other six profiles we give the exact line element in integral form and a convergent radial expansion.

%%%%%%%%%%%%%%%%%%%%%%%%%%%%%%%%%%%%%%%%%%%%%%%%%%%%%%%%%%%%%%%%%%%%%%%%%%%%%%%%%%%%%%%%%%%%%%%%%%%%%%%%%%%%%%%%%%%%%%%%%%%%%%%%%%%%%%%%%%%%%%%%%%%%%%%%%%%%%%%%%%%%%%%%%%%%%%%%%%%%%%%%%%%%%%%%%%%%%%%%%%%%%%%%%%%%%%%%%%%%%%%%%%%%%%%%%%%%%%%%%%%%%%%%%%%%%%%%%%%%%%%%%%%%%%%%%%%%%%%%%%%%%%%%%%%%%%%%%%%%%%%%%%%%%%%%%%%%%%%%%%%%%%%%%%%%%%%%%%%%%%%%%%%%%%%%%%%%%%%%%%%%%%%%%

\subsection{Hernquist halo}\label{sol:H}

The Hernquist density $\rho_H(r)=\rho_sa^4/[r(r+a)^3]$ \cite{Hernquist1990} has an $r^{-1}$ cusp and an $r^{-4}$ outer falloff. Let us put $K_H=\mathcal K_c\rho_sa^3/2$. The mass equation becomes $m'_{H,c}=K_Har/(r+a)^3$. Integrating from $R_0$ to $r$ gives
\begin{equation}
 2m_{H,c}(r)=2M_0+K_H\left[\frac{r^2}{(r+a)^2}-\frac{R_0^2}{(R_0+a)^2}\right].
 \label{eq:profile-mass-H}
\end{equation}
Writing $\widehat M_H=M_0-K_HR_0^2/[2(R_0+a)^2]$, we have $F_{H,c}=\mathcal P_H(r)/[r(r+a)^2]$, where $\mathcal P_H(r)=(r-2\widehat M_H)(r+a)^2-K_Hr^2$. Let $z_{H,j}$ denote the three roots of $\mathcal P_H$, assumed for the moment to be simple. The partial fraction decomposition of the redshift equation reads
\begin{equation}
 \frac{D'_{H,c}}{D_{H,c}}=\frac{K_Har}{(r+a)\mathcal P_H(r)}
 =\frac{1}{r+a}+\sum_{j=1}^3\frac{\alpha_{H,j}}{r-z_{H,j}},
 \label{eq:Hpartial}
\end{equation}
where $\alpha_{H,j}=K_Haz_{H,j}/[(z_{H,j}+a)\mathcal P_H'(z_{H,j})]$. Imposing $D_{H,c}(R_t)=1$, we obtain
\begin{equation}
D_{H,c}(r)=\frac{r+a}{R_t+a}\exp\!\left[\sum_{j=1}^{3}\alpha_{H,j}\log\frac{r-z_{H,j}}{R_t-z_{H,j}}\right].\label{eq:Hroot}
\end{equation}
The factor $(r+a)^2$ in $D_{H,c}^2$ cancels the same factor in the denominator of $F_{H,c}$. Accordingly, the spherically symmetric Hernquist solution takes the form
\begin{equation}
\begin{aligned}
 \dd s_{H,c}^2={}&-\frac{\mathcal P_H(r)}{r(R_t+a)^2}
 \exp\!\left[2\sum_{j=1}^3\alpha_{H,j}\log\frac{r-z_{H,j}}{R_t-z_{H,j}}\right]\dd t^2\\
 &+\frac{C_c\,r(r+a)^2}{\mathcal P_H(r)}\,\dd r^2
 +r^2(\dd\theta^2+\sin^2\theta\,\dd\phi^2).
\end{aligned}\label{eq:metric-H}
\end{equation}
Here and below, the logarithms are continued from the outer edge, where they vanish. Pairing the complex conjugate terms gives a real and positive redshift factor. The polynomial describes the halo only for $R_0\leq r\leq R_t$. Its extrapolation outside this interval does not determine the horizons of the matched spacetime.

Let $\delta=r-R_t$, $\boldsymbol\zeta_H=(-a,z_{H,1},z_{H,2},z_{H,3})$ and $\boldsymbol\nu_H=(1,\alpha_{H,1},\alpha_{H,2},\alpha_{H,3})$. Writing the components of $\boldsymbol x_H$ as $x_{H,j}=-\delta/(R_t-\zeta_{H,j})$ for $j=1,\ldots,4$, we find
\begin{equation}
U_{H,c}(r)=\frac{qR_t+Q_{\rm out}+q\delta\,\mathrm F_D^{(4)}(1;-\boldsymbol\nu_H;2;\boldsymbol x_H)}r.\label{eq:HclosedU}
\end{equation}
The Lauricella function $\mathrm F_D^{(m)}$ of $m$ variables is defined in Appendix~\ref{sec:analytic}. Differentiation by means of Eq.~\eqref{eq:FDprimitive} gives $(rU_{H,c})'=qD_{H,c}$ and the prefactor $\delta$ guarantees $U_{H,c}(R_t)=q+Q_{\rm out}/R_t$. In the timelike case, for example, $c=-$ gives $K_H=\kappa\chi_-\rho_sa^3/2$ and the radicand in Eq.~\eqref{eq:allfields} becomes $U_{H,-}^2-b^2 A_{H,-}$. The roots must be evaluated with the same $K_H$. If roots coincide, Eq.~\eqref{eq:profile-fields} and the series in Appendix~\ref{sec:analyticseries} remain applicable to all three polynomial solutions.

%%%%%%%%%%%%%%%%%%%%%%%%%%%%%%%%%%%%%%%%%%%%%%%%%%%%%%%%%%%%%%%%%%%%%%%%%%%%%%%%%%%%%%%%%%%%%%%%%%%%%%%%%%%%%%%%%%%%%%%%%%%%%%%%%%%%%%%%%%%%%%%%%%%%%%%%%%%%%%%%%%%%%%%%%%%%%%%%%%%%%%%%%%%%%%%%%%%%%%%%%%%%%%%%%%%%%%%%%%%%%%%%%%%%%%%%%%%%%%%%%%%%%%%%%%%%%%%%%%%%%%%%%%%%%%%%%%%%%%%%%%%%%%%%%%%%%%%%%%%%%%%%%%%%%%%%%%%%%%%%%%%%%%%%%%%%%%%%%%%%%%%%%%%%%%%%%%%%%%%%%%%%%%%%%

\subsection{Jaffe halo}\label{sol:J}

The Jaffe density \cite{Jaffe1983} has the same outer falloff as the Hernquist law and a steeper $r^{-2}$ cusp. Its mass is linear in $r/(r+a)$. Putting $K_J=\mathcal K_c\rho_sa^3$ and $\widehat M_J=M_0-K_JR_0/[2(R_0+a)]$, we have
\begin{equation}
 2m_{J,c}(r)=2\widehat M_J+K_J\frac{r}{r+a}.
 \label{eq:profile-mass-J}
\end{equation}
Now $F_{J,c}=\mathcal P_J(r)/[r(r+a)]$, where $\mathcal P_J(r)=(r-2\widehat M_J)(r+a)-K_Jr$. In this case $D'_{J,c}/D_{J,c}=K_Ja/[2(r+a)\mathcal P_J(r)]$. Let $z_{J,1},z_{J,2}$ be the simple roots of $\mathcal P_J$ and $\alpha_{J,j}=K_Ja/[2(z_{J,j}+a)\mathcal P_J'(z_{J,j})]$. Integration gives
\begin{equation}
D_{J,c}(r)=\sqrt{\frac{r+a}{R_t+a}}\exp\!\left[\sum_{j=1}^{2}\alpha_{J,j}\log\frac{r-z_{J,j}}{R_t-z_{J,j}}\right].\label{eq:Jroot}
\end{equation}
In contrast with the Hernquist case, the polynomial is quadratic. The line element is
\begin{equation}
\begin{aligned}
 \dd s_{J,c}^2={}&-\frac{\mathcal P_J(r)}{r(R_t+a)}
 \exp\!\left[2\sum_{j=1}^2\alpha_{J,j}\log\frac{r-z_{J,j}}{R_t-z_{J,j}}\right]\dd t^2\\
 &+\frac{C_c\,r(r+a)}{\mathcal P_J(r)}\,\dd r^2
 +r^2(\dd\theta^2+\sin^2\theta\,\dd\phi^2).
\end{aligned}\label{eq:metric-J}
\end{equation}
With $\boldsymbol\zeta_J=(-a,z_{J,1},z_{J,2})$, $\boldsymbol\nu_J=(1/2,\alpha_{J,1},\alpha_{J,2})$ and $x_{J,j}=-\delta/(R_t-\zeta_{J,j})$ for $j=1,2,3$, we obtain
\begin{equation}
U_{J,c}(r)=\frac{qR_t+Q_{\rm out}+q\delta\,\mathrm F_D^{(3)}(1;-\boldsymbol\nu_J;2;\boldsymbol x_J)}r.\label{eq:JclosedU}
\end{equation}
The different powers of $r/(r+a)$ in the two mass functions will allow us to compare the redshifts at equal halo mass in Sec.~\ref{sec:concentration}.

%%%%%%%%%%%%%%%%%%%%%%%%%%%%%%%%%%%%%%%%%%%%%%%%%%%%%%%%%%%%%%%%%%%%%%%%%%%%%%%%%%%%%%%%%%%%%%%%%%%%%%%%%%%%%%%%%%%%%%%%%%%%%%%%%%%%%%%%%%%%%%%%%%%%%%%%%%%%%%%%%%%%%%%%%%%%%%%%%%%%%%%%%%%%%%%%%%%%%%%%%%%%%%%%%%%%%%%%%%%%%%%%%%%%%%%%%%%%%%%%%%%%%%%%%%%%%%%%%%%%%%%%%%%%%%%%%%%%%%%%%%%%%%%%%%%%%%%%%%%%%%%%%%%%%%%%%%%%%%%%%%%%%%%%%%%%%%%%%%%%%%%%%%%%%%%%%%%%%%%%%%%%%%%%%

\subsection{Plummer halo}\label{sol:P}

For the Plummer profile \cite{Plummer1911}, we put $K_P=\mathcal K_c\rho_sa^3/3$ and $\widehat M_P=M_0-K_PR_0^3/[2(R_0^2+a^2)^{3/2}]$. In this manner, we obtain
\begin{equation}
 2m_{P,c}=2\widehat M_P+K_P\frac{r^3}{(r^2+a^2)^{3/2}} .
 \label{eq:profile-mass-P}
\end{equation}
The change of variable $\upsilon=(r+\sqrt{r^2+a^2})/a$ gives $r=a(\upsilon-\upsilon^{-1})/2$. Defining $\upsilon_t=\upsilon(R_t)$, we find
\begin{equation}
\begin{aligned}
F_{P,c}&=\frac{\mathcal P_P(\upsilon)}{a(\upsilon^2-1)(\upsilon^2+1)^3},\\ \mathcal P_P(\upsilon)&=a(\upsilon^2-1)(\upsilon^2+1)^3-4\widehat M_P\upsilon(\upsilon^2+1)^3-2K_P\upsilon(\upsilon^2-1)^3,\\ \frac{\mathrm{d}\log D_{P,c}}{\mathrm{d}\upsilon}&=\frac{12K_P\upsilon^2(\upsilon^2-1)^2}{(\upsilon^2+1)\mathcal P_P(\upsilon)}.
\end{aligned}\label{eq:PlummerRational}
\end{equation}
Let $z_{P,1},\ldots,z_{P,8}$ be the simple roots of the polynomial $\mathcal P_P$, and define $\alpha_{P,j}=12K_Pz_{P,j}^2(z_{P,j}^2-1)^2/[(z_{P,j}^2+1)\mathcal P_P'(z_{P,j})]$. The two additional poles at $\upsilon=\pm\mathrm{i}$, where $\mathrm{i}^2=-1$, have residue $3/2$. The resulting redshift is
\begin{equation}
D_{P,c}(r)=\left(\frac{\upsilon^2+1}{\upsilon_t^2+1}\right)^{3/2}\exp\!\left[\sum_{j=1}^{8}\alpha_{P,j}\log\frac{\upsilon-z_{P,j}}{\upsilon_t-z_{P,j}}\right].\label{eq:PlummerClosedD}
\end{equation}
Substituting $\upsilon=\upsilon(r)$, we obtain the Plummer line element in the areal coordinate $r$,
\begin{equation}
\begin{aligned}
 \dd s_{P,c}^2={}&-\frac{\mathcal P_P(\upsilon)}{a(\upsilon^2-1)(\upsilon_t^2+1)^3}
 \exp\!\left[2\sum_{j=1}^8\alpha_{P,j}\log\frac{\upsilon-z_{P,j}}{\upsilon_t-z_{P,j}}\right]\dd t^2\\
 &+\frac{C_c\,a(\upsilon^2-1)(\upsilon^2+1)^3}{\mathcal P_P(\upsilon)}\,\dd r^2
 +r^2(\dd\theta^2+\sin^2\theta\,\dd\phi^2).
\end{aligned}\label{eq:metric-P}
\end{equation}
The temporal component of the bumblebee field involves the Jacobian $\dd r/\dd\upsilon=a(\upsilon^2+1)/(2\upsilon^2)$. Including this factor in the product of powers changes the exponents at $\upsilon=\pm\mathrm{i}$ from $3/2$ to $5/2$ and introduces a double pole at zero. We define the two lists of parameters
\begin{equation*}
\begin{aligned}
 \widetilde{\boldsymbol\zeta}&=(\mathrm{i},-\mathrm{i},0,z_{P,1},\ldots,z_{P,8}),\\
 \widetilde{\boldsymbol\nu}&=(5/2,5/2,-2,\alpha_{P,1},\ldots,\alpha_{P,8}).
\end{aligned}
\end{equation*}
With $\widetilde x_j=-(\upsilon-\upsilon_t)/(\upsilon_t-\widetilde\zeta_j)$ for $j=1,\ldots,11$, we find
\begin{equation}
\begin{aligned}
\mathcal I_P(r)&=\frac{a(\upsilon_t^2+1)}{2\upsilon_t^2}(\upsilon-\upsilon_t)\,\mathrm F_D^{(11)}(1;-\widetilde{\boldsymbol\nu};2;\widetilde{\boldsymbol x}),\\ U_{P,c}(r)&=\frac{qR_t+Q_{\rm out}+q\mathcal I_P(r)}r.
\end{aligned}\label{eq:PlummerClosedU}
\end{equation}
Indeed, $\mathcal I_P'=D_{P,c}$ and $\mathcal I_P(R_t)=0$. All the roots in these expressions are specified by the polynomial in Eq.~\eqref{eq:PlummerRational}.

%%%%%%%%%%%%%%%%%%%%%%%%%%%%%%%%%%%%%%%%%%%%%%%%%%%%%%%%%%%%%%%%%%%%%%%%%%%%%%%%%%%%%%%%%%%%%%%%%%%%%%%%%%%%%%%%%%%%%%%%%%%%%%%%%%%%%%%%%%%%%%%%%%%%%%%%%%%%%%%%%%%%%%%%%%%%%%%%%%%%%%%%%%%%%%%%%%%%%%%%%%%%%%%%%%%%%%%%%%%%%%%%%%%%%%%%%%%%%%%%%%%%%%%%%%%%%%%%%%%%%%%%%%%%%%%%%%%%%%%%%%%%%%%%%%%%%%%%%%%%%%%%%%%%%%%%%%%%%%%%%%%%%%%%%%%%%%%%%%%%%%%%%%%%%%%%%%%%%%%%%%%%%%%%%

\subsection{Navarro--Frenk--White halo}\label{sol:N}

The Navarro--Frenk--White (NFW) density \cite{NFW1996,NFW1997} has the same inner slope as the Hernquist law. Its $r^{-3}$ falloff, however, gives a logarithmically growing mass. For a finite halo, we find
\begin{equation}
 F_{N,c}=f_0-\frac{\mathcal K_c\rho_sa^3}{r}
 \left[\log\frac{r+a}{R_0+a}-\frac{r}{r+a}+\frac{R_0}{R_0+a}\right].
 \label{eq:profile-mass-N}
\end{equation}
In the redshift integral, $y\mathfrak h_N(y/a)=a^3/(y+a)^2$. Substituting this expression into Eq.~\eqref{eq:profile-fields}, we obtain the NFW geometry
\begin{equation}
\begin{aligned}
 \dd s_{N,c}^2={}&-F_{N,c}(r)\exp\!\left[-\mathcal K_c\rho_sa^3
 \int_r^{R_t}\!\frac{\dd y}{(y+a)^2 F_{N,c}(y)}\right]\dd t^2\\
 &+\frac{C_c}{F_{N,c}(r)}\,\dd r^2
 +r^2(\dd\theta^2+\sin^2\theta\,\dd\phi^2).
\end{aligned}\label{eq:metric-N}
\end{equation}
Notice that the logarithm in $F_{N,c}$ now enters the denominator of the integrand. The integral vanishes at $R_t$, where the temporal metric coefficient reduces to $-F_{N,c}(R_t)$.

For the NFW halo and the five profiles that follow, we can also evaluate the redshift and the vector field by expanding about a radius ${\mathcal R}$ in the halo. With $z=r-{\mathcal R}$, we write
\begin{equation}
\begin{aligned}
 D_{i,c}({\mathcal R}+z)&=\sum_{n=0}^{\infty}d_n z^n,\\
 U_{i,c}({\mathcal R}+z)&=\sum_{n=0}^{\infty}u_n z^n .
\end{aligned}
 \label{eq:analytic-fields-N}
\end{equation}
The coefficients depend on ${\mathcal R}$, $i$ and $c$. At ${\mathcal R}=R_t$ we have $d_0=1$ and $u_0=q+Q_{\rm out}/R_t$. Equations~\eqref{eq:analyticRecurrence} and~\eqref{eq:densityRecurrence} give the subsequent terms once we know the coefficients $\ell_{i,n}$ in the expansion of $\dd\log\mathfrak h_i(r/a)/\dd r$ in powers of $z$. For the NFW halo this derivative is $-1/r-2/(r+a)$, giving
\begin{equation}
 \ell_{N,n}=(-1)^{n+1}\left[\frac1{{\mathcal R}^{n+1}}+\frac2{({\mathcal R}+a)^{n+1}}\right].
 \label{eq:coeff-N}
\end{equation}
The series is continued across the material interval with overlapping disks of convergence, as shown in Appendix~\ref{sec:analyticseries}. In particular, the expansion in Eq.~\eqref{eq:analytic-fields-N} is in the radial coordinate and keeps $\rho_s$ fixed. We consider the expansion in $\rho_s$ separately in Sec.~\ref{sec:weakhalo}.

%%%%%%%%%%%%%%%%%%%%%%%%%%%%%%%%%%%%%%%%%%%%%%%%%%%%%%%%%%%%%%%%%%%%%%%%%%%%%%%%%%%%%%%%%%%%%%%%%%%%%%%%%%%%%%%%%%%%%%%%%%%%%%%%%%%%%%%%%%%%%%%%%%%%%%%%%%%%%%%%%%%%%%%%%%%%%%%%%%%%%%%%%%%%%%%%%%%%%%%%%%%%%%%%%%%%%%%%%%%%%%%%%%%%%%%%%%%%%%%%%%%%%%%%%%%%%%%%%%%%%%%%%%%%%%%%%%%%%%%%%%%%%%%%%%%%%%%%%%%%%%%%%%%%%%%%%%%%%%%%%%%%%%%%%%%%%%%%%%%%%%%%%%%%%%%%%%%%%%%%%%%%%%%%%

\subsection{Moore halo}\label{sol:M}

For the Moore profile \cite{Moore1999} we use the exponents specified in Table~\ref{tab:profile-moments}. This choice corresponds to the Taylor and Silk entry in the conventions of Konoplya and Zhidenko~\cite{KonoplyaZhidenko2022}. Although the inner slope is $-3/2$, the outer mass grows logarithmically, as in the NFW case. We obtain
\begin{equation}
 F_{M,c}=f_0-\frac{2\mathcal K_c\rho_sa^3}{3r}
 \log\frac{r^{3/2}+a^{3/2}}{R_0^{3/2}+a^{3/2}} .
 \label{eq:profile-mass-M}
\end{equation}
The factor $y\mathfrak h_M(y/a)$ is now $a^3/[\sqrt y\,(y^{3/2}+a^{3/2})]$. The Moore solution reads
\begin{equation}
\begin{aligned}
 \dd s_{M,c}^2={}&-F_{M,c}(r)\exp\!\left[-\mathcal K_c\rho_sa^3
 \int_r^{R_t}\!\frac{\dd y}{\sqrt y\,(y^{3/2}+a^{3/2})F_{M,c}(y)}\right]\dd t^2\\
 &+\frac{C_c}{F_{M,c}(r)}\,\dd r^2
 +r^2(\dd\theta^2+\sin^2\theta\,\dd\phi^2).
\end{aligned}\label{eq:metric-M}
\end{equation}
To evaluate Eq.~\eqref{eq:analytic-fields-N}, let $p_n$ be the coefficient of $z^n$ in $[({\mathcal R}+z)^{3/2}+a^{3/2}]^{-1}$. The zeroth coefficient is $p_0=1/({\mathcal R}^{3/2}+a^{3/2})$. For $n\geq1$ we obtain
\begin{equation}
 p_n=-p_0\sum_{j=1}^n\binom{3/2}{j}{\mathcal R}^{3/2-j}p_{n-j}.
 \label{eq:MooreReciprocal}
\end{equation}
The coefficients of the logarithmic derivative of the density are
\begin{equation}
 \ell_{M,n}=-\frac32\left[\frac{(-1)^n}{{\mathcal R}^{n+1}}+
 \sum_{j=0}^n\binom{1/2}{j}{\mathcal R}^{1/2-j}p_{n-j}\right].
 \label{eq:coeff-M}
\end{equation}
For any exponent $\nu_{\rm b}$, we use $\binom{\nu_{\rm b}}{j}=\nu_{\rm b}(\nu_{\rm b}-1)\cdots(\nu_{\rm b}-j+1)/j!$ for $j\geq1$, and $\binom{\nu_{\rm b}}{0}=1$. Fractional powers are continued from positive real radii.

%%%%%%%%%%%%%%%%%%%%%%%%%%%%%%%%%%%%%%%%%%%%%%%%%%%%%%%%%%%%%%%%%%%%%%%%%%%%%%%%%%%%%%%%%%%%%%%%%%%%%%%%%%%%%%%%%%%%%%%%%%%%%%%%%%%%%%%%%%%%%%%%%%%%%%%%%%%%%%%%%%%%%%%%%%%%%%%%%%%%%%%%%%%%%%%%%%%%%%%%%%%%%%%%%%%%%%%%%%%%%%%%%%%%%%%%%%%%%%%%%%%%%%%%%%%%%%%%%%%%%%%%%%%%%%%%%%%%%%%%%%%%%%%%%%%%%%%%%%%%%%%%%%%%%%%%%%%%%%%%%%%%%%%%%%%%%%%%%%%%%%%%%%%%%%%%%%%%%%%%%%%%%%%%%

\subsection{King--type halo}\label{sol:K}

We employ the algebraic modified Hubble density \cite{King1962,MikiUmemura2018}. The outer edge is prescribed independently. In the lowered isothermal King model it is determined by the distribution function and the potential \cite{King1966}. In the present case,
\begin{equation}
 F_{K,c}=f_0-\frac{\mathcal K_c\rho_sa^3}{r}
 \left[\operatorname{arsinh}\frac ra-\operatorname{arsinh}\frac{R_0}a
 -\frac{r}{\sqrt{r^2+a^2}}+\frac{R_0}{\sqrt{R_0^2+a^2}}\right].
 \label{eq:profile-mass-K}
\end{equation}
With $y\mathfrak h_K(y/a)=a^3 y/(y^2+a^2)^{3/2}$, the King--type line element becomes
\begin{equation}
\begin{aligned}
 \dd s_{K,c}^2={}&-F_{K,c}(r)\exp\!\left[-\mathcal K_c\rho_sa^3
 \int_r^{R_t}\!\frac{y\,\dd y}{(y^2+a^2)^{3/2}F_{K,c}(y)}\right]\dd t^2\\
 &+\frac{C_c}{F_{K,c}(r)}\,\dd r^2
 +r^2(\dd\theta^2+\sin^2\theta\,\dd\phi^2).
\end{aligned}\label{eq:metric-K}
\end{equation}
The change of variable used for Plummer gives $\operatorname{arsinh}(r/a)=\log\upsilon$. For the King--type density the logarithmic derivative is $-3r/(r^2+a^2)$. Expanding its partial fractions about ${\mathcal R}$, we combine the two complex conjugate terms into
\begin{equation}
 T_n({\mathcal R},a)=({\mathcal R}-\mathrm{i} a)^{-n-1}+({\mathcal R}+\mathrm{i} a)^{-n-1}
 =\frac{2\cos[(n+1)\arctan(a/{\mathcal R})]}{({\mathcal R}^2+a^2)^{(n+1)/2}}.
 \label{eq:realPair}
\end{equation}
We find $\ell_{K,n}=-3(-1)^n T_n({\mathcal R},a)/2$. For the Plummer density the same calculation gives $\ell_{P,n}=-5(-1)^n T_n({\mathcal R},a)/2$.

%%%%%%%%%%%%%%%%%%%%%%%%%%%%%%%%%%%%%%%%%%%%%%%%%%%%%%%%%%%%%%%%%%%%%%%%%%%%%%%%%%%%%%%%%%%%%%%%%%%%%%%%%%%%%%%%%%%%%%%%%%%%%%%%%%%%%%%%%%%%%%%%%%%%%%%%%%%%%%%%%%%%%%%%%%%%%%%%%%%%%%%%%%%%%%%%%%%%%%%%%%%%%%%%%%%%%%%%%%%%%%%%%%%%%%%%%%%%%%%%%%%%%%%%%%%%%%%%%%%%%%%%%%%%%%%%%%%%%%%%%%%%%%%%%%%%%%%%%%%%%%%%%%%%%%%%%%%%%%%%%%%%%%%%%%%%%%%%%%%%%%%%%%%%%%%%%%%%%%%%%%%%%%%%%

\subsection{Pseudo-isothermal halo}\label{sol:I}

The pseudo-isothermal profile \cite{Begeman1991} gives
\begin{equation}
 F_{I,c}=f_0-\frac{\mathcal K_c\rho_sa^2}{r}
 \left[r-R_0-a\left(\arctan\frac ra-\arctan\frac{R_0}a\right)\right].
 \label{eq:profile-mass-I}
\end{equation}
The power of $y^2+a^2$ in the redshift integral changes from $3/2$ for the King--type density to unity. In this case, the geometry is
\begin{equation}
\begin{aligned}
 \dd s_{I,c}^2={}&-F_{I,c}(r)\exp\!\left[-\mathcal K_c\rho_sa^2
 \int_r^{R_t}\!\frac{y\,\dd y}{(y^2+a^2)F_{I,c}(y)}\right]\dd t^2\\
 &+\frac{C_c}{F_{I,c}(r)}\,\dd r^2
 +r^2(\dd\theta^2+\sin^2\theta\,\dd\phi^2).
\end{aligned}\label{eq:metric-I}
\end{equation}
The coefficients are $\ell_{I,n}=(-1)^{n+1}T_n({\mathcal R},a)$, with $T_n$ given by Eq.~\eqref{eq:realPair}. The untruncated mass grows linearly. For $\max(a,R_0)\ll r<R_t$ in a weak field dominated by the halo, we obtain $v_{\rm circ}^2\simeq4\pi\chi_c\rho_sa^2$. In GR this reduces to $4\pi\rho_sa^2$. Beyond $R_t$ the angular frequency obeys Eq.~\eqref{eq:kepler}.

%%%%%%%%%%%%%%%%%%%%%%%%%%%%%%%%%%%%%%%%%%%%%%%%%%%%%%%%%%%%%%%%%%%%%%%%%%%%%%%%%%%%%%%%%%%%%%%%%%%%%%%%%%%%%%%%%%%%%%%%%%%%%%%%%%%%%%%%%%%%%%%%%%%%%%%%%%%%%%%%%%%%%%%%%%%%%%%%%%%%%%%%%%%%%%%%%%%%%%%%%%%%%%%%%%%%%%%%%%%%%%%%%%%%%%%%%%%%%%%%%%%%%%%%%%%%%%%%%%%%%%%%%%%%%%%%%%%%%%%%%%%%%%%%%%%%%%%%%%%%%%%%%%%%%%%%%%%%%%%%%%%%%%%%%%%%%%%%%%%%%%%%%%%%%%%%%%%%%%%%%%%%%%%%%

\subsection{Burkert halo}\label{sol:B}

The Burkert profile \cite{Burkert1995} combines a finite central density with an $r^{-3}$ falloff. Both logarithmic and arctangent terms contribute to its mass. In this case,
\begin{equation}
 F_{B,c}=f_0-\frac{\mathcal K_c\rho_sa^3}{4r}
 \left[2\log\frac{r+a}{R_0+a}+\log\frac{r^2+a^2}{R_0^2+a^2}
 -2\arctan\frac ra+2\arctan\frac{R_0}a\right].
 \label{eq:profile-mass-B}
\end{equation}
The additional factor $(1+x)^{-1}$ in the density also appears in the redshift. We obtain the Burkert solution
\begin{equation}
\begin{aligned}
 \dd s_{B,c}^2={}&-F_{B,c}(r)\exp\!\left[-\mathcal K_c\rho_sa^3
 \int_r^{R_t}\!\frac{y\,\dd y}{(y+a)(y^2+a^2)F_{B,c}(y)}\right]\dd t^2\\
 &+\frac{C_c}{F_{B,c}(r)}\,\dd r^2
 +r^2(\dd\theta^2+\sin^2\theta\,\dd\phi^2).
\end{aligned}\label{eq:metric-B}
\end{equation}
In terms of the pseudo-isothermal coefficients, we can write $\ell_{B,n}=\ell_{I,n}+(-1)^{n+1}/({\mathcal R}+a)^{n+1}$. The second term accounts for the steeper falloff of the Burkert density.

%%%%%%%%%%%%%%%%%%%%%%%%%%%%%%%%%%%%%%%%%%%%%%%%%%%%%%%%%%%%%%%%%%%%%%%%%%%%%%%%%%%%%%%%%%%%%%%%%%%%%%%%%%%%%%%%%%%%%%%%%%%%%%%%%%%%%%%%%%%%%%%%%%%%%%%%%%%%%%%%%%%%%%%%%%%%%%%%%%%%%%%%%%%%%%%%%%%%%%%%%%%%%%%%%%%%%%%%%%%%%%%%%%%%%%%%%%%%%%%%%%%%%%%%%%%%%%%%%%%%%%%%%%%%%%%%%%%%%%%%%%%%%%%%%%%%%%%%%%%%%%%%%%%%%%%%%%%%%%%%%%%%%%%%%%%%%%%%%%%%%%%%%%%%%%%%%%%%%%%%%%%%%%%%%

\subsection{Einasto halo}\label{sol:E}

For the Einasto density \cite{Merritt2006}, the logarithmic slope is $-2x^{\alpha_E}$. Accordingly, $a=r_{-2}$ is the radius at which the untruncated profile has slope $-2$, and $\rho_s=\rho_{-2}$ is the density there. With the incomplete gamma function in Table~\ref{tab:profile-moments}, we find
\begin{equation}
 F_{E,c}=f_0-\frac{\mathcal K_c\rho_sa^3 e^{2/\alpha_E}}{\alpha_E r}
 \left(\frac{\alpha_E}{2}\right)^{3/\alpha_E}
 \left[\gamma\!\left(\frac3{\alpha_E},\frac{2x^{\alpha_E}}{\alpha_E}\right)
 -\gamma\!\left(\frac3{\alpha_E},\frac{2x_0^{\alpha_E}}{\alpha_E}\right)\right].
 \label{eq:profile-mass-E}
\end{equation}
For an arbitrary positive $\alpha_E$, the Einasto line element takes the form
\begin{equation}
\begin{aligned}
 \dd s_{E,c}^2={}&-F_{E,c}(r)\exp\!\left[-\mathcal K_c\rho_s
 \int_r^{R_t}\!\frac{y\,e^{-2[(y/a)^{\alpha_E}-1]/\alpha_E}}{F_{E,c}(y)}\,\dd y\right]\dd t^2\\
 &+\frac{C_c}{F_{E,c}(r)}\,\dd r^2
 +r^2(\dd\theta^2+\sin^2\theta\,\dd\phi^2).
\end{aligned}\label{eq:metric-E}
\end{equation}
Expanding the logarithmic derivative $-2a^{-\alpha_E}r^{\alpha_E-1}$ about ${\mathcal R}$ gives
\begin{equation}
 \ell_{E,n}=-2a^{-\alpha_E}{\mathcal R}^{\alpha_E-1-n}\binom{\alpha_E-1}{n}.
\end{equation}
In particular, $\alpha_E=1$ and $2$ give the exponential and Gaussian densities, respectively. The total mass of the untruncated distribution is finite for every $\alpha_E>0$.

For comparison with Ref.~\cite{Figueiredo2023}, let $r_e$ and $\rho_e$ be the reference radius and density in the expression $\rho_e\exp\{-d_{n_E}^{\rm E}[(r/r_e)^{1/n_E}-1]\}$. Here $n_E>0$ is the Einasto index and $d_{n_E}^{\rm E}$ is the dimensionless coefficient in that convention. With $\alpha_E=1/n_E$, the two profiles agree for
\begin{equation}
\begin{aligned}
 a&=r_e\left(\frac{2n_E}{d_{n_E}^{\rm E}}\right)^{n_E},\\
 \rho_s&=\rho_e e^{d_{n_E}^{\rm E}-2n_E}.
\end{aligned}\label{eq:EinastoConvention}
\end{equation}
The extra factor used near the black hole in Ref.~\cite{Figueiredo2023} changes the inner density and has to be included separately.

%%%%%%%%%%%%%%%%%%%%%%%%%%%%%%%%%%%%%%%%%%%%%%%%%%%%%%%%%%%%%%%%%%%%%%%%%%%%%%%%%%%%%%%%%%%%%%%%%%%%%%%%%%%%%%%%%%%%%%%%%%%%%%%%%%%%%%%%%%%%%%%%%%%%%%%%%%%%%%%%%%%%%%%%%%%%%%%%%%%%%%%%%%%%%%%%%%%%%%%%%%%%%%%%%%%%%%%%%%%%%%%%%%%%%%%%%%%%%%%%%%%%%%%%%%%%%%%%%%%%%%%%%%%%%%%%%%%%%%%%%%%%%%%%%%%%%%%%%%%%%%%%%%%%%%%%%%%%%%%%%%%%%%%%%%%%%%%%%%%%%%%%%%%%%%%%%%%%%%%%%%%%%%%%%

\subsection{Influence of the vector norm on the nine solutions}\label{sec:norm-metrics}

For a given halo, changing the norm of the vector modifies the coefficient of $\dd r^2$ explicitly and the mass and redshift through $\mathcal K_c$. For a spacelike field, $s_+=b^2$ and $\mathcal K_+=\kappa[1+\kappa q^2/(2+\kappa b^2)]$. We have
\begin{equation}
 \dd s_{i,+}^2=-F_{i,+}D_{i,+}^2\,\dd t^2+
 \frac{1+\kappa(b^2+q^2)/2}{F_{i,+}}\,\dd r^2+r^2\dd\Omega^2 .
 \label{eq:norm-spacelike}
\end{equation}
For a null field, $s_{\rm n}=0$ and $\mathcal K_{\rm n}=\kappa(1+\kappa q^2/2)$, giving
\begin{equation}
 \dd s_{i,\rm n}^2=-F_{i,\rm n}D_{i,\rm n}^2\,\dd t^2+
 \frac{1+\kappa q^2/2}{F_{i,\rm n}}\,\dd r^2+r^2\dd\Omega^2 .
 \label{eq:norm-null}
\end{equation}
Finally, for a timelike field, $s_-=-b^2$ and $\mathcal K_-=\kappa[1+\kappa q^2/(2-\kappa b^2)]$. The line element reads
\begin{equation}
 \dd s_{i,-}^2=-F_{i,-}D_{i,-}^2\,\dd t^2+
 \frac{1+\kappa(q^2-b^2)/2}{F_{i,-}}\,\dd r^2+r^2\dd\Omega^2 .
 \label{eq:norm-timelike}
\end{equation}
In each expression $F_{i,c}$ and $D_{i,c}$ are evaluated with the indicated $\mathcal K_c$ in Eq.~\eqref{eq:profile-fields}. For example, when $q=b$ the numerator of the radial term in Eq.~\eqref{eq:norm-timelike} reduces to unity. Nevertheless, $\mathcal K_-=\kappa/(1-\kappa b^2/2)$, so the halo still changes both metric functions relative to GR at the same physical density. In the exterior vacuum, however, the metric coincides with the Schwarzschild one for the mass $m_t$.

%%%%%%%%%%%%%%%%%%%%%%%%%%%%%%%%%%%%%%%%%%%%%%%%%%%%%%%%%%%%%%%%%%%%%%%%%%%%%%%%%%%%%%%%%%%%%%%%%%%%%%%%%%%%%%%%%%%%%%%%%%%%%%%%%%%%%%%%%%%%%%%%%%%%%%%%%%%%%%%%%%%%%%%%%%%%%%%%%%%%%%%%%%%%%%%%%%%%%%%%%%%%%%%%%%%%%%%%%%%%%%%%%%%%%%%%%%%%%%%%%%%%%%%%%%%%%%%%%%%%%%%%%%%%%%%%%%%%%%%%%%%%%%%%%%%%%%%%%%%%%%%%%%%%%%%%%%%%%%%%%%%%%%%%%%%%%%%%%%%%%%%%%%%%%%%%%%%%%%%%%%%%%%%%%

\section{Matching, regularity and the event horizon}\label{sec:matching}
\subsection{The two vacuum regions}

To match the halo to the two vacuum regions, we use the exterior mass $m_t$ and define $d=D(R_0)$ as the inner redshift factor. We use the same time coordinate throughout, with $g_{tt}\to-1$ at infinity.

Outside the halo, $r>R_t$, we have $D=1$, $U=q+Q_{\rm out}/r$ and $F_{\rm out}=1-2m_t/r$. The exterior line element reads
\begin{equation}
 \dd s_{\rm out}^2=-\left(1-\frac{2m_t}{r}\right)\dd t^2
 +\frac{C}{1-2m_t/r}\,\dd r^2+r^2\dd\Omega^2 .
 \label{eq:outerexact}
\end{equation}
Between the horizon and the inner edge of the halo, $2M_0<r<R_0$, we have $D=d$ and $U=qd+Q_{\rm in}/r$, where $Q_{\rm in}$ is the coefficient of $1/r$ in the inner vacuum. In this region the metric takes the form
\begin{equation}
 \dd s_{\rm in}^2=-d^2\left(1-\frac{2M_0}{r}\right)\dd t^2
 +\frac{C}{1-2M_0/r}\,\dd r^2+r^2\dd\Omega^2 .
 \label{eq:innerexact}
\end{equation}
Both vacua satisfy $\rho=p_r=p_t=\lambda=0$. Integrating $(rU)'=qD$ across the halo gives
\begin{equation}
 Q_{\rm in}=Q_{\rm out}+q\int_{R_0}^{R_t}[1-D(r)]\,\dd r+qR_0(1-d).
 \label{eq:charge-match}
\end{equation}

A static clock in the inner vacuum measures $\dd\tau=d\sqrt{1-2M_0/r}\,\dd t$. In the absence of the halo, the same clock at the same radius measures $\dd\tau_{\rm vac}=\sqrt{1-2M_0/r}\,\dd t$. In other words, $\dd\tau/\dd\tau_{\rm vac}=d$ once the time coordinate is normalized at infinity.

At either edge, $A,B,U$ and $U'$ are continuous. Moreover, $p_r=0$ gives $A'/A=(1-F)/(rF)$. Accordingly, $A'$ is continuous even when $B'$ jumps with the density. We introduce proper distance $\dd \ell_{\rm prop}=\sqrt B\,\dd r$ near each edge. The tangential metric derivatives are $\partial_{\ell_{\rm prop}} g_{tt}=-A'/\sqrt B$, $\partial_{\ell_{\rm prop}} g_{\theta\theta}=2r/\sqrt B$ and $\partial_{\ell_{\rm prop}} g_{\phi\phi}=\sin^2\theta\,\partial_{\ell_{\rm prop}} g_{\theta\theta}$. For the vector, $\partial_{\ell_{\rm prop}} b_t=U'/\sqrt B$. Its normal component and derivative read
\begin{equation}
\begin{aligned}
 b_{\ell_{\rm prop}}&=\sigma_b\frac{\sqrt{U^2+sA}}{\sqrt A},\\
 \partial_{\ell_{\rm prop}} b_{\ell_{\rm prop}}&=\sigma_b\frac{U(2AU'-UA')}{2A^{3/2}\sqrt B\sqrt{U^2+sA}}.
\end{aligned}\label{eq:proper-distance-junction}
\end{equation}
Each of these quantities is continuous for the fields considered here at $R_0$ and $R_t$. The metric is $C^1$ in this chart, with continuous induced metric and extrinsic curvature \cite{Israel1966}. The vector and its first normal derivatives are continuous as well. Their second derivatives can have finite jumps, while the curvature and the second covariant derivatives of $b_\mu b_\nu$ contain no delta terms. The finite jump of the algebraic multiplier also produces no surface source. The metric and vector equations hold across both interfaces in the distributional sense.

%%%%%%%%%%%%%%%%%%%%%%%%%%%%%%%%%%%%%%%%%%%%%%%%%%%%%%%%%%%%%%%%%%%%%%%%%%%%%%%%%%%%%%%%%%%%%%%%%%%%%%%%%%%%%%%%%%%%%%%%%%%%%%%%%%%%%%%%%%%%%%%%%%%%%%%%%%%%%%%%%%%%%%%%%%%%%%%%%%%%%%%%%%%%%%%%%%%%%%%%%%%%%%%%%%%%%%%%%%%%%%%%%%%%%%%%%%%%%%%%%%%%%%%%%%%%%%%%%%%%%%%%%%%%%%%%%%%%%%%%%%%%%%%%%%%%%%%%%%%%%%%%%%%%%%%%%%%%%%%%%%%%%%%%%%%%%%%%%%%%%%%%%%%%%%%%%%%%%%%%%%%%%%%%%

\subsection{A sufficient domain for all nine profiles}\label{sec:domain}

Each density satisfies $r^2\rho_i(r)\leq\rho_sa^2$. For Einasto this follows from $\log y\leq y-1$ with $y=x^{\alpha_E}$. For the other profiles the inequality follows from Table~\ref{tab:profile-moments}. The dimensionless density parameter is $\delta_c=\mathcal K_c\rho_sa^2/2$. We take $0<b^2<2/\kappa$, $q\geq b$ and $Q_{\rm out}\geq0$. A sufficient choice for the inner radius and the density scale is
\begin{equation}
 R_0>6M_0>0,\qquad \delta_-<\frac16 ,
\label{eq:domain}
\end{equation}
where $\chi_-$ is the largest of the three density factors. Since $m'\leq\delta_c$ in the halo, the exact mass function obeys
\begin{equation}
\frac{m(r)}r\leq\max\!\left\{\frac{M_0}{R_0},\delta_c\right\}<\frac16.
\label{eq:massbound}
\end{equation}
Since the mass is constant outside $R_t$, the bound extends to infinity. In particular, $F>2/3$ for $r\geq R_0$. This excludes a zero of the lapse in the halo and outer regions. The regular extension in Sec.~\ref{sec:eventhorizon} identifies the remaining inner zero as the unique future metric event horizon. Within the material interval, $v_{\rm circ}^2<1/4$ and $0<p_t<\rho/8$. The halo matter satisfies the null, weak, dominant, and strong energy conditions. The radial stability condition for each circular timelike orbit follows from
\begin{equation}
\frac1A\left(A''-\frac{2(A')^2}{A}+\frac{3A'}r\right)=\frac{2[r^2m'+m(r-6m)]}{r^2(r-2m)^2}>0.\label{eq:orbitexact}
\end{equation}
This is a test of individual geodesics. Stability under coupled perturbations of the matter, metric and vector is a separate question. Shen et al.~\cite{ShenWangYin2025} studied energy conditions as the inner edge varies in GR. For depleted Dehnen halos, Hassanabadi and Zare~\cite{HassanabadiZare2026} included the mass removed from the central density profile in the mass of the hole. Here $M_0$ specifies the mass in the empty inner region independently of the density prescribed outside $R_0$.

%%%%%%%%%%%%%%%%%%%%%%%%%%%%%%%%%%%%%%%%%%%%%%%%%%%%%%%%%%%%%%%%%%%%%%%%%%%%%%%%%%%%%%%%%%%%%%%%%%%%%%%%%%%%%%%%%%%%%%%%%%%%%%%%%%%%%%%%%%%%%%%%%%%%%%%%%%%%%%%%%%%%%%%%%%%%%%%%%%%%%%%%%%%%%%%%%%%%%%%%%%%%%%%%%%%%%%%%%%%%%%%%%%%%%%%%%%%%%%%%%%%%%%%%%%%%%%%%%%%%%%%%%%%%%%%%%%%%%%%%%%%%%%%%%%%%%%%%%%%%%%%%%%%%%%%%%%%%%%%%%%%%%%%%%%%%%%%%%%%%%%%%%%%%%%%%%%%%%%%%%%%%%%%%%

\subsection{Regularity of the vector and its continuation inside the horizon}\label{sec:regularity}

In the static exterior, $\rho\geq0$ gives $0<D\leq1$, $A<1$ and $U\geq q$. In particular, $U^2-b^2A>0$ for $q\geq b$. Introduce an ingoing coordinate $v$ by $\dd v=\dd t+(N/A)\dd r$, where $N=\sqrt C D$ and $D=d$ in the inner vacuum. With $U_h=U(h)=qd+Q_{\rm in}/h>0$ and $N_h=N(h)=\sqrt C d$, the positive sign in Eq.~\eqref{eq:W} gives
\begin{equation}
 \boldsymbol{b}=U\dd v+\frac{sN}{\sqrt{U^2+sA}+U}\,\dd r .
 \label{eq:horizonfield}
\end{equation}
At $r=h$ this expression reduces to $\boldsymbol{b}|_h=U_h\dd v+[sN_h/(2U_h)]\,\dd r$. For a nonnull field, regularity demands $U_h\ne0$. For the ingoing null solution, $\boldsymbol{b}=U\dd v$ remains regular even when $U_h=0$. The static radial coefficient continues through the horizon as $W=(N/A)\sqrt{U^2+sA}$, changing sign with $A$. At the horizon, the Ricci scalar is $R_h=(C-1)/(2CM_0^2)$ and the Kretschmann scalar is
\begin{equation}
 \left.R_{\mu\nu\alpha\beta}R^{\mu\nu\alpha\beta}\right|_h=\frac{C^2+2}{4C^2M_0^4}.
\end{equation}
Both invariants are finite for $M_0>0$ and $C>0$.

The spacelike interior reality condition can also be made global. In the inner vacuum,
\begin{equation}
r^2(U^2+b^2A)=d^2(q^2+b^2)r^2+2d(qQ_{\rm in}-b^2dM_0)r+Q_{\rm in}^2.\label{eq:interiorpoly}
\end{equation}
For $q>0$ and $Q_{\rm in}\geq0$, let us put $\widetilde Q=Q_{\rm in}/d$ and $q_*=\sqrt{q^2+b^2}$. Dividing the polynomial by $d^2$ gives $(q_*r-\widetilde Q)^2+2r[\widetilde Q(q+q_*)-b^2M_0]$. For $\widetilde Q>0$ the square vanishes at $r=\widetilde Q/q_*$. It follows that the radicand is strictly positive throughout $r>0$ precisely when
\begin{equation}
 Q_{\rm in}>dM_0(\sqrt{q^2+b^2}-q).
 \label{eq:interior-bound}
\end{equation}
At equality the polynomial has a double zero and a smooth continuation uses a signed square root. Below this value, including $Q_{\rm in}=0$, the spacelike field becomes complex on an interior interval. The simpler sufficient choice $Q_{\rm out}\geq b^2M_0/q$ guarantees Eq.~\eqref{eq:interior-bound}. For timelike and null fields, $Q_{\rm out}\geq0$ suffices under Eq.~\eqref{eq:domain}. Varying $Q_{\rm out}$ changes the interior continuation of the field without modifying the metric. The conditions of Sec.~\ref{sec:domain} ensure regularity at the future horizon, whereas Eq.~\eqref{eq:interior-bound} concerns the entire interior.

%%%%%%%%%%%%%%%%%%%%%%%%%%%%%%%%%%%%%%%%%%%%%%%%%%%%%%%%%%%%%%%%%%%%%%%%%%%%%%%%%%%%%%%%%%%%%%%%%%%%%%%%%%%%%%%%%%%%%%%%%%%%%%%%%%%%%%%%%%%%%%%%%%%%%%%%%%%%%%%%%%%%%%%%%%%%%%%%%%%%%%%%%%%%%%%%%%%%%%%%%%%%%%%%%%%%%%%%%%%%%%%%%%%%%%%%%%%%%%%%%%%%%%%%%%%%%%%%%%%%%%%%%%%%%%%%%%%%%%%%%%%%%%%%%%%%%%%%%%%%%%%%%%%%%%%%%%%%%%%%%%%%%%%%%%%%%%%%%%%%%%%%%%%%%%%%%%%%%%%%%%%%%%%%%

\subsection{The future metric event horizon}\label{sec:eventhorizon}

Restoring the two indices, let $d_{i,c}=D_{i,c}(R_0)$ and $N_{h,i,c}=\sqrt{C_c}d_{i,c}$. Both are finite and positive. In the inner vacuum, the ingoing time $\mathrm{d}v=\mathrm{d}t+N_{h,i,c}\mathrm{d}r/A$ gives
\begin{equation}
\dd s^2=-d_{i,c}^{2}f_0\,\dd v^2+2N_{h,i,c}\,\dd v\,\dd r+r^2\dd\Omega^2.\label{eq:horizon-ingoing}
\end{equation}
The two-dimensional determinant is $-N_{h,i,c}^2$, so the geometry is regular at $r=h$. Choose future radial null normals $n=\partial_v+[A/(2N)]\partial_r$ and $\ell=-\partial_r/N$, with $n\cdot\ell=-1$, where $N=\sqrt{AB}$ throughout the matched geometry and $N = N_{h,i,c}$ in the inner vacuum. The expansions are $\theta_n=A/(Nr)$ and $\theta_\ell=-2/(Nr)$. At $r=h$ we have $\theta_n=0$ and $\theta_\ell<0$. Moreover, the Lie derivative of the outgoing expansion along $\ell$ satisfies
\begin{equation}
 \left.\mathcal L_\ell\theta_n\right|_h=-\frac1{C_ch^2}<0.\label{eq:horizon-expansions}
\end{equation}
The zero at $h$ is a simple Killing horizon and a future outer trapping horizon. Its global event horizon character follows from the radial null equation $\mathrm{d}r/\mathrm{d}v=A/(2N)$. Outside $h$, this derivative is positive through the inner vacuum, halo, and outer vacuum. Equation~\eqref{eq:massbound} excludes any further zero. In the future interior, both future radial null directions have decreasing $r$, so no future causal curve can cross outward through $h$.

The asymptotic causal boundary is also explicit when $C_c\ne1$. In the outer vacuum, introduce the retarded time $\mathrm{d}u=\mathrm{d}t-\sqrt{C_c}\mathrm{d}r/F_{\rm out}$ and the conformal factor $\varpi=1/r$. The conformal metric is
\begin{equation}
\varpi^2\mathrm{d}s^2=-\varpi^2(1-2m_t\varpi)\mathrm{d}u^2+2\sqrt{C_c}\,\mathrm{d}u\,\mathrm{d}\varpi+\mathrm{d}\Omega^2.\label{eq:conical-null-infinity}
\end{equation}
It extends regularly to the null surface $\varpi=0$. Every point with $r>h$ can send an outgoing ray to this future metric null infinity, while no point in the future interior can do so. The surface $r=h$ is the boundary of the causal past of future null infinity and is the unique future metric event horizon.

The horizon radius is $r_{H,i,c}=h=2M_0$ and its area is $\mathcal A_{H,i,c}=4\pi h^2$. With the Killing time normalized by $A\to1$, the surface gravity reads \cite{BardeenCarterHawking1973}
\begin{equation}
 \varkappa_{H,i,c}=\left.\frac{A^{\prime}}{2\sqrt{AB}}\right|_h
 =\frac{d_{i,c}}{2h\sqrt{C_c}}>0.\label{eq:general-horizon-data}
\end{equation}
The environmental redshift changes the normalized surface gravity while the areal radius stays fixed. The area $\mathcal A_H$ is a geometric quantity. Evaluating the entropy of the nonminimally coupled theory would involve its Noether charge. Likewise, the horizon established here refers to the metric causal structure. Characteristic surfaces of the coupled gravitational and vector perturbations call for a separate analysis.

%%%%%%%%%%%%%%%%%%%%%%%%%%%%%%%%%%%%%%%%%%%%%%%%%%%%%%%%%%%%%%%%%%%%%%%%%%%%%%%%%%%%%%%%%%%%%%%%%%%%%%%%%%%%%%%%%%%%%%%%%%%%%%%%%%%%%%%%%%%%%%%%%%%%%%%%%%%%%%%%%%%%%%%%%%%%%%%%%%%%%%%%%%%%%%%%%%%%%%%%%%%%%%%%%%%%%%%%%%%%%%%%%%%%%%%%%%%%%%%%%%%%%%%%%%%%%%%%%%%%%%%%%%%%%%%%%%%%%%%%%%%%%%%%%%%%%%%%%%%%%%%%%%%%%%%%%%%%%%%%%%%%%%%%%%%%%%%%%%%%%%%%%%%%%%%%%%%%%%%%%%%%%%%%%

\subsection{Central mass and mass inferred from distant orbits}\label{sec:horizonmass}

For an equatorial circular geodesic outside $R_t$, the angular frequency with respect to the normalized time satisfies
\begin{equation}
 \Omega_\infty^2=\left(\frac{\dd\phi}{\dd t}\right)^2
 =\frac{A'(r)}{2r}=\frac{m_t}{r^3}.
 \label{eq:kepler}
\end{equation}
Accordingly, we refer to $m_t$ as the exterior Keplerian mass. Let $\mathcal M_{i,t}=\mathcal M_i(R_t)$ and $G_i=\kappa\rho_s\mathcal M_{i,t}$. The latter has dimensions of length and is independent of the vector norm. We denote the halo contribution by $\Delta_{i,c}=\chi_c G_i/2$. Restoring both indices, we obtain
\begin{equation}
 m_{t,i,c}=M_0+\Delta_{i,c}.
 \label{eq:horizon-mass-relation}
\end{equation}
At fixed $m_t$ the central mass is $M_{0,i,c}=m_t-\Delta_{i,c}$. In this case the horizon radius becomes
\begin{equation}
 r_{H,i,c}^{(m_t)}=2m_t-\kappa\chi_c\rho_s\mathcal M_{i,t}.
 \label{eq:horizon-fixed-outermass}
\end{equation}
For a given density and support the derivative with respect to $\chi_c$ is $-G_i<0$. In this comparison, $\chi_->\chi_{\rm n}>\chi_+$ gives $r_{H,i,-}^{(m_t)}<r_{H,i,\rm n}^{(m_t)}<r_{H,i,+}^{(m_t)}$ for nonzero $b,q$. To compare the three norms, we must impose the bounds in Eq.~\eqref{eq:domain} on the recalculated masses. For $\delta_-<1/6$ a sufficient interval for a given profile is
\begin{equation}
 \Delta_{i,-}<m_t<\frac{R_0}{6}+\Delta_{i,+}.\label{eq:fixedmass-domain}
\end{equation}
The lower bound makes all three central masses positive, while the upper bound keeps their inner edges above $6M_0$. When one compares all nine profiles at a common $m_t$, these intervals must be satisfied together.

For $C_c\ne1$ the spatial geometry is asymptotically conical, so the usual asymptotically flat Arnowitt--Deser--Misner (ADM) construction does not apply. An interesting exception occurs for the timelike configuration with $q=b$. In this case $C_-=1$ and $\chi_-=(1-\kappa b^2/2)^{-1}$. We have $m_t=M_{\rm ADM}$ for the exterior metric. At fixed geometric ADM mass and halo data,
\begin{equation}
\begin{aligned}
 r_{H,i,-}&=2M_{\rm ADM}-\frac{\kappa\rho_s\mathcal M_{i,t}}{1-\kappa b^2/2},\\
 \left.\frac{\dd r_{H,i,-}}{\dd(b^2)}\right|_{q=b}
 &=-\frac{\kappa^2\rho_s\mathcal M_{i,t}}{2(1-\kappa b^2/2)^2}<0.
\end{aligned}\label{eq:horizon-ADM-path}
\end{equation}
The derivative follows the path $q=b$ and is subject to Eq.~\eqref{eq:fixedmass-domain}. As $b\to0$, the radius becomes $2M_{\rm ADM}-\kappa\rho_s\mathcal M_{i,t}$, the GR result at the same total geometric mass. Removing the halo also gives $2M_{\rm ADM}$.

%%%%%%%%%%%%%%%%%%%%%%%%%%%%%%%%%%%%%%%%%%%%%%%%%%%%%%%%%%%%%%%%%%%%%%%%%%%%%%%%%%%%%%%%%%%%%%%%%%%%%%%%%%%%%%%%%%%%%%%%%%%%%%%%%%%%%%%%%%%%%%%%%%%%%%%%%%%%%%%%%%%%%%%%%%%%%%%%%%%%%%%%%%%%%%%%%%%%%%%%%%%%%%%%%%%%%%%%%%%%%%%%%%%%%%%%%%%%%%%%%%%%%%%%%%%%%%%%%%%%%%%%%%%%%%%%%%%%%%%%%%%%%%%%%%%%%%%%%%%%%%%%%%%%%%%%%%%%%%%%%%%%%%%%%%%%%%%%%%%%%%%%%%%%%%%%%%%%%%%%%%%%%%%%%

\section{Hawking temperature and photon capture}\label{sec:effects}

We compare each solution with a black hole in vacuum with the same vector parameters, fixing first $M_0$ and subsequently $m_t$.

\subsection{The photon sphere and the asymptotic solid angle}

Let $k_\mu$ be the four-momentum of a minimally coupled photon moving in the equatorial plane. Its conserved energy and angular momentum are $E_\gamma=-k_t$ and $L_\gamma=k_\phi$, respectively. At a radial turning point, $|L_\gamma|/E_\gamma=r/\sqrt A$. The critical impact parameter $b_{\rm crit}$ is this ratio at the unstable circular null orbit. The condition $(A/r^2)'=0$ gives $r_{{\rm ph},i,c}=3h/2=3M_0$ in the inner vacuum, where $A/r^2$ has a maximum. In the halo and outer vacuum a circular null orbit would imply $m/r=1/3$, excluded by Eq.~\eqref{eq:massbound}. The inner photon sphere determines capture.

Using the surface gravity in Eq.~\eqref{eq:general-horizon-data}, we obtain the Hawking temperature $T_H=\varkappa_H/(2\pi)$ for minimally coupled relativistic test fields \cite{Hawking1975}. Together with the photon orbit, this gives
\begin{equation}
\begin{aligned}
 T_{H,i,c}&=\frac{d_{i,c}}{8\pi M_0\sqrt{C_c}},\\
 b_{{\rm crit},i,c}&=\frac{3\sqrt3 M_0}{d_{i,c}} .
\end{aligned}
 \label{eq:observables}
\end{equation}
It turns out that the dependence on both $M_0$ and $d_{i,c}$ disappears upon multiplying these two quantities,
\begin{equation}
T_{H,i,c}\,b_{{\rm crit},i,c}=\frac{3\sqrt{3}}{8\pi\sqrt{C_c}}.\label{eq:thermal-optical-product}
\end{equation}
To interpret this result, consider the proper radial distance $\ell_{\rm prop}(r)$ measured from a fixed exterior radius $r_*>R_t$. Since $B(r)\to C_c$, we have $\ell_{\rm prop}(r)=\int_{r_*}^r\sqrt{B(y)}\,\dd y\sim\sqrt{C_c}\,r$. The asymptotic solid angle is $\Omega_{\rm cone}=\lim_{r\to\infty}4\pi r^2/\ell_{\rm prop}(r)^2=4\pi/C_c$. The ratio of the product in Eq.~\eqref{eq:thermal-optical-product} to its Schwarzschild value is, accordingly, $\sqrt{\Omega_{\rm cone}/(4\pi)}$.

%%%%%%%%%%%%%%%%%%%%%%%%%%%%%%%%%%%%%%%%%%%%%%%%%%%%%%%%%%%%%%%%%%%%%%%%%%%%%%%%%%%%%%%%%%%%%%%%%%%%%%%%%%%%%%%%%%%%%%%%%%%%%%%%%%%%%%%%%%%%%%%%%%%%%%%%%%%%%%%%%%%%%%%%%%%%%%%%%%%%%%%%%%%%%%%%%%%%%%%%%%%%%%%%%%%%%%%%%%%%%%%%%%%%%%%%%%%%%%%%%%%%%%%%%%%%%%%%%%%%%%%%%%%%%%%%%%%%%%%%%%%%%%%%%%%%%%%%%%%%%%%%%%%%%%%%%%%%%%%%%%%%%%%%%%%%%%%%%%%%%%%%%%%%%%%%%%%%%%%%%%%%%%%%%

\subsection{Hawking temperature and photon capture at fixed central mass}\label{sec:centralmass-observables}

Let $T_H^{\rm vac}(M)=1/(8\pi M\sqrt{C_c})$ and $b_{\rm crit}^{\rm vac}(M)=3\sqrt3 M$ denote the vacuum values for mass $M$. Since $m'>0$ in the halo, Eq.~\eqref{eq:trace} gives $0<d<1$. At fixed $M_0$ we find
\begin{equation}
 \frac{T_H}{T_H^{\rm vac}(M_0)}=d
 =\frac{b_{\rm crit}^{\rm vac}(M_0)}{b_{\rm crit}}<1.
 \label{eq:central-ratios}
\end{equation}
The horizon and photon sphere have the same areal radii as in vacuum. The entire change measured at infinity comes from the redshift through the halo. The temperature suppression agrees with the GR mechanism discussed by Visser~\cite{Visser1992Halo} and with the role of exterior matter in Refs.~\cite{Cardoso2022,Maeda2025}.

To compare the three norms, we vary $\chi$ continuously in the mass equation at fixed physical density, support and $M_0$. Let $F_{i,\chi}$ and $d_i(\chi)$ denote the radial function and inner redshift so obtained. We have
\begin{equation}
\left.\frac{\partial\log d_i}{\partial\chi}\right|_{M_0,\rho_i,R_0,R_t}=-\frac{\kappa}{2}\int_{R_0}^{R_t}\frac{y\rho_i(y)f_0(y)}{F_{i,\chi}(y)^2}\,\mathrm{d}y<0.\label{eq:centralmass-redshift-derivative}
\end{equation}
Since $\chi_->\chi_{\rm n}>\chi_+$, the ordering is $d_{i,-}<d_{i,\mathrm n}<d_{i,+}$. The timelike configuration has the largest critical impact parameter and the largest fractional reduction in temperature. Absolute temperatures also depend on $C_c^{-1/2}$ and their ordering at fixed $M_0$ depends on the parameters.

%%%%%%%%%%%%%%%%%%%%%%%%%%%%%%%%%%%%%%%%%%%%%%%%%%%%%%%%%%%%%%%%%%%%%%%%%%%%%%%%%%%%%%%%%%%%%%%%%%%%%%%%%%%%%%%%%%%%%%%%%%%%%%%%%%%%%%%%%%%%%%%%%%%%%%%%%%%%%%%%%%%%%%%%%%%%%%%%%%%%%%%%%%%%%%%%%%%%%%%%%%%%%%%%%%%%%%%%%%%%%%%%%%%%%%%%%%%%%%%%%%%%%%%%%%%%%%%%%%%%%%%%%%%%%%%%%%%%%%%%%%%%%%%%%%%%%%%%%%%%%%%%%%%%%%%%%%%%%%%%%%%%%%%%%%%%%%%%%%%%%%%%%%%%%%%%%%%%%%%%%%%%%%%%%

\subsection{Reversal of the two effects at fixed exterior mass}\label{sec:outermass-observables}

At fixed $m_t$ the radius $h$ changes to $2m_t-\chi_cG_i$. Let $x_M=M_0/m_t=1-\chi_cG_i/(2m_t)$. For a nonempty halo in the domain of Eq.~\eqref{eq:fixedmass-domain}, $0<x_M<1$. We now obtain
\begin{equation}
 \frac{T_H}{T_H^{\rm vac}(m_t)}=\frac{d}{x_M}
 =\frac{b_{\rm crit}^{\rm vac}(m_t)}{b_{\rm crit}} .
 \label{eq:outermass-vacuum-ratios}
\end{equation}
Since both $x_M$ and $d$ are smaller than unity, the sign of the correction depends on the relative magnitude of these two quantities. From Eq.~\eqref{eq:trace}, the redshift due to a mass increment $\dd m$ is $\dd\log D=v_{\rm circ}^2\,\dd m/m$. Integrating across the halo gives
\begin{equation}
\begin{aligned}
 \log\frac{T_H}{T_H^{\rm vac}(m_t)}
 &=-\log\frac{b_{\rm crit}}{b_{\rm crit}^{\rm vac}(m_t)}
 =\int_{R_0}^{R_t}(1-v_{\rm circ}^2)\frac{m'}{m}\,\dd r =2C_c\int_{R_0}^{R_t}\frac{r^2\lambda(r)}{m(r)}\,\dd r>0 .
\end{aligned}
 \label{eq:orbit-mass-sign}
\end{equation}
Each spherical shell contributes $\dd m/m$ to $\log(m_t/M_0)$, while the redshift compensates only the fraction $v_{\rm circ}^2$ of this contribution. Since the particles follow timelike orbits, $x_M<d$. The last equality follows from $m'=\kappa\chi_c r^2\rho/2$ and $\chi_c\mathcal L_c=C_c$. The positivity of the multiplier provides an equivalent criterion for the sign of the correction.

Subluminal circular motion suffices for Eq.~\eqref{eq:orbit-mass-sign} whenever the inner photon sphere controls capture. In our common domain, $v_{\rm circ}^2<1/4$ further gives
\begin{equation}
0<-\log d=\int_{R_0}^{R_t}\frac{m'(r)}{r-2m(r)}\,\mathrm{d}r
<\frac14\int_{R_0}^{R_t}\frac{m'(r)}{m(r)}\,\mathrm{d}r
=\frac14\log\frac{m_t}{M_0}.\label{eq:outer-redshift-bound}
\end{equation}
Equivalently, $x_M^{1/4}<d<1$. Substituting this bound into Eq.~\eqref{eq:outermass-vacuum-ratios}, we obtain
\begin{equation}
\begin{aligned}
 \frac{T_{H,i,c}}{T_H^{\rm vac}(m_t)}
 &=\frac{d}{x_M}>x_M^{-3/4}>1,\\
 \frac{b_{{\rm crit},i,c}}{b_{\rm crit}^{\rm vac}(m_t)}
 &=\frac{x_M}{d}<x_M^{3/4}<1.
\end{aligned}\label{eq:outer-vacuum-inequalities}
\end{equation}
The dependence of the shadow on the choice of mass was also discussed by Sadeghi et al.~\cite{SadeghiFirouzjaeeFakhry2026} for a Hernquist halo in GR. In our case, Eq.~\eqref{eq:orbit-mass-sign} determines the sign of both corrections without specifying the functional form of the density. In asymptotically flat GR, Eq.~\eqref{eq:outer-vacuum-inequalities} also agrees with the spherical shadow bound $b_{\rm crit}\leq3\sqrt3 M_{\rm ADM}$ of Yang and L\"u~\cite{YangLu2020Halo}. Equation~\eqref{eq:orbit-mass-sign} applies equally to our conical exteriors.

To compare the three norms at fixed $m_t$, we use $h(\chi)=2m_t-\chi G_i$. Extending the expression $F_{\rm out}(r)=1-2m_t/r$ algebraically to the halo, we have
\begin{equation}
 F_{i,\chi}(r)=F_{\rm out}(r)+\frac{\kappa\chi\rho_s}{r}\,[\mathcal M_{i,t}-\mathcal M_i(r)] .
 \label{eq:outermass-radial-function}
\end{equation}
Differentiating the exact redshift at fixed $m_t$ gives $\partial_\chi\log d_i=-\mathcal J_i$, with
\begin{equation}
\begin{aligned}
 \mathcal J_i
 &=\frac{\kappa}{2}\int_{R_0}^{R_t}\frac{y\rho_i(y)F_{\rm out}(y)}{F_{i,\chi}(y)^2}\,\dd y
 \leq\frac{3G_i}{4R_0}<\frac{G_i}{4h},\\
 \frac{\partial}{\partial\chi}\log\frac{h}{2m_t d_i}
 &=-\frac{G_i}{h}+\mathcal J_i<-\frac{3G_i}{4h}<0.
\end{aligned}\label{eq:outermass-optical-order}
\end{equation}
The bound follows from $F_{\rm out}\leq F$, $F>2/3$, $y\rho_i\leq y^2\rho_i/R_0$, and $h<R_0/3$. It applies even when $F_{\rm out}$ changes sign inside the halo. The critical impact parameter decreases as $\chi$ increases. Moreover, $d_i/h$ increases, and $C_-<C_{\rm n}<C_+$ makes the absolute temperature largest for the timelike field. Table~\ref{tab:observable-ordering} summarizes the changes relative to vacuum and the ordering of the three norms for all nine halos. The change of ordering of the optical scale reflects the change in central mass specified by Eq.~\eqref{eq:horizon-fixed-outermass}.

\begin{table}[htbp]
\centering
\caption{Thermal and optical effects of a positive particle halo. In the upper part we compare each solution with a vacuum of the same vector parameters and the indicated mass $M$. We use $d=D(R_0)$ and $x_M=M_0/m_t$. In the lower part we compare the timelike $(-)$, null $(\mathrm n)$ and spacelike $(+)$ configurations at the same physical density, support, $b$ and $q$ in the common domain.}\label{tab:observable-ordering}
\renewcommand{\arraystretch}{1.45}
\begin{tabular}{lcc}
\toprule
Quantity & Fixed central mass $M=M_0$ & Fixed exterior mass $M=m_t$\\
\midrule
$r_H/(2M)=r_{\rm ph}/(3M)$ & $1$ & $x_M<1$\\
$T_H/T_H^{\rm vac}(M)$ & $d<1$ & $d/x_M>1$\\
$b_{\rm crit}/b_{\rm crit}^{\rm vac}(M)$ & $1/d>1$ & $x_M/d<1$\\
\midrule
\multicolumn{3}{c}{Dependence on the vector norm}\\
\midrule
Horizon radius & $r_{H,-}=r_{H,\mathrm n}=r_{H,+}$ & $r_{H,-}<r_{H,\mathrm n}<r_{H,+}$\\
Photon radius & $r_{{\rm ph},-}=r_{{\rm ph},\mathrm n}=r_{{\rm ph},+}$ & $r_{{\rm ph},-}<r_{{\rm ph},\mathrm n}<r_{{\rm ph},+}$\\
Critical impact parameter & $b_{{\rm crit},-}>b_{{\rm crit},\mathrm n}>b_{{\rm crit},+}$ & $b_{{\rm crit},-}<b_{{\rm crit},\mathrm n}<b_{{\rm crit},+}$\\
Temperature & Depends on the parameters & $T_{H,-}>T_{H,\mathrm n}>T_{H,+}$\\
\bottomrule
\end{tabular}
\end{table}

%%%%%%%%%%%%%%%%%%%%%%%%%%%%%%%%%%%%%%%%%%%%%%%%%%%%%%%%%%%%%%%%%%%%%%%%%%%%%%%%%%%%%%%%%%%%%%%%%%%%%%%%%%%%%%%%%%%%%%%%%%%%%%%%%%%%%%%%%%%%%%%%%%%%%%%%%%%%%%%%%%%%%%%%%%%%%%%%%%%%%%%%%%%%%%%%%%%%%%%%%%%%%%%%%%%%%%%%%%%%%%%%%%%%%%%%%%%%%%%%%%%%%%%%%%%%%%%%%%%%%%%%%%%%%%%%%%%%%%%%%%%%%%%%%%%%%%%%%%%%%%%%%%%%%%%%%%%%%%%%%%%%%%%%%%%%%%%%%%%%%%%%%%%%%%%%%%%%%%%%%%%%%%%%%

\subsection{The angular radius of the shadow at a finite distance}\label{sec:local}

For light propagating through a transparent halo, the angular radius $\vartheta_{\rm sh}$ of the capture cone measured by a static observer at $r_{\rm obs}>r_{\rm ph}$ obeys $\sin\vartheta_{\rm sh}=b_{\rm crit}\sqrt{A(r_{\rm obs})}/r_{\rm obs}$. Between the photon sphere and the inner edge, $3h/2<r_{\rm obs}<R_0$, the same redshift appears in the observer's clock and in the critical impact parameter. Let $T_{\rm stat}=T_H/\sqrt{A(r_{\rm obs})}$ be the locally redshifted temperature scale. We find
\begin{equation}
\begin{aligned}
 \sin\vartheta_{\rm sh}&=\frac{3\sqrt3h}{2r_{\rm obs}}\sqrt{1-\frac h{r_{\rm obs}}},\\
 T_{{\rm stat},i,c}&=\frac1{4\pi h\sqrt{C_c}\sqrt{1-h/r_{\rm obs}}}.
\end{aligned}\label{eq:cavity-observer}
\end{equation}
At fixed $M_0$ and $r_{\rm obs}$ the local angular radius is independent of the profile and of the vector norm. The factor $d$ also cancels from the locally redshifted temperature scale $T_{\rm stat}$, although the dependence on $C_c$ remains. The response of a detector depends in addition on the quantum state. At fixed $m_t$, both local quantities depend on the halo through $h=2m_t-\chi_cG_i$.

For $r_{\rm obs}\geq R_0$, let $\vartheta_{\rm sh}^{\rm vac}$ denote the angular radius in vacuum at the same $r_{\rm obs}$, $M_0$ and vector parameters. We obtain
\begin{equation}
\begin{aligned}
 \log\frac{\sin\vartheta_{\rm sh}}{\sin\vartheta_{\rm sh}^{\rm vac}}
 &=\log\frac{D(r_{\rm obs})}{d}+\frac12\log\frac{F(r_{\rm obs})}{f_0(r_{\rm obs})}\\
 &=\int_{R_0}^{r_{\rm obs}}\frac{m(y)-M_0}{[y-2m(y)](y-2M_0)}\,\dd y ,
 \qquad r_{\rm obs}\geq R_0 .
\end{aligned}
\label{eq:observer-growth}
\end{equation}
Indeed, the first line vanishes at $R_0$. Differentiating it with respect to $r_{\rm obs}$ and using Eq.~\eqref{eq:trace}, we see that the terms proportional to $m'$ cancel. For $r_{\rm obs}>R_t$ we simply put $m(y)=m_t$ in the part of the integral extending from $R_t$ to $r_{\rm obs}$.

It turns out that the ratio of the two sines increases from unity at $R_0$ to $1/d$ at infinity. This also explains why a larger critical impact parameter may coexist with an unchanged angular radius for an observer in the inner vacuum. A similar cancellation was obtained in GR by Toshmatov et al.~\cite{ToshmatovRahimovStuchlik2026} for a Hernquist-type halo.

For each of our nine profiles, $\rho(R_0^+)>0$. Putting $\Delta r=r_{\rm obs}-R_0$, we find
\begin{equation*}
 \log\frac{\sin\vartheta_{\rm sh}}{\sin\vartheta_{\rm sh}^{\rm vac}}
 =\frac{m'(R_0^+)}{2(R_0-2M_0)^2}(\Delta r)^2+O\bigl((\Delta r)^3\bigr).
\end{equation*}
On the other hand, the halo contribution to the mass in Eq.~(15) of Ref.~\cite{ToshmatovRahimovStuchlik2026} starts at second order in $r-R_0$. Inserting this behavior into Eq.~\eqref{eq:observer-growth} in the GR limit, we see that the first correction to the ratio is cubic in $\Delta r$.

%%%%%%%%%%%%%%%%%%%%%%%%%%%%%%%%%%%%%%%%%%%%%%%%%%%%%%%%%%%%%%%%%%%%%%%%%%%%%%%%%%%%%%%%%%%%%%%%%%%%%%%%%%%%%%%%%%%%%%%%%%%%%%%%%%%%%%%%%%%%%%%%%%%%%%%%%%%%%%%%%%%%%%%%%%%%%%%%%%%%%%%%%%%%%%%%%%%%%%%%%%%%%%%%%%%%%%%%%%%%%%%%%%%%%%%%%%%%%%%%%%%%%%%%%%%%%%%%%%%%%%%%%%%%%%%%%%%%%%%%%%%%%%%%%%%%%%%%%%%%%%%%%%%%%%%%%%%%%%%%%%%%%%%%%%%%%%%%%%%%%%%%%%%%%%%%%%%%%%%%%%%%%%%%%

\subsection{Numerical comparison of the nine profiles}\label{sec:individual-observables}

Table~\ref{tab:individual-thermal-optical} gives the percentage change in $b_{\rm crit}$. In units of length $L_*$, we fix $M_0=L_*$ in the first three columns and $m_t=L_*$ in the last three. In the latter case, we evaluate Eq.~\eqref{eq:outer-redshift-bound} with $M_{0,i,c}=m_t-\chi_c G_i/2$. The illustrative parameters satisfy Eqs.~\eqref{eq:domain} and~\eqref{eq:interior-bound}.

As an independent check, we integrated the mass equation and $(\log A)'=2m/[r(r-2m)]$ with $A(R_t)=1-2m_t/R_t$. For $M_0=L_*$, we checked $g_{tt}$ and $g_{rr}$ for all $27$ configurations at $17$ equally spaced radii, including both edges. With $8192$ fourth-order Runge--Kutta steps, the largest absolute difference from the expressions in Sec.~\ref{sec:profiles} was smaller than $10^{-13}$.

\begin{table}[htbp]
\centering
\caption{Percentage change $100(b_{\rm crit}/b_{\rm crit}^{\rm vac}-1)$ for the nine profiles. For an arbitrary length unit $L_*$, $(R_0,R_t,a)/L_*=(8,80,10)$, $\rho_s L_*^2=10^{-6}$, $b=0.1$, $q=0.2$, and $Q_{\rm out}/L_*=0.1$. For Einasto, $\alpha_E=1/2$. }
\label{tab:individual-thermal-optical}
\renewcommand{\arraystretch}{1.18}
\setlength{\tabcolsep}{6pt}
\begin{tabular}{lrrr@{\hspace{2em}}rrr}
\toprule
& \multicolumn{3}{c}{Fixed central mass $M_0=L_*$} & \multicolumn{3}{c}{Fixed exterior mass $m_t=L_*$}\\
\cmidrule(lr){2-4}\cmidrule(lr){5-7}
Halo & Spacelike & Null & Timelike & Spacelike & Null & Timelike\\
\midrule
Hernquist & $+0.0313$ & $+0.0326$ & $+0.0341$ & $-0.5075$ & $-0.5272$ & $-0.5525$\\
Jaffe & $+0.0533$ & $+0.0554$ & $+0.0581$ & $-0.7551$ & $-0.7844$ & $-0.8221$\\
Plummer & $+0.0342$ & $+0.0355$ & $+0.0372$ & $-0.4103$ & $-0.4262$ & $-0.4467$\\
NFW & $+0.0915$ & $+0.0951$ & $+0.0997$ & $-2.0284$ & $-2.1071$ & $-2.2086$\\
Moore & $+0.1539$ & $+0.1599$ & $+0.1676$ & $-3.0300$ & $-3.1478$ & $-3.2994$\\
King type & $+0.1353$ & $+0.1405$ & $+0.1473$ & $-2.9164$ & $-3.0297$ & $-3.1756$\\
Pseudo-isothermal & $+0.3679$ & $+0.3822$ & $+0.4006$ & $-11.3641$ & $-11.8067$ & $-12.3768$\\
Burkert & $+0.1027$ & $+0.1067$ & $+0.1118$ & $-2.3337$ & $-2.4244$ & $-2.5411$\\
Einasto & $+0.2788$ & $+0.2896$ & $+0.3036$ & $-4.4824$ & $-4.6569$ & $-4.8816$\\
\bottomrule
\end{tabular}
\end{table}

\begin{figure}[htbp]
\centering
\includegraphics[width=.86\linewidth]{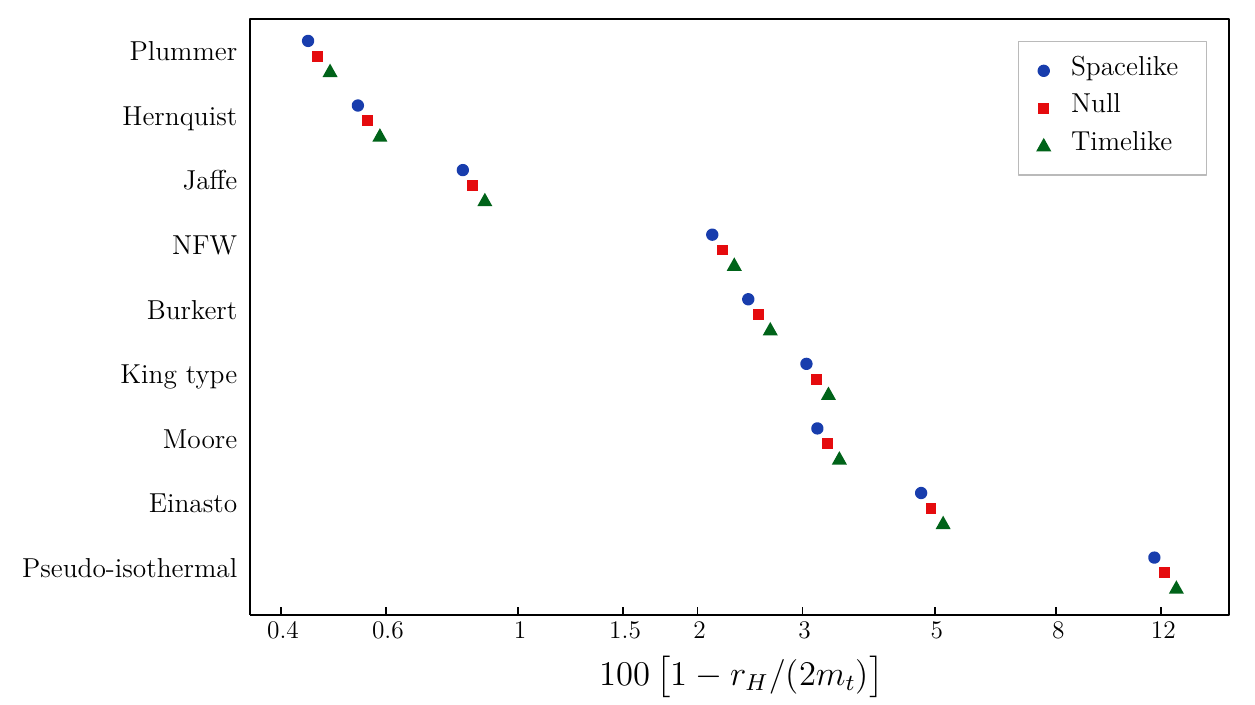}
\caption{Percentage decrease in the radius of the event horizon with respect to a black hole in vacuum of the same exterior mass $m_t=L_*$. The horizontal scale is logarithmic. We use the same parameters as in Table~\ref{tab:individual-thermal-optical} and order the profiles according to their contribution to $m_t$.}
\label{fig:horizons}
\end{figure}

At fixed $m_t$, Eq.~\eqref{eq:horizon-fixed-outermass} gives $1-r_H/(2m_t)=\Delta_{i,c}/m_t$. In other words, the fractional decrease in the horizon radius equals the fraction of the exterior mass due to the halo. In Fig.~\ref{fig:horizons}, it ranges from $0.4443\%$ for the spacelike Plummer solution to $12.7221\%$ for the timelike pseudo-isothermal one. At fixed $M_0$, all 27 horizons coincide at $2M_0$.

Let us compare the Plummer and Hernquist halos in Table~\ref{tab:individual-thermal-optical}. Although $G_P<G_H$, the Plummer halo increases $b_{\rm crit}$ more at fixed $M_0$, since the weight $1/(r-2m)$ in the redshift integral favors matter closer to the black hole. At fixed $m_t$, the Hernquist halo produces the larger decrease.

The redshift also explains why the fractional decrease in $b_{\rm crit}$ is smaller than that in $r_H$. From Eq.~\eqref{eq:outermass-vacuum-ratios} and $x_M<d<1$, we have
\begin{equation*}
 \frac{r_H}{2m_t}=x_M
 <\frac{x_M}{d}=\frac{b_{\rm crit}}{b_{\rm crit}^{\rm vac}(m_t)}<1.
\end{equation*}
For the timelike pseudo-isothermal halo, $M_0=0.872779L_*$ and $d=0.996060$, giving $x_M/d=0.876232$. Accordingly, $r_H$ decreases by $12.7221\%$ and $b_{\rm crit}$ by $12.3768\%$. From Eq.~\eqref{eq:thermal-optical-product}, the temperature increases by approximately $14.13\%$.

%%%%%%%%%%%%%%%%%%%%%%%%%%%%%%%%%%%%%%%%%%%%%%%%%%%%%%%%%%%%%%%%%%%%%%%%%%%%%%%%%%%%%%%%%%%%%%%%%%%%%%%%%%%%%%%%%%%%%%%%%%%%%%%%%%%%%%%%%%%%%%%%%%%%%%%%%%%%%%%%%%%%%%%%%%%%%%%%%%%%%%%%%%%%%%%%%%%%%%%%%%%%%%%%%%%%%%%%%%%%%%%%%%%%%%%%%%%%%%%%%%%%%%%%%%%%%%%%%%%%%%%%%%%%%%%%%%%%%%%%%%%%%%%%%%%%%%%%%%%%%%%%%%%%%%%%%%%%%%%%%%%%%%%%%%%%%%%%%%%%%%%%%%%%%%%%%%%%%%%%%%%%%%%%%

\subsection{Influence of the radial distribution at equal halo mass}\label{sec:concentration}

Let us now adjust $\rho_s$ so that two profiles $i$ and $k$ with the same boundaries and vector parameters have the same $M_0$ and $m_t$. We denote their mass functions by $m_i$ and $m_k$ and their inner redshift factors by $d_i$ and $d_k$, respectively. For either profile, the integrand of Eq.~\eqref{eq:outer-redshift-bound} reads
\begin{equation*}
 \frac{m'}{r-2m}=\frac12\left[\frac1{r-2m}
 -\frac{\dd}{\dd r}\log\!\left(\frac{r-2m}{R_0}\right)\right].
\end{equation*}
Since $m_i(R_0)=m_k(R_0)=M_0$ and $m_i(R_t)=m_k(R_t)=m_t$, the logarithmic term gives the same boundary contribution in both cases. Subtracting the two integrals in Eq.~\eqref{eq:outer-redshift-bound}, we obtain
\begin{equation}
\log\frac{d_k}{d_i}=\int_{R_0}^{R_t}\frac{m_i(r)-m_k(r)}
{[r-2m_i(r)][r-2m_k(r)]}\,\mathrm{d}r .
\label{eq:equal-mass-concentration}
\end{equation}
If $m_i(r)>m_k(r)$ throughout $R_0<r<R_t$, we have $d_i<d_k$. Halo $i$ gives rise to a lower temperature and a larger critical impact parameter. If the mass functions cross, the integral determines their ordering.

Let us illustrate this result with the Hernquist and Jaffe solutions. For the same scale radius $a$, we put $y(r)=r/(r+a)$, $y_0=y(R_0)$ and $y_t=y(R_t)$. From Eqs.~\eqref{eq:profile-mass-H} and~\eqref{eq:profile-mass-J}, the halo contributions to the enclosed mass are proportional to $y^2-y_0^2$ and $y-y_0$, respectively. Fixing both $M_0$ and $m_t$ gives
\begin{equation}
 \frac{m_{H,c}(r)-M_0}{m_{J,c}(r)-M_0}
 =\frac{y(r)+y_0}{y_t+y_0}<1
 \quad (R_0<r<R_t).
 \label{eq:jaffe-hernquist-ratio}
\end{equation}
The Jaffe halo encloses more mass at every intermediate radius. Accordingly, Eq.~\eqref{eq:equal-mass-concentration} gives $d_{J,c}<d_{H,c}$ at any admissible density.

\begin{figure}[htbp]
\centering
\includegraphics[width=.86\linewidth]{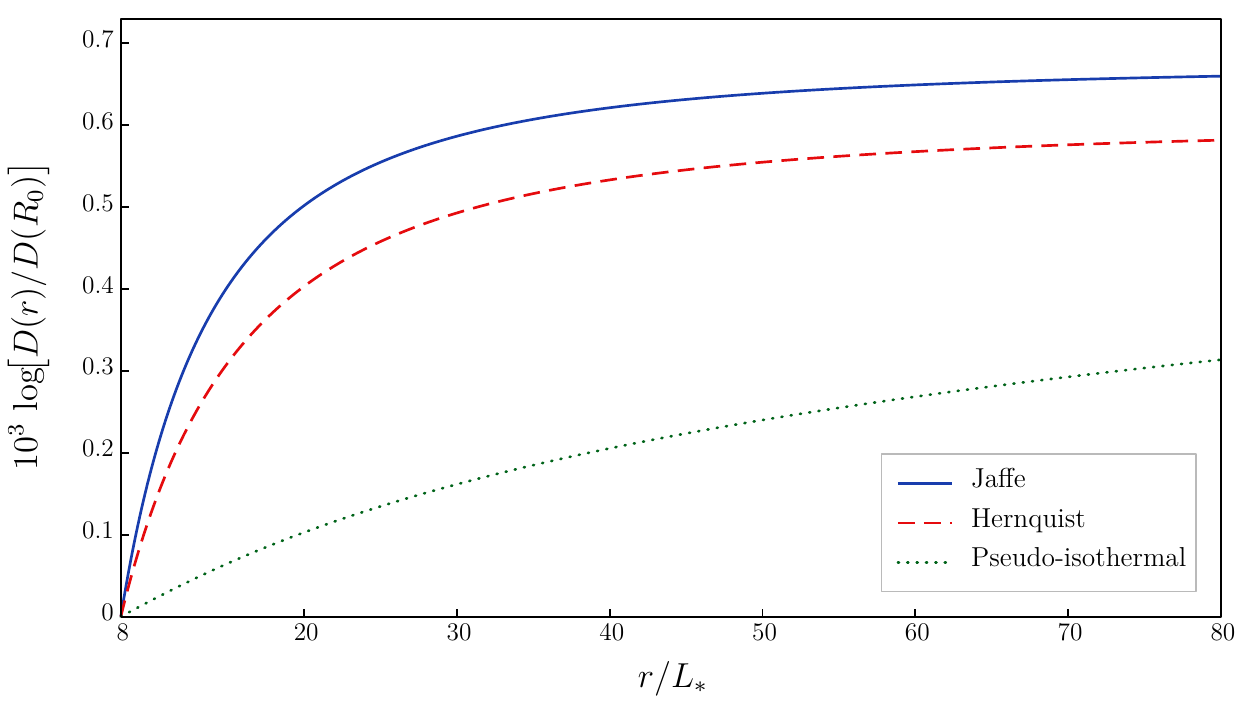}
\caption{Accumulated redshift across three halos with the same central mass $M_0=L_*$ and exterior mass $m_t=1.01L_*$. We use $(R_0,R_t,a)=(8,80,10)L_*$, $b=0.1$, $q=0.2$ and $Q_{\rm out}=0.1L_*$. Upon adjusting $\rho_s$ to keep both masses fixed, the curves for the three vector norms coincide for each halo.}
\label{fig:equalmass}
\end{figure}

Figure~\ref{fig:equalmass} illustrates this behavior for $M_0=L_*$ and $m_t=1.01L_*$. We choose $\rho_s=2(m_t-M_0)/(\mathcal K_c\mathcal M_{i,t})$ for each halo and each vector norm. Substituting this expression into the mass function, we obtain
\begin{equation*}
 m_{i,c}(r)=M_0+(m_t-M_0)\frac{\mathcal M_i(r)}{\mathcal M_{i,t}} .
\end{equation*}
Since $\chi_c$ cancels, the three configurations give the same redshift curve for each halo. Their temperatures, however, still differ by the factor $1/\sqrt{C_c}$ in Eq.~\eqref{eq:observables}.

The ordinate in Fig.~\ref{fig:equalmass} measures the redshift accumulated between $R_0$ and $r$. For an observer inside the halo, the angular radius also depends on the factor $\sqrt{F/f_0}$ in Eq.~\eqref{eq:observer-growth}. At $R_t$ the ordinate gives $-10^3\log d$. For these masses the Jaffe, Hernquist and pseudo-isothermal halos increase $b_{\rm crit}$ by $0.0660\%$, $0.0582\%$ and $0.0314\%$, respectively, relative to vacuum at the same $M_0$. The pseudo-isothermal halo gives the smallest change here and the largest in Table~\ref{tab:individual-thermal-optical}, where fixing $\rho_s$ assigns it more mass than the other two.

\FloatBarrier
\addtocontents{toc}{\protect\newpage}

%%%%%%%%%%%%%%%%%%%%%%%%%%%%%%%%%%%%%%%%%%%%%%%%%%%%%%%%%%%%%%%%%%%%%%%%%%%%%%%%%%%%%%%%%%%%%%%%%%%%%%%%%%%%%%%%%%%%%%%%%%%%%%%%%%%%%%%%%%%%%%%%%%%%%%%%%%%%%%%%%%%%%%%%%%%%%%%%%%%%%%%%%%%%%%%%%%%%%%%%%%%%%%%%%%%%%%%%%%%%%%%%%%%%%%%%%%%%%%%%%%%%%%%%%%%%%%%%%%%%%%%%%%%%%%%%%%%%%%%%%%%%%%%%%%%%%%%%%%%%%%%%%%%%%%%%%%%%%%%%%%%%%%%%%%%%%%%%%%%%%%%%%%%%%%%%%%%%%%%%%%%%%%%%%
\section{Expansion in the halo density}\label{sec:weakhalo}

For comparison with Refs.~\cite{Jha2025,Fonseca2026}, let us vary the density amplitude of the halo. We keep the full dependence on $M_0/r$ and $r/a$. In particular, the expansion also applies near the black hole, where $M_0/r$ need not be small. We first determine the corrections at fixed $M_0$. In Sec.~\ref{sec:compacthorizon} we express the same results in terms of the mass $m_t$ inferred from distant orbits.

%%%%%%%%%%%%%%%%%%%%%%%%%%%%%%%%%%%%%%%%%%%%%%%%%%%%%%%%%%%%%%%%%%%%%%%%%%%%%%%%%%%%%%%%%%%%%%%%%%%%%%%%%%%%%%%%%%%%%%%%%%%%%%%%%%%%%%%%%%%%%%%%%%%%%%%%%%%%%%%%%%%%%%%%%%%%%%%%%%%%%%%%%%%%%%%%%%%%%%%%%%%%%%%%%%%%%%%%%%%%%%%%%%%%%%%%%%%%%%%%%%%%%%%%%%%%%%%%%%%%%%%%%%%%%%%%%%%%%%%%%%%%%%%%%%%%%%%%%%%%%%%%%%%%%%%%%%%%%%%%%%%%%%%%%%%%%%%%%%%%%%%%%%%%%%%%%%%%%%%%%%%%%%%%%

\subsection{Expansion of the metric, vector and stresses}

Let us write $\rho_s=\varepsilon\bar\rho_s$, where $\varepsilon\geq0$ is dimensionless and $\bar\rho_s$ is fixed. For each profile we have $\rho_i=\varepsilon\bar\rho_i$, with $\bar\rho_i(r)=\bar\rho_s\mathfrak h_i(r/a)$. We keep the profile shape, $M_0$, $a$, $R_0$, $R_t$, $q$, $Q_{\rm out}$ and $s_c$ fixed and suppress the norm index where convenient. Since $m_i(r)=M_0+\varepsilon\mu_i(r)$, the radial function is exactly linear in $\varepsilon$,
\begin{equation}
 F_i(r)=f_0(r)-\frac{2\varepsilon\mu_i(r)}{r},
 \label{eq:weakExactF}
\end{equation}
where $f_0(r)=1-h/r$. By Eq.~\eqref{eq:profile-fields}, $\mu_i=\mathcal K_c\bar\rho_s\mathcal M_i/2$. Its derivative $\mu_i'=\mathcal K_c r^2\bar\rho_i/2$ determines the first correction to the redshift,
\begin{equation}
 \Psi_i(r)=\int_r^{R_t}\frac{\mu_i'(y)}{y-h}\,\dd y .
 \label{eq:weakCoefficients}
\end{equation}
Likewise, $\Psi_i=\mathcal K_c\bar\rho_s\Lambda_i/2$, where
\begin{equation}
 \Lambda_i(r)=\int_r^{R_t}\frac{y^2\mathfrak h_i(y/a)}{y-h}\,\dd y .
 \label{eq:compact-functions}
\end{equation}
The distinction between $\mathcal M_i$ and $\Lambda_i$ follows from their integration limits. The first counts the matter from $R_0$ to $r$, while the second accounts for the redshift from $r$ to $R_t$. We evaluate both functions in Sec.~\ref{sec:weakmetrics}.

Expanding the denominator in Eq.~\eqref{eq:trace} yields
\begin{equation}
 \log D_i(r)=-\sum_{n=0}^{\infty}2^n\varepsilon^{n+1}
 \int_r^{R_t}\frac{\mu_i(y)^n\mu_i'(y)}{(y-h)^{n+1}}\,\dd y .
 \label{eq:weakExactSeries}
\end{equation}
The first term gives $D_i(r)=1-\varepsilon\Psi_i(r)+O(\varepsilon^2)$. The series converges uniformly on $[R_0,R_t]$ if the supremum $\eta$ of $2\varepsilon\mu_i(r)/(r-h)$ on this interval is less than unity. In the domain of Eq.~\eqref{eq:domain}, $F_i>2/3$ implies $2\varepsilon\mu_i/(r-h)=1-F_i/f_0<1/3$.

Interchanging the order of integration in Eq.~\eqref{eq:weakCoefficients} gives the first correction to $U$ through the identity
\begin{equation}
\int_r^{R_t}\Psi_i(y)\,\mathrm{d}y=\mu_i(R_t)-\mu_i(r)-(r-h)\Psi_i(r).\label{eq:weakVectorIdentity}
\end{equation}
Since $A=FD^2$, both contributions enter the lapse through $\mathscr X_i=\mathcal M_i/r+f_0\Lambda_i$. Likewise, Eq.~\eqref{eq:weakVectorIdentity} gives $\mathscr Y_i=\mathcal M_{i,t}-\mathcal M_i-(r-h)\Lambda_i$ for the temporal field. The functions $\Lambda_i$ and $\mathscr X_i$ have dimensions of length squared, while $\mathcal M_i$ and $\mathscr Y_i$ have dimensions of length cubed. Denoting the fields truncated after the linear term by a superscript $[1]$, we find
\begin{equation}
\begin{aligned}
 A_{i,c}^{[1]}&=f_0-\varepsilon\mathcal K_c\bar\rho_s\mathscr X_i,\\
 B_{i,c}^{[1]}&=\frac{C_c}{f_0}\left(1+\frac{\varepsilon\mathcal K_c\bar\rho_s\mathcal M_i}{r-h}\right),\\
 U_{i,c}^{[1]}&=q+\frac{Q_{\rm out}}{r}+\frac{\varepsilon q\mathcal K_c\bar\rho_s}{2r}\mathscr Y_i .
\end{aligned}\label{eq:weakFields}
\end{equation}
A hat on a quantity carrying $[1]$ indicates that we evaluate it directly from the truncated metric, without a further expansion. Imposing the norm on the one-form gives
\begin{equation}
\widehat{\boldsymbol{b}}_i^{[1]}=U_i^{[1]}\,\mathrm{d}t+\sqrt{\frac{B_i^{[1]}}{A_i^{[1]}}}\sqrt{(U_i^{[1]})^2+s_cA_i^{[1]}}\,\mathrm{d}r.\label{eq:weakCovector}
\end{equation}
On a smooth interval where the radicand stays positive, the dynamical residuals start at $O(\varepsilon^2)$. The radial pressure remains zero, $p_{r,i}=0$. For the tangential pressure and the multiplier we find
\begin{equation}
\begin{aligned}
 p_{t,i}&=\frac{\varepsilon\bar\rho_i(r)h}{4(r-h)}+O(\varepsilon^2),\\
 \lambda_i&=\frac{\kappa\varepsilon\bar\rho_i(r)(2r-3h)}{8\mathcal L_c(r-h)}+O(\varepsilon^2).
\end{aligned}
\label{eq:weakMatter}
\end{equation}
At this order the pressure is independent of the norm, whereas the multiplier already depends on $\mathcal L_c$.

%%%%%%%%%%%%%%%%%%%%%%%%%%%%%%%%%%%%%%%%%%%%%%%%%%%%%%%%%%%%%%%%%%%%%%%%%%%%%%%%%%%%%%%%%%%%%%%%%%%%%%%%%%%%%%%%%%%%%%%%%%%%%%%%%%%%%%%%%%%%%%%%%%%%%%%%%%%%%%%%%%%%%%%%%%%%%%%%%%%%%%%%%%%%%%%%%%%%%%%%%%%%%%%%%%%%%%%%%%%%%%%%%%%%%%%%%%%%%%%%%%%%%%%%%%%%%%%%%%%%%%%%%%%%%%%%%%%%%%%%%%%%%%%%%%%%%%%%%%%%%%%%%%%%%%%%%%%%%%%%%%%%%%%%%%%%%%%%%%%%%%%%%%%%%%%%%%%%%%%%%%%%%%%%%
\subsection{Nine spherical line elements in closed form}\label{sec:weakmetrics}

Let us now write the line elements explicitly on $R_0\leq r\leq R_t$. We put $w=h/a$, so that $f_0=1-w/x$, and use the dimensionless density parameter $\delta_c=\varepsilon\mathcal K_c\bar\rho_s a^2/2$ from Sec.~\ref{sec:domain}. To display both boundaries in each solution, we introduce two differences for any function $g$ of $x$,
\begin{equation}
 \begin{aligned}
 \Delta_0[g]&=g(x)-g(x_0),\\
 \Delta_t[g]&=g(x_t)-g(x).
 \end{aligned}
 \label{eq:weak-differences}
\end{equation}
For instance, $\Delta_0[x/(1+x)]=(x-x_0)/[(1+x)(1+x_0)]$ for the Jaffe halo. Only the function inside the brackets is evaluated at the two radii. Let $P_i$ be a dimensionless primitive with $\dd P_i/\dd x=x^2\mathfrak h_i(x)/(x-w)$ at fixed $w$. Unlike the polynomials $\mathcal P_i$ in Sec.~\ref{sec:profiles}, these functions enter only through endpoint differences. In particular, $\varepsilon\mu_i=\delta_c a\,\Delta_0[\mathcal H_i]$ and $\varepsilon\Psi_i=\delta_c\Delta_t[P_i]$. The temporal component of the bumblebee field reads
\begin{equation}
 U_{i,c}^{[1]}=q+\frac{Q_{\rm out}}r+
 \frac{q\delta_c}{x}\left\{\Delta_t[\mathcal H_i]-(x-w)\Delta_t[P_i]\right\}.
 \label{eq:weak-U-closed}
\end{equation}
Equation~\eqref{eq:weakCovector} fixes the radial component. The three choices of $C_c$ and $\chi_c$ entering the solutions are given in Table~\ref{tab:causal-response}.

In all nine metrics the mass correction vanishes at $R_0$, where the redshift correction is largest. At $R_t$ the redshift correction vanishes and the mass reaches $m_t$. In the limit of vanishing Lorentz violation, $C_c$ and $\chi_c$ tend to unity, giving the first density correction to each of the GR metrics in Table~\ref{tab:grlimits}.

The Hernquist, Jaffe and Navarro--Frenk--White profiles share the logarithmic term $\ell_w(x)=\log[(x-w)/(1+x)]$.

%%%%%%%%%%%%%%%%%%%%%%%%%%%%%%%%%%%%%%%%%%%%%%%%%%%%%%%%%%%%%%%%%%%%%%%%%%%%%%%%%%%%%%%%%%%%%%%%%%%%%%%%%%%%%%%%%%%%%%%%%%%%%%%%%%%%%%%%%%%%%%%%%%%%%%%%%%%%%%%%%%%%%%%%%%%%%%%%%%%%%%%%%%%%%%%%%%%%%%%%%%%%%%%%%%%%%%%%%%%%%%%%%%%%%%%%%%%%%%%%%%%%%%%%%%%%%%%%%%%%%%%%%%%%%%%%%%%%%%%%%%%%%%%%%%%%%%%%%%%%%%%%%%%%%%%%%%%%%%%%%%%%%%%%%%%%%%%%%%%%%%%%%%%%%%%%%%%%%%%%%%%%%%%%%

\subsubsection{Hernquist halo}\label{sec:expanded-H}

Integrating $x/[(1+x)^3(x-w)]$, we obtain
\begin{equation}
 P_H(x)=\frac{w\,\ell_w(x)}{(1+w)^3}
 +\frac{w}{(1+w)^2(1+x)}-\frac{1}{2(1+w)(1+x)^2}.
 \label{eq:weakPH}
\end{equation}
The line element reads
\begin{equation}
\begin{aligned}
 (\dd s_{H,c}^2)^{[1]}={}&-f_0\left\{1-2\delta_c\left(\displaystyle \frac{1}{x-w}\Delta_0\!\left[\frac{x^2}{2(1+x)^2}\right]
 +\Delta_t[P_H]\right)\right\}\dd t^2\\
 &+\frac{C_c}{f_0}\left\{1+2\delta_c \frac{1}{x-w}\Delta_0\!\left[\frac{x^2}{2(1+x)^2}\right]\right\}\dd r^2+r^2\dd\Omega^2 .
\end{aligned}
\label{eq:linear-H}
\end{equation}

%%%%%%%%%%%%%%%%%%%%%%%%%%%%%%%%%%%%%%%%%%%%%%%%%%%%%%%%%%%%%%%%%%%%%%%%%%%%%%%%%%%%%%%%%%%%%%%%%%%%%%%%%%%%%%%%%%%%%%%%%%%%%%%%%%%%%%%%%%%%%%%%%%%%%%%%%%%%%%%%%%%%%%%%%%%%%%%%%%%%%%%%%%%%%%%%%%%%%%%%%%%%%%%%%%%%%%%%%%%%%%%%%%%%%%%%%%%%%%%%%%%%%%%%%%%%%%%%%%%%%%%%%%%%%%%%%%%%%%%%%%%%%%%%%%%%%%%%%%%%%%%%%%%%%%%%%%%%%%%%%%%%%%%%%%%%%%%%%%%%%%%%%%%%%%%%%%%%%%%%%%%%%%%%%

\subsubsection{Jaffe halo}\label{sec:expanded-J}

The primitive is $P_J(x)=\ell_w(x)/(1+w)^2+1/[(1+w)(1+x)]$. We obtain
\begin{equation}
\begin{aligned}
 (\dd s_{J,c}^2)^{[1]}={}&-f_0\left\{1-2\delta_c\left(\displaystyle \frac{1}{x-w}\Delta_0\!\left[\frac{x}{1+x}\right]
 +\Delta_t[P_J]\right)\right\}\dd t^2\\
 &+\frac{C_c}{f_0}\left\{1+2\delta_c \frac{1}{x-w}\Delta_0\!\left[\frac{x}{1+x}\right]\right\}\dd r^2+r^2\dd\Omega^2 .
\end{aligned}
\label{eq:linear-J}
\end{equation}

%%%%%%%%%%%%%%%%%%%%%%%%%%%%%%%%%%%%%%%%%%%%%%%%%%%%%%%%%%%%%%%%%%%%%%%%%%%%%%%%%%%%%%%%%%%%%%%%%%%%%%%%%%%%%%%%%%%%%%%%%%%%%%%%%%%%%%%%%%%%%%%%%%%%%%%%%%%%%%%%%%%%%%%%%%%%%%%%%%%%%%%%%%%%%%%%%%%%%%%%%%%%%%%%%%%%%%%%%%%%%%%%%%%%%%%%%%%%%%%%%%%%%%%%%%%%%%%%%%%%%%%%%%%%%%%%%%%%%%%%%%%%%%%%%%%%%%%%%%%%%%%%%%%%%%%%%%%%%%%%%%%%%%%%%%%%%%%%%%%%%%%%%%%%%%%%%%%%%%%%%%%%%%%%%

\subsubsection{Plummer halo}\label{sec:expanded-P}

Let $s_x=\sqrt{1+x^2}$ and $s_w=\sqrt{1+w^2}$. In terms of the variable $\upsilon=x+s_x$ of Sec.~\ref{sol:P}, the King--type and Plummer halos share a logarithmic term. Putting
\begin{equation}
 P_K(x)=\frac{wx-1}{s_xs_w^2}+\frac{w^2}{s_w^3}
 \log\frac{\upsilon-w-s_w}{\upsilon-w+s_w},
 \label{eq:weakPK}
\end{equation}
we find $P_P(x)=[P_K(x)+1/s_x-(1+wx^3)/(3s_x^3)]/s_w^2$. Indeed, differentiating with respect to $x$ gives $s_w^2 P_P'=P_K'-x^2(x+w)/s_x^5$. Since $x>w$, the argument of the logarithm is positive. The Plummer solution reads
\begin{equation}
\begin{aligned}
 (\dd s_{P,c}^2)^{[1]}={}&-f_0\left\{1-2\delta_c\left(\displaystyle \frac{1}{x-w}\Delta_0\!\left[\frac{x^3}{3s_x^3}\right]
 +\Delta_t[P_P]\right)\right\}\dd t^2\\
 &+\frac{C_c}{f_0}\left\{1+2\delta_c \frac{1}{x-w}\Delta_0\!\left[\frac{x^3}{3s_x^3}\right]\right\}\dd r^2+r^2\dd\Omega^2 .
\end{aligned}
\label{eq:linear-P}
\end{equation}

%%%%%%%%%%%%%%%%%%%%%%%%%%%%%%%%%%%%%%%%%%%%%%%%%%%%%%%%%%%%%%%%%%%%%%%%%%%%%%%%%%%%%%%%%%%%%%%%%%%%%%%%%%%%%%%%%%%%%%%%%%%%%%%%%%%%%%%%%%%%%%%%%%%%%%%%%%%%%%%%%%%%%%%%%%%%%%%%%%%%%%%%%%%%%%%%%%%%%%%%%%%%%%%%%%%%%%%%%%%%%%%%%%%%%%%%%%%%%%%%%%%%%%%%%%%%%%%%%%%%%%%%%%%%%%%%%%%%%%%%%%%%%%%%%%%%%%%%%%%%%%%%%%%%%%%%%%%%%%%%%%%%%%%%%%%%%%%%%%%%%%%%%%%%%%%%%%%%%%%%%%%%%%%%%

\subsubsection{Navarro--Frenk--White halo}\label{sec:expanded-N}

For $P_N(x)=w\ell_w(x)/(1+w)^2-1/[(1+w)(1+x)]$, we have
\begin{equation}
\begin{aligned}
 (\dd s_{N,c}^2)^{[1]}={}&-f_0\left\{1-2\delta_c\left(\displaystyle \frac{1}{x-w}\Delta_0\!\left[\log(1+x)-\frac{x}{1+x}\right]
 +\Delta_t[P_N]\right)\right\}\dd t^2\\
 &+\frac{C_c}{f_0}\left\{1+2\delta_c \frac{1}{x-w}\Delta_0\!\left[\log(1+x)-\frac{x}{1+x}\right]\right\}\dd r^2+r^2\dd\Omega^2 .
\end{aligned}
\label{eq:linear-N}
\end{equation}

%%%%%%%%%%%%%%%%%%%%%%%%%%%%%%%%%%%%%%%%%%%%%%%%%%%%%%%%%%%%%%%%%%%%%%%%%%%%%%%%%%%%%%%%%%%%%%%%%%%%%%%%%%%%%%%%%%%%%%%%%%%%%%%%%%%%%%%%%%%%%%%%%%%%%%%%%%%%%%%%%%%%%%%%%%%%%%%%%%%%%%%%%%%%%%%%%%%%%%%%%%%%%%%%%%%%%%%%%%%%%%%%%%%%%%%%%%%%%%%%%%%%%%%%%%%%%%%%%%%%%%%%%%%%%%%%%%%%%%%%%%%%%%%%%%%%%%%%%%%%%%%%%%%%%%%%%%%%%%%%%%%%%%%%%%%%%%%%%%%%%%%%%%%%%%%%%%%%%%%%%%%%%%%%%

\subsubsection{Moore halo}\label{sec:expanded-M}

With $\tau_x=\sqrt{x}$ and $\tau_w=\sqrt{w}$, we integrate $2\tau_x^2/[(\tau_x^2-w)(1+\tau_x^3)]$ with respect to $\tau_x$. To include $h=a$ in the same expression, let $L(y)=\log(1+y)/y$ for $y>-1$ with $y\ne0$ and $L(0)=1$. Combining the logarithms, we obtain
\begin{equation}
\begin{aligned}
 P_M(x)={}&\frac{\tau_w}{1+\tau_w^3}\log\frac{\tau_x-\tau_w}{\tau_x+1}
 +\frac{2w+1}{3(1+w+w^2)}\log\frac{(\tau_x+1)^2}{\tau_x^2-\tau_x+1}\\
 &+\frac{\tau_w\,L\bigl((\tau_w-1)/(\tau_x+1)\bigr)}{(1+\tau_w+\tau_w^2)(\tau_x+1)}
 +\frac{2}{\sqrt3\,(1+w+w^2)}\arctan\frac{2\tau_x-1}{\sqrt3}.
\end{aligned}
\label{eq:weakPM}
\end{equation}
The corresponding metric is
\begin{equation}
\begin{aligned}
 (\dd s_{M,c}^2)^{[1]}={}&-f_0\left\{1-2\delta_c\left(\displaystyle \frac{1}{x-w}\Delta_0\!\left[\frac{2}{3}\log(1+x^{3/2})\right]
 +\Delta_t[P_M]\right)\right\}\dd t^2\\
 &+\frac{C_c}{f_0}\left\{1+2\delta_c \frac{1}{x-w}\Delta_0\!\left[\frac{2}{3}\log(1+x^{3/2})\right]\right\}\dd r^2+r^2\dd\Omega^2 .
\end{aligned}
\label{eq:linear-M}
\end{equation}

%%%%%%%%%%%%%%%%%%%%%%%%%%%%%%%%%%%%%%%%%%%%%%%%%%%%%%%%%%%%%%%%%%%%%%%%%%%%%%%%%%%%%%%%%%%%%%%%%%%%%%%%%%%%%%%%%%%%%%%%%%%%%%%%%%%%%%%%%%%%%%%%%%%%%%%%%%%%%%%%%%%%%%%%%%%%%%%%%%%%%%%%%%%%%%%%%%%%%%%%%%%%%%%%%%%%%%%%%%%%%%%%%%%%%%%%%%%%%%%%%%%%%%%%%%%%%%%%%%%%%%%%%%%%%%%%%%%%%%%%%%%%%%%%%%%%%%%%%%%%%%%%%%%%%%%%%%%%%%%%%%%%%%%%%%%%%%%%%%%%%%%%%%%%%%%%%%%%%%%%%%%%%%%%%

\subsubsection{King--type halo}\label{sec:expanded-K}

With $s_x=\sqrt{1+x^2}$ and $P_K$ given by Eq.~\eqref{eq:weakPK}, the solution reads
\begin{equation}
\begin{aligned}
 (\dd s_{K,c}^2)^{[1]}={}&-f_0\left\{1-2\delta_c\left(\displaystyle \frac{1}{x-w}\Delta_0\!\left[\operatorname{arsinh}x-x/s_x\right]
 +\Delta_t[P_K]\right)\right\}\dd t^2\\
 &+\frac{C_c}{f_0}\left\{1+2\delta_c \frac{1}{x-w}\Delta_0\!\left[\operatorname{arsinh}x-x/s_x\right]\right\}\dd r^2+r^2\dd\Omega^2 .
\end{aligned}
\label{eq:linear-K}
\end{equation}

%%%%%%%%%%%%%%%%%%%%%%%%%%%%%%%%%%%%%%%%%%%%%%%%%%%%%%%%%%%%%%%%%%%%%%%%%%%%%%%%%%%%%%%%%%%%%%%%%%%%%%%%%%%%%%%%%%%%%%%%%%%%%%%%%%%%%%%%%%%%%%%%%%%%%%%%%%%%%%%%%%%%%%%%%%%%%%%%%%%%%%%%%%%%%%%%%%%%%%%%%%%%%%%%%%%%%%%%%%%%%%%%%%%%%%%%%%%%%%%%%%%%%%%%%%%%%%%%%%%%%%%%%%%%%%%%%%%%%%%%%%%%%%%%%%%%%%%%%%%%%%%%%%%%%%%%%%%%%%%%%%%%%%%%%%%%%%%%%%%%%%%%%%%%%%%%%%%%%%%%%%%%%%%%%

\subsubsection{Pseudo-isothermal halo}\label{sec:expanded-I}

The redshift integral gives
\begin{equation}
 P_I(x)=\frac{w^2\log(x-w)+\tfrac12\log(1+x^2)+w\arctan x}{1+w^2}.
 \label{eq:weakPI}
\end{equation}
Since $P_I(x)\sim\log x$ for large $x$, the redshift would diverge if we removed the outer boundary. We find
\begin{equation}
\begin{aligned}
 (\dd s_{I,c}^2)^{[1]}={}&-f_0\left\{1-2\delta_c\left(\displaystyle \frac{1}{x-w}\Delta_0\!\left[x-\arctan x\right]
 +\Delta_t[P_I]\right)\right\}\dd t^2\\
 &+\frac{C_c}{f_0}\left\{1+2\delta_c \frac{1}{x-w}\Delta_0\!\left[x-\arctan x\right]\right\}\dd r^2+r^2\dd\Omega^2 .
\end{aligned}
\label{eq:linear-I}
\end{equation}

%%%%%%%%%%%%%%%%%%%%%%%%%%%%%%%%%%%%%%%%%%%%%%%%%%%%%%%%%%%%%%%%%%%%%%%%%%%%%%%%%%%%%%%%%%%%%%%%%%%%%%%%%%%%%%%%%%%%%%%%%%%%%%%%%%%%%%%%%%%%%%%%%%%%%%%%%%%%%%%%%%%%%%%%%%%%%%%%%%%%%%%%%%%%%%%%%%%%%%%%%%%%%%%%%%%%%%%%%%%%%%%%%%%%%%%%%%%%%%%%%%%%%%%%%%%%%%%%%%%%%%%%%%%%%%%%%%%%%%%%%%%%%%%%%%%%%%%%%%%%%%%%%%%%%%%%%%%%%%%%%%%%%%%%%%%%%%%%%%%%%%%%%%%%%%%%%%%%%%%%%%%%%%%%%

\subsubsection{Burkert halo}\label{sec:expanded-B}

Partial fractions give
\begin{equation}
 P_B(x)=\frac{4w^2\log(x-w)-2(1+w^2)\log(1+x)+(1-w^2)\log(1+x^2)+2(1+w)^2\arctan x}
 {4(1+w)(1+w^2)} .
 \label{eq:weakPB}
\end{equation}
Accordingly, the line element reads
\begin{equation}
\begin{aligned}
 (\dd s_{B,c}^2)^{[1]}={}&-f_0\left\{1-2\delta_c\left(\displaystyle \frac{1}{x-w}\Delta_0\!\left[\tfrac14\log[(1+x)^2(1+x^2)]-\tfrac12\arctan x\right]
 +\Delta_t[P_B]\right)\right\}\dd t^2\\
 &+\frac{C_c}{f_0}\left\{1+2\delta_c \frac{1}{x-w}\Delta_0\!\left[\tfrac14\log[(1+x)^2(1+x^2)]-\tfrac12\arctan x\right]\right\}\dd r^2+r^2\dd\Omega^2 .
\end{aligned}
\label{eq:linear-B}
\end{equation}

%%%%%%%%%%%%%%%%%%%%%%%%%%%%%%%%%%%%%%%%%%%%%%%%%%%%%%%%%%%%%%%%%%%%%%%%%%%%%%%%%%%%%%%%%%%%%%%%%%%%%%%%%%%%%%%%%%%%%%%%%%%%%%%%%%%%%%%%%%%%%%%%%%%%%%%%%%%%%%%%%%%%%%%%%%%%%%%%%%%%%%%%%%%%%%%%%%%%%%%%%%%%%%%%%%%%%%%%%%%%%%%%%%%%%%%%%%%%%%%%%%%%%%%%%%%%%%%%%%%%%%%%%%%%%%%%%%%%%%%%%%%%%%%%%%%%%%%%%%%%%%%%%%%%%%%%%%%%%%%%%%%%%%%%%%%%%%%%%%%%%%%%%%%%%%%%%%%%%%%%%%%%%%%%%

\subsubsection{Einasto halo}\label{sec:expanded-E}

For any $\alpha_E>0$, let $k_E=2/\alpha_E$, $t_x=k_E x^{\alpha_E}$ and $c_E=e^{k_E}/(\alpha_E k_E^{3/\alpha_E})$. With $\mathcal H_E(x)=c_E\gamma(3/\alpha_E,t_x)$, we obtain
\begin{equation}
\begin{aligned}
 (\dd s_{E,c}^2)^{[1]}={}&-f_0\left\{1-2\delta_c\left(\displaystyle \frac{c_E}{x-w}\Delta_0\!\left[\gamma(3/\alpha_E,t_x)\right]
 +\Delta_t[P_E]\right)\right\}\dd t^2\\
 &+\frac{C_c}{f_0}\left\{1+2\delta_c \frac{c_E}{x-w}\Delta_0\!\left[\gamma(3/\alpha_E,t_x)\right]\right\}\dd r^2+r^2\dd\Omega^2 .
\end{aligned}
\label{eq:linear-E}
\end{equation}
For $\alpha_E=1/2$, as in Table~\ref{tab:individual-thermal-optical}, the redshift involves only the exponential integral $\operatorname{Ei}(-y)=-\int_y^\infty e^{-t}\dd t/t$ for $y>0$. In terms of $\tau_x=\sqrt{x}$ and $\tau_w=\sqrt w$, it reads
\begin{equation}
\begin{aligned}
 e^{-4}P_E(x)={}&-e^{-4\tau_x}\left[\frac{\tau_x^3}{2}+
 \frac{3\tau_x^2}{8}+\frac{3\tau_x}{16}+\frac3{64}
 +w\left(\frac{\tau_x}{2}+\frac18\right)\right]\\
 &+w^2\Bigl\{e^{-4\tau_w}\operatorname{Ei}[-4(\tau_x-\tau_w)]
 +e^{4\tau_w}\operatorname{Ei}[-4(\tau_x+\tau_w)]\Bigr\}.
\end{aligned}\label{eq:weakEinastoHalf}
\end{equation}
Both arguments are negative throughout the halo. For an arbitrary $\alpha_E>0$, we can express $P_E$ in terms of the upper incomplete $H$-function~\cite{Srivastava2018IH},
\begin{equation}
 P_E(x)=\frac{c_E}{w}\,
 \Gamma_{2,1}^{1,2}\!\left[
 -\frac{1}{w k_E^{1/\alpha_E}}\,
 \left|\begin{array}{l}
 (1-3/\alpha_E,1/\alpha_E,t_x),\ (0,1)\\
 (0,1)
 \end{array}\right.\right].
 \label{eq:weakEinastoGeneral}
\end{equation}
Appendix~\ref{app:primitives} gives the real continuation in Eq.~\eqref{eq:weakEinastoGeneral}, a finite sum for $\alpha_E=1/n_E$ with $n_E$ a positive integer, and a convergent representation for numerical purposes.

%%%%%%%%%%%%%%%%%%%%%%%%%%%%%%%%%%%%%%%%%%%%%%%%%%%%%%%%%%%%%%%%%%%%%%%%%%%%%%%%%%%%%%%%%%%%%%%%%%%%%%%%%%%%%%%%%%%%%%%%%%%%%%%%%%%%%%%%%%%%%%%%%%%%%%%%%%%%%%%%%%%%%%%%%%%%%%%%%%%%%%%%%%%%%%%%%%%%%%%%%%%%%%%%%%%%%%%%%%%%%%%%%%%%%%%%%%%%%%%%%%%%%%%%%%%%%%%%%%%%%%%%%%%%%%%%%%%%%%%%%%%%%%%%%%%%%%%%%%%%%%%%%%%%%%%%%%%%%%%%%%%%%%%%%%%%%%%%%%%%%%%%%%%%%%%%%%%%%%%%%%%%%%%%%

\subsection{Dependence on the vector norm}\label{sec:compactcausal}

For two norm choices $c$ and $c^{\prime}$ with the same halo and boundary data, Eq.~\eqref{eq:weakFields} gives
\begin{equation}
\begin{aligned}
A_{i,c}^{[1]}-A_{i,c^{\prime}}^{[1]}&=-\varepsilon\kappa\bar\rho_s(\chi_c-\chi_{c^{\prime}})\mathscr X_i,\\ U_{i,c}^{[1]}-U_{i,c^{\prime}}^{[1]}&=\frac{\varepsilon\kappa q\bar\rho_s}{2r}(\chi_c-\chi_{c^{\prime}})\mathscr Y_i,\\ B_{i,c}^{[1]}-B_{i,c^{\prime}}^{[1]}&=\frac{C_c-C_{c^{\prime}}}{f_0}+\frac{\varepsilon\kappa\bar\rho_s\mathcal M_i}{f_0(r-h)}(C_c\chi_c-C_{c^{\prime}}\chi_{c^{\prime}}).
\end{aligned}\label{eq:compact-causal-differences}
\end{equation}
These identities hold exactly for the truncated fields and reproduce the differences of the full solutions up to $O(\varepsilon^2)$. For $b,q>0$ in the common domain, we have
\begin{equation}
\begin{aligned}
 \chi_- -\chi_{\rm n}&=\frac{\kappa^2b^2q^2}{2(2-\kappa b^2)}>0,\\
 \chi_{\rm n}-\chi_+&=\frac{\kappa^2b^2q^2}{2(2+\kappa b^2)}>0 .
\end{aligned}
\label{eq:compact-response-order}
\end{equation}
For a positive density, the mass and redshift terms give $\mathscr X_i>0$ inside the halo. Moreover, $\mathscr Y_i=\int_r^{R_t}\Lambda_i(y)\,\dd y$ is positive up to the outer edge, where $\mathscr Y_i(R_t)=0$. For $\varepsilon>0$ and $R_0\leq r<R_t$ we obtain
\begin{equation}
\begin{aligned}
 A_{i,-}^{[1]}&<A_{i,\rm n}^{[1]}<A_{i,+}^{[1]},\\
 U_{i,-}^{[1]}&>U_{i,\rm n}^{[1]}>U_{i,+}^{[1]} .
\end{aligned}
\label{eq:compact-field-order}
\end{equation}
In fact, the same ordering holds for the exact $A$ and $U$ at fixed $M_0$. The function $F$ decreases with $\chi$ and the argument leading to Eq.~\eqref{eq:centralmass-redshift-derivative} applies with $R_0$ replaced by any $r<R_t$ in the lower integration limit. Accordingly $D$ decreases with $\chi$ and $U$ increases by Eq.~\eqref{eq:masterexact}. At $R_t$ the three values of $U$ agree. The ordering of $B/C$ follows that of $\chi$ for $r>R_0$, while the factor $C$ has the reverse ordering.

%%%%%%%%%%%%%%%%%%%%%%%%%%%%%%%%%%%%%%%%%%%%%%%%%%%%%%%%%%%%%%%%%%%%%%%%%%%%%%%%%%%%%%%%%%%%%%%%%%%%%%%%%%%%%%%%%%%%%%%%%%%%%%%%%%%%%%%%%%%%%%%%%%%%%%%%%%%%%%%%%%%%%%%%%%%%%%%%%%%%%%%%%%%%%%%%%%%%%%%%%%%%%%%%%%%%%%%%%%%%%%%%%%%%%%%%%%%%%%%%%%%%%%%%%%%%%%%%%%%%%%%%%%%%%%%%%%%%%%%%%%%%%%%%%%%%%%%%%%%%%%%%%%%%%%%%%%%%%%%%%%%%%%%%%%%%%%%%%%%%%%%%%%%%%%%%%%%%%%%%%%%%%%%%%

\subsection{Accuracy and matching at the halo edges}

For a given halo and vector norm, let $\zeta=\varepsilon\Psi_i(R_0)$ and assume $\eta<1$. Since the density is positive, Eq.~\eqref{eq:weakExactSeries} gives
\begin{equation}
 0\leq-\log D_i-\varepsilon\Psi_i\leq\frac{\eta\varepsilon\Psi_i}{1-\eta}.
 \label{eq:weakControl}
\end{equation}
Writing $E_D=\zeta^2/2+\eta\zeta/(1-\eta)$, we find the following uniform bounds on $[R_0,R_t]$,
\begin{equation}
\begin{aligned}
 |D_i-(1-\varepsilon\Psi_i)|&\leq E_D,\\
 \frac{|A_i-A_i^{[1]}|}{f_0}&\leq2\zeta^2+\frac{2\eta\zeta}{1-\eta}+2\eta\zeta,\\
 \frac{|B_i-B_i^{[1]}|}{B_i}&\leq\eta^2,\\
 |U_i-U_i^{[1]}|&\leq\frac{|q|(R_t-r)}r E_D .
\end{aligned}
\label{eq:weakErrors}
\end{equation}
Since $\eta\leq2\zeta$, a small integrated halo potential controls both the radial mass correction and the redshift. The sufficient condition $\zeta<1/4$ also keeps the approximate metric Lorentzian. With $q\geq b$ and $Q_{\rm out}\geq0$, the reality conditions used for the complete covector continue to hold there.

A profile-independent estimate follows from the bound $r^2\rho_i\leq\rho_sa^2$ established in Sec.~\ref{sec:matching}. Since $\varepsilon\mu_i'\leq\delta_c$, we obtain
\begin{equation}
\begin{aligned}
 \eta&\leq2\delta_c\frac{R_t-R_0}{R_t-h},\\
 \zeta&\leq\delta_c\log\frac{R_t-h}{R_0-h}.
\end{aligned}
\label{eq:weakCommonBounds}
\end{equation}
Using the largest density response $\chi_-$ in Eq.~\eqref{eq:weakCommonBounds} gives bounds valid for all nine profiles and all three norms.

At the outer boundary, $\varepsilon\mu_i(R_t)=\Delta_{i,c}$ is the halo contribution to $m_t$ in Eq.~\eqref{eq:horizon-mass-relation}. In the outer vacuum $D=1$ and $U=q+Q_{\rm out}/r$. At the inner edge $d=1-\zeta+O(\varepsilon^2)$. Substituting Eq.~\eqref{eq:weakVectorIdentity} into Eq.~\eqref{eq:charge-match}, we obtain
\begin{equation}
 Q_{\rm in}=Q_{\rm out}+q(\Delta_{i,c}+h\zeta)+O(\varepsilon^2).
 \label{eq:weakInnerMatching}
\end{equation}

%%%%%%%%%%%%%%%%%%%%%%%%%%%%%%%%%%%%%%%%%%%%%%%%%%%%%%%%%%%%%%%%%%%%%%%%%%%%%%%%%%%%%%%%%%%%%%%%%%%%%%%%%%%%%%%%%%%%%%%%%%%%%%%%%%%%%%%%%%%%%%%%%%%%%%%%%%%%%%%%%%%%%%%%%%%%%%%%%%%%%%%%%%%%%%%%%%%%%%%%%%%%%%%%%%%%%%%%%%%%%%%%%%%%%%%%%%%%%%%%%%%%%%%%%%%%%%%%%%%%%%%%%%%%%%%%%%%%%%%%%%%%%%%%%%%%%%%%%%%%%%%%%%%%%%%%%%%%%%%%%%%%%%%%%%%%%%%%%%%%%%%%%%%%%%%%%%%%%%%%%%%%%%%%%

\subsection{Horizon, Hawking temperature and photon capture}\label{sec:compacthorizon}

Let us determine the event horizon of the nine expanded solutions. For brevity, we suppress $i$ and $c$ on $\mu$, $\Psi$ and $\zeta$. Inside $R_0$ their common form is
\begin{equation}
 (\dd s_{\rm in}^2)^{[1]}=-(1-2\zeta)\left(1-\frac hr\right)\dd t^2
 +\frac{C_c\,\dd r^2}{1-h/r}+r^2\dd\Omega^2 ,
 \label{eq:compact-cavity-horizon}
\end{equation}
where $\zeta=\delta_c[P_i(x_t)-P_i(x_0)]$. In the outer vacuum we have
\begin{equation}
 (\dd s_{\rm out}^2)^{[1]}=-\left(1-\frac{2m_t}r\right)\dd t^2
 +\frac{C_c}{f_0}\left(1+\frac{2\Delta_{i,c}}{r-h}\right)\dd r^2+r^2\dd\Omega^2 .
 \label{eq:compact-outer-horizon}
\end{equation}
Since $2m_t<R_t$, the zero of the exterior lapse lies outside its domain. Likewise, using the halo metrics below $R_0$ would introduce matter into the inner vacuum.

To check for additional zeros, set $\mathcal T=\mu/(r-h)+\Psi$ for $r\geq R_0$, extending $\mu(r)=\mu(R_t)$ and $\Psi=0$ beyond $R_t$. Since $\mathcal T'=-\mu/(r-h)^2\leq0$, we obtain
\begin{equation}
 \frac{A^{[1]}}{f_0}=1-2\varepsilon\mathcal T\geq1-2\zeta .
 \label{eq:compact-no-halo-horizon}
\end{equation}
For $\zeta<1/2$ this excludes any further horizon. At $r=h$ the ingoing metric is regular, with $\widehat N_h^{[1]}=\sqrt{C_c(1-2\zeta)}$. By the argument of Sec.~\ref{sec:eventhorizon}, the event horizon is at $r_H=h$ and its area is $\mathcal A_H=4\pi h^2$. The surface gravity of Eq.~\eqref{eq:compact-cavity-horizon} reads
\begin{equation}
 \widehat\varkappa_H^{[1]}=\frac{\sqrt{1-2\zeta}}{2h\sqrt{C_c}}.
 \label{eq:compact-horizon-data}
\end{equation}

For photon capture we use the stronger bound $\zeta<1/4$. Since $r\geq R_0>3h$ and $0\leq\varepsilon\mu/(r-h)\leq\varepsilon\mathcal T\leq\zeta$, we find
\begin{equation}
 \frac{r(A^{[1]})'}{A^{[1]}}=
 \frac{h}{r-h}+\frac{r}{r-h}
 \frac{2\varepsilon\mu}{(r-h)(1-2\varepsilon\mathcal T)}
 <\frac12+\frac32=2 .
 \label{eq:weakphoton}
\end{equation}
In other words, $A^{[1]}/r^2$ decreases from $R_0$ to infinity. Its only maximum occurs at $r_{\rm ph}=3h/2$ in the inner vacuum. The Hawking temperature and the critical impact parameter of the truncated geometry are
\begin{equation}
 \begin{aligned}
 \widehat T_H^{[1]}&=\frac{\sqrt{1-2\zeta}}{4\pi h\sqrt{C_c}},\\
 \widehat b_{\rm crit}^{[1]}&=\frac{3\sqrt3\,h}{2\sqrt{1-2\zeta}} .
 \end{aligned}
 \label{eq:truncated-observables}
\end{equation}
Their product agrees exactly with Eq.~\eqref{eq:thermal-optical-product}. Indeed, $\sqrt{1-2\zeta}$ and the exact redshift $d$ agree through first order, while their quadratic terms need not coincide.

\noindent\textit{Fixed central mass.} For $M_0$ fixed, the halo changes neither $r_H$ nor $r_{\rm ph}$, even at finite density. Expanding Eq.~\eqref{eq:truncated-observables}, we obtain
\begin{equation}
 \begin{aligned}
 \frac{T_H}{T_H^{\rm vac}(M_0)}&=1-\zeta+O(\varepsilon^2),\\
 \frac{b_{\rm crit}}{b_{\rm crit}^{\rm vac}(M_0)}&=1+\zeta+O(\varepsilon^2).
 \end{aligned}
 \label{eq:weak-central}
\end{equation}
Likewise, the innermost stable circular orbit (ISCO) lies in the inner vacuum. Putting $m=M_0$ and $m'=0$ in Eq.~\eqref{eq:orbitexact}, we find that radial stability changes at $r_{\rm ISCO}=6M_0<R_0$. Its angular frequency with respect to $t$ follows from $\Omega_\infty^2=A'/(2r)$. We obtain $\Omega_{\rm ISCO}=d/(6\sqrt6 M_0)$ for the exact solution and $\widehat\Omega_{\rm ISCO}^{[1]}=\sqrt{1-2\zeta}/(6\sqrt6 M_0)$ for the truncated metric. In both cases the fractional change in frequency equals that in temperature.

For a static observer at $r_{\rm obs}\geq R_0$, Eq.~\eqref{eq:observer-growth} gives
\begin{equation}
 \frac{\sin\vartheta_{\rm sh}}{\sin\vartheta_{\rm sh}^{\rm vac}}
 =1+\zeta-\varepsilon\mathcal T(r_{\rm obs})+O(\varepsilon^2).
 \label{eq:weak-angle}
\end{equation}
This correction vanishes at $R_0$ and increases monotonically to $\zeta$ at infinity. Between the photon sphere and $R_0$ the angular radius agrees with its vacuum value, as in Eq.~\eqref{eq:cavity-observer}.

\noindent\textit{Fixed exterior mass.} Let $\nu=\Delta_{i,c}/m_t=\varepsilon\mu_i(R_t)/m_t=1-x_M$ be the fraction of the exterior mass due to the halo. We put $M_0=m_t(1-\nu)$ in the inner metric before locating the horizon. Expanding $1/f_0$ about $r=2m_t$ would give a nonuniform approximation near the displaced pole. At fixed $m_t$, the two quantities needed for each of the nine solutions are
\begin{equation}
\begin{aligned}
 \nu&=\frac{\delta_c a}{m_t}\,[\mathcal H_i(x_t)-\mathcal H_i(x_0)],\\
 \zeta_{\rm ref}&=\delta_c\left.[P_i(x_t)-P_i(x_0)]\right|_{w=2m_t/a}.
\end{aligned}
\label{eq:weak-endpoints}
\end{equation}
Here $\zeta_{\rm ref}$ is the redshift correction at $R_0$ evaluated with the reference mass $m_t$. We use $R_0>6m_t$ to include the reference vacuum in the domain of Eq.~\eqref{eq:domain}. Since $\nu$ is exactly linear in the density, we have
\begin{equation}
 \begin{aligned}
 \frac{r_H}{2m_t}=\frac{r_{\rm ph}}{3m_t}=\frac{r_{\rm ISCO}}{6m_t}&=1-\nu,\\
 \frac{\mathcal A_H}{16\pi m_t^2}&=(1-\nu)^2 .
 \end{aligned}
 \label{eq:linear-radii}
\end{equation}
In particular, Fig.~\ref{fig:horizons} applies without any change to the expanded solutions. Using $\zeta=\zeta_{\rm ref}+O(\varepsilon^2)$, we obtain
\begin{equation}
 \begin{aligned}
 \frac{T_H}{T_H^{\rm vac}(m_t)}&=1+\nu-\zeta_{\rm ref}+O(\varepsilon^2),\\
 \frac{b_{\rm crit}}{b_{\rm crit}^{\rm vac}(m_t)}&=1-\nu+\zeta_{\rm ref}+O(\varepsilon^2).
 \end{aligned}
 \label{eq:weakObservables}
\end{equation}
The fractional shift in surface gravity is the same as that in temperature in both comparisons. For a nonzero halo, $R_0>3m_t$ suffices to give $0<\zeta_{\rm ref}<\nu$, since the weight $1/(y-2m_t)$ in Eq.~\eqref{eq:weakCoefficients} is smaller than $1/m_t$. This accounts for the reversal of the two effects. The exact result~\eqref{eq:orbit-mass-sign} also applies to configurations for which an expansion about the vacuum of mass $m_t$ is inappropriate.

%%%%%%%%%%%%%%%%%%%%%%%%%%%%%%%%%%%%%%%%%%%%%%%%%%%%%%%%%%%%%%%%%%%%%%%%%%%%%%%%%%%%%%%%%%%%%%%%%%%%%%%%%%%%%%%%%%%%%%%%%%%%%%%%%%%%%%%%%%%%%%%%%%%%%%%%%%%%%%%%%%%%%%%%%%%%%%%%%%%%%%%%%%%%%%%%%%%%%%%%%%%%%%%%%%%%%%%%%%%%%%%%%%%%%%%%%%%%%%%%%%%%%%%%%%%%%%%%%%%%%%%%%%%%%%%%%%%%%%%%%%%%%%%%%%%%%%%%%%%%%%%%%%%%%%%%%%%%%%%%%%%%%%%%%%%%%%%%%%%%%%%%%%%%%%%%%%%%%%%%%%%%%%%%%

\subsection{Comparison with the exact solutions}\label{sec:compare-expansion}

Let us illustrate how the density determines the entries in Table~\ref{tab:linear}. Consider the timelike pseudo-isothermal solution of Eq.~\eqref{eq:linear-I}. Its density is $\rho_I=\rho_s/(1+x^2)$. Integrating $x^2/(1+x^2)$ gives $\mathcal H_I=x-\arctan x$, while the additional factor $1/(x-w)$ in the redshift integral gives $P_I$ in Eq.~\eqref{eq:weakPI}.

For the parameters of Table~\ref{tab:individual-thermal-optical}, we have $x_0=0.8$, $x_t=8$ and $\delta_-=0.00197908$. The reference mass in either comparison is $L_*$, so that $w=2L_*/a=0.2$ in the first order coefficients. Evaluating the two differences, we find
\begin{equation*}
\begin{aligned}
 \mathcal H_I(8)-\mathcal H_I(0.8)&=7.2-\arctan 8+\arctan 0.8\simeq6.42830,\\
 P_I(8)-P_I(0.8)&\simeq2.01614 .
\end{aligned}
\end{equation*}
If $M_0=L_*$, the halo adds $6.42830\,\delta_- a\simeq0.127221L_*$ to the exterior mass. The horizon remains at $2L_*$. Since $\zeta\simeq2.01614\,\delta_-\simeq0.00399009$, the temperature decreases by $0.3990\%$ to first order.

If $m_t=L_*$, the same halo contributes the fraction $\nu\simeq0.127221$ of the prescribed mass. The radius of the horizon decreases by $12.7221\%$. Since $\zeta_{\rm ref}\simeq0.00399009$, Eq.~\eqref{eq:weakObservables} gives an increase of $(\nu-\zeta_{\rm ref})\times100\%\simeq12.3231\%$ in temperature and an equal percentage decrease in the critical impact parameter. The exact changes are $+14.1251\%$ and $-12.3768\%$, respectively.

\begin{table}[htbp]
\centering
\caption{Percentage changes in $T_H$, $r_H$ and $b_{\rm crit}$ relative to vacuum at the mass indicated in each column. We use the timelike configuration and the parameters of Table~\ref{tab:individual-thermal-optical}. At fixed $M_0$ the first correction to $T_H$ is $-100\zeta$ in percent and the horizon is unchanged. At fixed $m_t$ the change in $r_H$ is exact at first order and coincides with that in $r_{\rm ph}$.}
\label{tab:linear}
\renewcommand{\arraystretch}{1.22}
\setlength{\tabcolsep}{4pt}
\begin{tabular*}{\linewidth}{@{\extracolsep{\fill}}lrrrrrr@{}}
\toprule
 & \multicolumn{1}{c}{$M_0=L_*$} & \multicolumn{5}{c}{$m_t=L_*$}\\
\cmidrule(lr){2-2}\cmidrule(l){3-7}
 & \multicolumn{1}{c}{$T_H$} & \multicolumn{1}{c}{$r_H$} & \multicolumn{2}{c}{$T_H$} & \multicolumn{2}{c}{$b_{\rm crit}$}\\
\cmidrule(lr){4-5}\cmidrule(l){6-7}
Halo & First order & Exact & First order & Exact & First order & Exact\\
\midrule
Hernquist & $-0.0341$ & $-0.5864$ & $0.5523$ & $0.5556$ & $-0.5523$ & $-0.5525$\\
Jaffe & $-0.0580$ & $-0.8796$ & $0.8216$ & $0.8289$ & $-0.8216$ & $-0.8221$\\
Plummer & $-0.0372$ & $-0.4837$ & $0.4465$ & $0.4487$ & $-0.4465$ & $-0.4467$\\
NFW & $-0.0996$ & $-2.3056$ & $2.2060$ & $2.2584$ & $-2.2060$ & $-2.2086$\\
Moore & $-0.1673$ & $-3.4603$ & $3.2930$ & $3.4120$ & $-3.2930$ & $-3.2994$\\
King type & $-0.1471$ & $-3.3174$ & $3.1703$ & $3.2797$ & $-3.1703$ & $-3.1756$\\
Pseudo-isothermal & $-0.3990$ & $-12.7221$ & $12.3231$ & $14.1251$ & $-12.3231$ & $-12.3768$\\
Burkert & $-0.1117$ & $-2.6496$ & $2.5379$ & $2.6073$ & $-2.5379$ & $-2.5411$\\
Einasto & $-0.3026$ & $-5.1670$ & $4.8645$ & $5.1321$ & $-4.8645$ & $-4.8816$\\
\bottomrule
\end{tabular*}
\end{table}

At fixed $M_0$ the largest difference between the linear and exact temperature shifts among the nine profiles and the three norms is only $7.03\times10^{-5}$ percentage points. To understand this agreement, we can bound the temperature in terms of $\zeta$. Let $J(r)=\zeta-\varepsilon\Psi(r)$. Since $1/(y-h)$ decreases outwards, $0\leq\varepsilon\mu(r)/(r-h)\leq J(r)$. It follows from Eq.~\eqref{eq:trace} that
\begin{equation}
 \zeta\leq-\log d=\int_{R_0}^{R_t}\frac{J'(r)\,\dd r}{1-2\varepsilon\mu(r)/(r-h)}
 \leq\int_0^\zeta\frac{\dd J}{1-2J}=-\frac12\log(1-2\zeta).
 \label{eq:weak-bound-m0}
\end{equation}
In other words, $\sqrt{1-2\zeta}\leq T_H/T_H^{\rm vac}(M_0)\leq e^{-\zeta}$ for $\zeta<1/2$. The lower bound is precisely the temperature ratio of the truncated metric. Both bounds agree through first order.

On the other hand, at fixed $m_t$ the temperature also depends on the factor $m_t/M_0=1/(1-\nu)$. Since $m(r)\leq m_t$, the exact redshift obeys $-\log d\leq\zeta_{\rm ref}$. For $0<\zeta_{\rm ref}<\nu<1$, we find
\begin{equation}
\begin{aligned}
 \frac{T_H}{T_H^{\rm vac}(m_t)}
 &=\frac{d}{1-\nu}>\frac{1-\zeta_{\rm ref}}{1-\nu}
 =1+\nu-\zeta_{\rm ref}+\frac{\nu(\nu-\zeta_{\rm ref})}{1-\nu},\\
 \frac{b_{\rm crit}}{b_{\rm crit}^{\rm vac}(m_t)}
 &<\frac{1-\nu}{1-\zeta_{\rm ref}}<1-\nu+\zeta_{\rm ref} .
\end{aligned}
\label{eq:weak-bound-mt}
\end{equation}
It turns out that the first correction underestimates both the increase in $T_H$ and the decrease in $b_{\rm crit}$. For the pseudo-isothermal halo, the two temperature shifts in Table~\ref{tab:linear} differ by $1.802$ percentage points. Of these, $1.796$ already follow from the last term in the first line of Eq.~\eqref{eq:weak-bound-mt}, which comes from expanding $1/M_0$.

\begin{figure}[htbp]
\centering
\includegraphics[width=\linewidth]{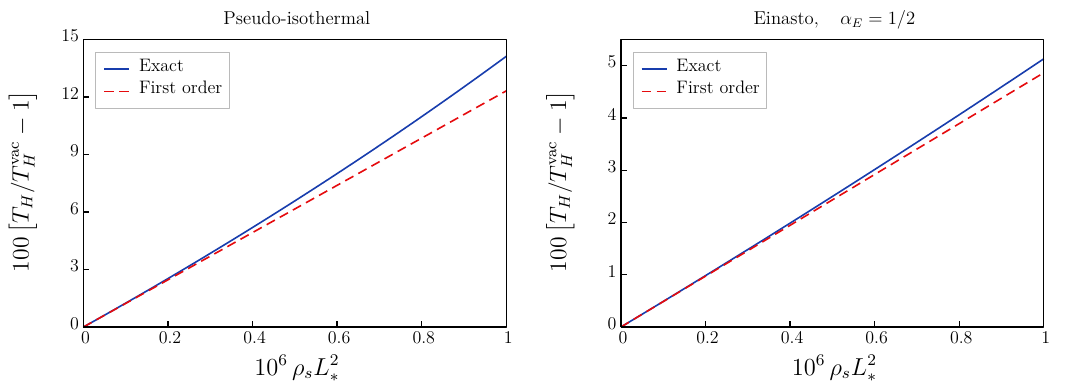}
\caption{Percentage increase in the Hawking temperature at fixed $m_t=L_*$ for the timelike field. We vary the density scale of (i) the pseudo-isothermal and (ii) the Einasto halo, keeping the other parameters of Table~\ref{tab:linear} fixed. The solid and dashed curves follow from Eqs.~\eqref{eq:observables} and~\eqref{eq:weakObservables}, respectively.}
\label{fig:temperature-comparison}
\end{figure}

Figure~\ref{fig:temperature-comparison} shows the two halos with the largest temperature corrections in Table~\ref{tab:linear}. For the pseudo-isothermal halo, decreasing $\rho_s L_*^2$ from $10^{-6}$ to $5\times10^{-7}$ and $2.5\times10^{-7}$ reduces the difference to $0.420$ and $0.102$ percentage points, respectively. The decrease approaches a factor of four each time the density is halved, in agreement with the quadratic remainder in Eq.~\eqref{eq:weakObservables}.

\FloatBarrier

%%%%%%%%%%%%%%%%%%%%%%%%%%%%%%%%%%%%%%%%%%%%%%%%%%%%%%%%%%%%%%%%%%%%%%%%%%%%%%%%%%%%%%%%%%%%%%%%%%%%%%%%%%%%%%%%%%%%%%%%%%%%%%%%%%%%%%%%%%%%%%%%%%%%%%%%%%%%%%%%%%%%%%%%%%%%%%%%%%%%%%%%%%%%%%%%%%%%%%%%%%%%%%%%%%%%%%%%%%%%%%%%%%%%%%%%%%%%%%%%%%%%%%%%%%%%%%%%%%%%%%%%%%%%%%%%%%%%%%%%%%%%%%%%%%%%%%%%%%%%%%%%%%%%%%%%%%%%%%%%%%%%%%%%%%%%%%%%%%%%%%%%%%%%%%%%%%%%%%%%%%%%%%%%%
\section{Limiting cases and comparison with other solutions}\label{sec:literature}

Taking $\rho_s\to0$ removes the halo, while switching off the vector field at fixed $\rho_s$ gives the corresponding halo in GR.

\subsection{The bumblebee vacuum solution}\label{sec:vacuum-comparison}

Removing the halo at fixed vector parameters gives $A=f_0$, $B=C_c/f_0$ and $U=q+Q_{\rm out}/r$. This is Case II of Zhu and Li~\cite{ZhuLi2026}. Let $t_{\rm L}$, $R_s$ and $b_{\rm L}$ denote their time coordinate, radial scale and vector amplitude. We denote their integration constants by $\beta_{\rm L}$ and $\gamma_{\rm L}$. With $t=t_{\rm L}/\sqrt{C_c}$ and $R_s=h$, the temporal component reads
\begin{equation}
 U=\sqrt{C_c}\,b_{t_{\rm L}}=b_{\rm L}(\beta_{\rm L}+\gamma_{\rm L} f_0)
 =b_{\rm L}(\beta_{\rm L}+\gamma_{\rm L})-\frac{b_{\rm L}\gamma_{\rm L} h}{r}.
\end{equation}
We identify $q=b_{\rm L}(\beta_{\rm L}+\gamma_{\rm L})$ and $Q_{\rm out}=-b_{\rm L}\gamma_{\rm L} h$.
For $s=b^2$ and $q=Q_{\rm out}=0$ the metric reduces to that of Casana et al.~\cite{Casana2018}. The regularity of the purely radial field differs from that of the mixed solutions, as discussed in Appendix~\ref{app:exceptional}. For any norm, $d=1$ in vacuum, $b_{\rm crit}=3\sqrt3 M_0$ and $T_H=1/(8\pi M_0\sqrt{C_c})$.

%%%%%%%%%%%%%%%%%%%%%%%%%%%%%%%%%%%%%%%%%%%%%%%%%%%%%%%%%%%%%%%%%%%%%%%%%%%%%%%%%%%%%%%%%%%%%%%%%%%%%%%%%%%%%%%%%%%%%%%%%%%%%%%%%%%%%%%%%%%%%%%%%%%%%%%%%%%%%%%%%%%%%%%%%%%%%%%%%%%%%%%%%%%%%%%%%%%%%%%%%%%%%%%%%%%%%%%%%%%%%%%%%%%%%%%%%%%%%%%%%%%%%%%%%%%%%%%%%%%%%%%%%%%%%%%%%%%%%%%%%%%%%%%%%%%%%%%%%%%%%%%%%%%%%%%%%%%%%%%%%%%%%%%%%%%%%%%%%%%%%%%%%%%%%%%%%%%%%%%%%%%%%%%%%

\subsection{Correspondence with general relativity}\label{sec:GRrecovery}

At fixed halo density, let us introduce a dimensionless parameter $\delta_{\rm LV}\geq0$ and keep the barred quantities fixed. With $b=\delta_{\rm LV}\bar b$, the signed norm becomes $s_c=\delta_{\rm LV}^2\bar s_c$, where $\bar s_c\in\{\bar b^2,-\bar b^2,0\}$. We scale $q$ and $Q_{\rm out}$ by the same factor,
\begin{equation}
 (q,Q_{\rm out})=\delta_{\rm LV}(\bar q,\bar Q_{\rm out}).
 \label{eq:LVpath}
\end{equation}
For the three norms, $\mathcal L_c=1+\kappa\delta_{\rm LV}^2\bar s_c/2$ and $C_c=\mathcal L_c+\kappa\delta_{\rm LV}^2\bar q^2/2$. The factor multiplying the density reads
\begin{equation}
 \chi_c=1+\frac{\kappa\delta_{\rm LV}^2\bar q^2}{2+\kappa\delta_{\rm LV}^2\bar s_c}.
 \label{eq:LVfactors}
\end{equation}
As $\delta_{\rm LV}\to0$ at fixed $\xi=\kappa/2$, the vector tends to zero and both $C_c$ and $\chi_c$ tend to unity. With $m_i^{\rm GR}(r)=M_0+4\pi\rho_s\mathcal M_i(r)$ and $F_i^{\rm GR}=1-2m_i^{\rm GR}/r$, we obtain
\begin{equation}
\begin{aligned}
 D_i^{\rm GR}(r)&=\exp\!\left[-4\pi\int_r^{R_t}\frac{y\rho_i(y)}{F_i^{\rm GR}(y)}\,\dd y\right],\\
 \lim_{\delta_{\rm LV}\to0}\dd s_{i,c}^2&=-F_i^{\rm GR}(D_i^{\rm GR})^2\dd t^2+\frac{\dd r^2}{F_i^{\rm GR}}+r^2\dd\Omega^2.
\end{aligned}
\label{eq:GRmetric}
\end{equation}
Here $A_i^{\rm GR}=F_i^{\rm GR}(D_i^{\rm GR})^2$ and $B_i^{\rm GR}=1/F_i^{\rm GR}$. The mass equation reduces to $(m_i^{\rm GR})'=4\pi r^2\rho_i$. Since $p_{r,i}^{\rm GR}=0$, the lapse and the tangential pressure satisfy
\begin{equation}
\begin{aligned}
 \frac{(A_i^{\rm GR})'}{A_i^{\rm GR}}&=\frac{2m_i^{\rm GR}}{r(r-2m_i^{\rm GR})},\\
 p_{t,i}^{\rm GR}&=\frac{\rho_i m_i^{\rm GR}}{2(r-2m_i^{\rm GR})}.
\end{aligned}
\label{eq:GRequations}
\end{equation}
These are the equations for circular particle motion employed in Refs.~\cite{Cardoso2022,KonoplyaZhidenko2022,Maeda2025}. In fact, the correspondence extends to finite vector amplitudes. For the same central mass, halo boundaries and time normalization, we find
\begin{equation}
\begin{aligned}
 A_{i,c}[\rho_i]&=A_i^{\rm GR}[\chi_c\rho_i],\\
 B_{i,c}[\rho_i]&=C_c B_i^{\rm GR}[\chi_c\rho_i].
\end{aligned}
 \label{eq:GRmap}
\end{equation}
Equation~\eqref{eq:GRmap} has a simple consequence. If we replace $\rho_s$ by $\chi_c\rho_s$ in the GR solution, we reproduce the lapse of the bumblebee geometry and, accordingly, its circular velocities and critical impact parameter. The proper radial distance, however, acquires a factor $\sqrt{C_c}$. The same factor enters the denominator of the Hawking temperature in Eq.~\eqref{eq:observables}. In other words, the lapse alone cannot distinguish $\chi_c$ from a rescaling of $\rho_s$.

For small vector amplitudes,
\begin{equation}
 \chi_c=1+\frac{\kappa\delta_{\rm LV}^2\bar q^2}{2}
 -\frac{\kappa^2\delta_{\rm LV}^4\bar q^2\bar s_c}{4}+O(\delta_{\rm LV}^6).
\end{equation}
At fixed $M_0$ and physical density, the leading change in $b_{\rm crit}$ is common to the three norms. Their critical impact parameters separate at fourth order in $\delta_{\rm LV}$, whereas the product $T_H b_{\rm crit}$ distinguishes the norms at second order.

The GR limit is uniform on the halo. Indeed, $\chi_c F_i^{\rm GR}-F_{i,c}=f_0(\chi_c-1)$. Dividing this identity by $F_{i,c}F_i^{\rm GR}$ gives the difference of the two factors multiplying the density in the redshift integral. In the common domain we have $F_{i,c},F_i^{\rm GR}>2/3$ and $r^2\rho_i\leq\rho_sa^2$, so
\begin{equation}
 \left|\log\frac{D_{i,c}}{D_i^{\rm GR}}\right|
 \leq\frac{9\kappa\rho_sa^2}{8}|\chi_c-1|\log\frac{R_t}{R_0}.
 \label{eq:GRuniform}
\end{equation}
The vector tends to zero linearly in a regular ingoing chart. A finite $\lambda$ contributes no metric term in the limit since $\lambda b_\mu b_\nu\to0$. Sending only $b$ to zero at fixed $q$ need not eliminate the vector. In particular, for $s=q=0$ and $Q_{\rm out}>0$, the metric agrees with GR and the field remains null and nonzero.

%%%%%%%%%%%%%%%%%%%%%%%%%%%%%%%%%%%%%%%%%%%%%%%%%%%%%%%%%%%%%%%%%%%%%%%%%%%%%%%%%%%%%%%%%%%%%%%%%%%%%%%%%%%%%%%%%%%%%%%%%%%%%%%%%%%%%%%%%%%%%%%%%%%%%%%%%%%%%%%%%%%%%%%%%%%%%%%%%%%%%%%%%%%%%%%%%%%%%%%%%%%%%%%%%%%%%%%%%%%%%%%%%%%%%%%%%%%%%%%%%%%%%%%%%%%%%%%%%%%%%%%%%%%%%%%%%%%%%%%%%%%%%%%%%%%%%%%%%%%%%%%%%%%%%%%%%%%%%%%%%%%%%%%%%%%%%%%%%%%%%%%%%%%%%%%%%%%%%%%%%%%%%%%%%

\subsection{The GR limit of each of the nine solutions}\label{sec:all-gr}

Let $\mathfrak m_i(r)=4\pi\rho_sa^3\mathcal H_i(r/a)$ be the GR mass of the profile extrapolated to the origin. Since the halo starts at $R_0$, Eq.~\eqref{eq:profile-fields} gives, for $R_0\leq r\leq R_t$,
\begin{equation}
\begin{aligned}
 m_{i,c}(r)&=M_0+\chi_c\bigl[\mathfrak m_i(r)-\mathfrak m_i(R_0)\bigr],\\
 \lim_{\delta_{\rm LV}\to0}m_{i,c}(r)
 &=M_0+\mathfrak m_i(r)-\mathfrak m_i(R_0)=m_i^{\rm GR}(r).
\end{aligned}
\label{eq:GRprofile-limit}
\end{equation}
Table~\ref{tab:grlimits} gives the nine functions $\mathfrak m_i(r)$ together with the corresponding references. In each case, differentiation gives $\mathfrak m_i'=4\pi r^2\rho_i$. Substituting the second line of Eq.~\eqref{eq:GRprofile-limit} into Eq.~\eqref{eq:GRmetric}, we recover both metric coefficients for the same particle distribution in GR.

\begin{table}[htbp]
\centering
\caption{Limit of vanishing Lorentz violation for the nine solutions. For each line element, the mass in the halo is $M_0+\mathfrak m_i(r)-\mathfrak m_i(R_0)$. The references identify the density laws and related black hole models. In the last row, $t_x=(2/\alpha_E)(r/a)^{\alpha_E}$.}
\label{tab:grlimits}
\renewcommand{\arraystretch}{1.8}
\setlength{\tabcolsep}{4pt}
\begin{tabular*}{\linewidth}{@{\extracolsep{\fill}}lccc@{}}
\toprule
Halo & Metric & $\mathfrak m_i(r)$ & References\\
\midrule
Hernquist & \eqref{eq:metric-H} & $\displaystyle 2\pi\rho_sa^3\frac{r^2}{(r+a)^2}$ & \cite{Hernquist1990,Cardoso2022,SenjayaHernquist2026}\\
Jaffe & \eqref{eq:metric-J} & $\displaystyle 4\pi\rho_sa^3\frac{r}{r+a}$ & \cite{Jaffe1983,Fonseca2026,HassanabadiChenZarePerlick2026}\\
Plummer & \eqref{eq:metric-P} & $\displaystyle \frac{4\pi\rho_sa^3}{3}\frac{r^3}{(r^2+a^2)^{3/2}}$ & \cite{Plummer1911,SenjayaSereewat2026}\\
NFW & \eqref{eq:metric-N} & $\displaystyle 4\pi\rho_sa^3\left[\log\!\left(1+\frac ra\right)-\frac{r}{r+a}\right]$ & \cite{NFW1996,NFW1997,Figueiredo2023}\\
Moore & \eqref{eq:metric-M} & $\displaystyle \frac{8\pi\rho_sa^3}{3}\log\!\left[1+\left(\frac ra\right)^{3/2}\right]$ & \cite{Moore1999,KonoplyaZhidenko2022,HassanabadiChenZarePerlick2026}\\
King type & \eqref{eq:metric-K} & $\displaystyle 4\pi\rho_sa^3\left[\operatorname{arsinh}\frac ra-\frac{r}{\sqrt{r^2+a^2}}\right]$ & \cite{MikiUmemura2018,AlBadawiAhmed2026}\\
Pseudo-isothermal & \eqref{eq:metric-I} & $\displaystyle 4\pi\rho_sa^2\left[r-a\arctan\frac ra\right]$ & \cite{Begeman1991,Yang2024}\\
Burkert & \eqref{eq:metric-B} & $\displaystyle \pi\rho_sa^3\left[\log\!\left(\frac{(r+a)^2(r^2+a^2)}{a^4}\right)-2\arctan\frac ra\right]$ & \cite{Burkert1995,CastilloAlarcon2026}\\
Einasto & \eqref{eq:metric-E} & $\displaystyle\frac{4\pi\rho_sa^3 e^{2/\alpha_E}}{\alpha_E}\left(\frac{\alpha_E}{2}\right)^{3/\alpha_E}\gamma\!\left(\frac{3}{\alpha_E},t_x\right)$ & \cite{Merritt2006,Figueiredo2023,CastilloAlarcon2026}\\
\bottomrule
\end{tabular*}
\end{table}

For instance, the Plummer mass is $M_P r^3/(r^2+a^2)^{3/2}$, with $M_P=4\pi\rho_sa^3/3$ \cite{Plummer1911}. Senjaya and Sereewat~\cite{SenjayaSereewat2026} recently investigated a black hole in this environment. In our case, subtracting $\mathfrak m_P(R_0)$ excludes the extrapolated core from the mass of the halo.

The three vector configurations approach the same GR geometry for each halo. At fixed $M_0$, we recover $r_H=2M_0$ and $r_{\rm ph}=3M_0$. At fixed $m_t$, we obtain
\begin{equation}
 \lim_{\delta_{\rm LV}\to0}r_{H,i,c}^{(m_t)}
 =2m_t-2\bigl[\mathfrak m_i(R_t)-\mathfrak m_i(R_0)\bigr].
 \label{eq:GRhorizon-limit}
\end{equation}
For either choice of mass, the redshift due to the halo remains. With $d_i^{\rm GR}=D_i^{\rm GR}(R_0)$, the temperature becomes $d_i^{\rm GR}/(8\pi M_0)$ and the critical impact parameter reduces to $3\sqrt3 M_0/d_i^{\rm GR}$ \cite{Visser1992Halo,Maeda2025}. Removing the halo as well gives the Schwarzschild solution.

We also integrated the GR equations independently for both choices of fixed mass in Table~\ref{tab:individual-thermal-optical}. At $\delta_{\rm LV}=0$, the largest absolute difference in either metric coefficient was smaller than $2\times10^{-13}$ over the $19$ radii sampled in each of the $54$ cases. For small $\delta_{\rm LV}$, halving the vector amplitudes reduced the deviations from GR by a factor close to four, in agreement with Eq.~\eqref{eq:LVfactors}.

%%%%%%%%%%%%%%%%%%%%%%%%%%%%%%%%%%%%%%%%%%%%%%%%%%%%%%%%%%%%%%%%%%%%%%%%%%%%%%%%%%%%%%%%%%%%%%%%%%%%%%%%%%%%%%%%%%%%%%%%%%%%%%%%%%%%%%%%%%%%%%%%%%%%%%%%%%%%%%%%%%%%%%%%%%%%%%%%%%%%%%%%%%%%%%%%%%%%%%%%%%%%%%%%%%%%%%%%%%%%%%%%%%%%%%%%%%%%%%%%%%%%%%%%%%%%%%%%%%%%%%%%%%%%%%%%%%%%%%%%%%%%%%%%%%%%%%%%%%%%%%%%%%%%%%%%%%%%%%%%%%%%%%%%%%%%%%%%%%%%%%%%%%%%%%%%%%%%%%%%%%%%%%%%%

\subsection{The matter distribution and the first correction to the lapse}\label{sec:matchedliterature}

The untruncated Hernquist and Jaffe halos have total masses $M_H=2\pi\rho_sa^3$ and $M_J=4\pi\rho_sa^3$, respectively \cite{Hernquist1990,Jaffe1983}. In terms of these masses and $M_P$, the coefficients in Sec.~\ref{sec:profiles} read $K_i=2\chi_c M_i$ for $i=H,J,P$. In GR, for $M_0=0$ and an untruncated halo, we define the Newtonian potential $\Phi$ by $A=1+2\Phi+O(\rho_s^2)$ at fixed length scales, with $\Phi(\infty)=0$. Including the Plummer halo with mass $M_P$ and the NFW profile, we obtain
\begin{equation}
\begin{aligned}
 \Phi_H&=-\frac{M_H}{r+a},\\
 \Phi_J&=\frac{M_J}{a}\log\frac{r}{r+a},\\
 \Phi_P&=-\frac{M_P}{\sqrt{r^2+a^2}},\\
 \Phi_N&=-\frac{4\pi\rho_sa^3}{r}\log(1+r/a).
\end{aligned}
 \label{eq:HNewtonian}
\end{equation}
The NFW potential decays at infinity despite the logarithmic growth of its mass \cite{NFW1996,NFW1997,Xu2018}. We keep both boundaries finite for the black hole solutions.

For the finite halo in GR, we put $\chi_c=1$ in $\mu_i$ and $\Psi_i$. With $m=M_0+\varepsilon\mu_i$, Eq.~\eqref{eq:compact-no-halo-horizon} gives $\log(A^{\rm GR}/f_0)=-2\varepsilon\mathcal T+O(\varepsilon^2)$. Since $\mathcal T'=-\mu_i(r)/(r-h)^2$, we obtain
\begin{equation}
 \frac{\dd}{\dd r}\log A^{\rm GR}
 =\frac{h}{r(r-h)}+\frac{2\varepsilon\mu_i(r)}{(r-h)^2}+O(\varepsilon^2).
 \label{eq:GRmatchedorder}
\end{equation}
The first two terms agree with those in the expansion of the logarithmic derivative of the lapse obtained by Fonseca et al.~\cite{Fonseca2026}. Their Hernquist, NFW and Jaffe densities contain the factor $1-r_{\rm in}/r$, where $r_{\rm in}$ is the inner radius. In our case, the density has a finite right-hand limit at $R_0$. Even if we put $r_{\rm in}=R_0$, the mass functions differ close to the edge, as illustrated by the calculation in Sec.~\ref{sec:local}.

Figueiredo et al.~\cite{Figueiredo2023} integrated the equations numerically for the Hernquist, NFW and Einasto profiles. For the Einasto halo, Eq.~\eqref{eq:EinastoConvention} relates the two choices of scale radius and density. In order to compare the resulting metrics, one must also use the same inner factor, outer boundary and normalization of the time coordinate.

A different situation occurs when the radial pressure is nonzero. For instance, Hassanabadi et al.~\cite{HassanabadiChenZarePerlick2026} considered anisotropic sources including the Hernquist, Jaffe, NFW and Moore profiles. To isolate the contribution of $p_r$, let $A_{p_r}$ and $A_0$ denote the GR lapses for the same mass function $m(r)$, with radial pressures $p_r$ and zero, respectively. The radial Einstein equation gives
\begin{equation*}
 \frac{\dd}{\dd r}\log\frac{A_{p_r}}{A_0}=\frac{8\pi r^2p_r}{r-2m}.
\end{equation*}

For the Burkert and Einasto halos, Castillo Alarc\'on et al.~\cite{CastilloAlarcon2026} obtained $p_r=-m_{\rm halo}^2/(2\pi r^4)$ in geometrized units, where $m_{\rm halo}$ denotes the halo mass inside $r$. For $m_{\rm halo}=\varepsilon\mu_i$, this pressure contributes only at second order in $\varepsilon$. This explains why, for the same mass distribution and time normalization, the first correction to the lapse coincides with ours in GR even though the radial pressures differ.

%%%%%%%%%%%%%%%%%%%%%%%%%%%%%%%%%%%%%%%%%%%%%%%%%%%%%%%%%%%%%%%%%%%%%%%%%%%%%%%%%%%%%%%%%%%%%%%%%%%%%%%%%%%%%%%%%%%%%%%%%%%%%%%%%%%%%%%%%%%%%%%%%%%%%%%%%%%%%%%%%%%%%%%%%%%%%%%%%%%%%%%%%%%%%%%%%%%%%%%%%%%%%%%%%%%%%%%%%%%%%%%%%%%%%%%%%%%%%%%%%%%%%%%%%%%%%%%%%%%%%%%%%%%%%%%%%%%%%%%%%%%%%%%%%%%%%%%%%%%%%%%%%%%%%%%%%%%%%%%%%%%%%%%%%%%%%%%%%%%%%%%%%%%%%%%%%%%%%%%%%%%%%%%%%

\subsection{The density associated with a Hernquist potential}\label{sec:Hsourcecomparison}

Let us write the Hernquist lapse of Eq.~\eqref{eq:linear-H} in terms of the areal radius to compare it with the potential employed in Refs.~\cite{Jha2025,Heidari2026}. Substituting Eq.~\eqref{eq:weakPH}, we find
\begin{equation}
\begin{aligned}
A_{H,c}^{[1]}(r)={}&1-\frac hr-\frac{\varepsilon\kappa\chi_c\bar\rho_sa^3}{2r}\left[\frac{r^2}{(r+a)^2}-\frac{R_0^2}{(R_0+a)^2}\right]\\ &-\varepsilon\kappa\chi_c\bar\rho_s\left(1-\frac hr\right)\Biggl\{\frac{a^4h}{(a+h)^3}\log\frac{(R_t-h)(r+a)}{(R_t+a)(r-h)}\\ &\hspace{2em}+\frac{a^4h}{(a+h)^2}\left[\frac1{R_t+a}-\frac1{r+a}\right]-\frac{a^5}{2(a+h)}\left[\frac1{(R_t+a)^2}-\frac1{(r+a)^2}\right]\Biggr\}.
\end{aligned}\label{eq:Hexpandedlapse}
\end{equation}
In the formal halo limit $h=R_0=0$ and $R_t\to\infty$, the two terms proportional to $\rho_s$ combine to give $A_{H,c}^{[1]}=1-4\pi\chi_c\rho_sa^3/(r+a)$. For a black hole, the logarithm and the two finite boundaries enter the correction already at first order.

Consider a reciprocal GR metric, $A=1/B=F$. For a prescribed $F$, the Einstein equations give $\rho[F]=(1-F-rF')/(\kappa r^2)$ and $p_r=-\rho[F]$. In GR we have $\chi_c=1$ and $K_H=4\pi\rho_sa^3=2M_H$. The lapse of Refs.~\cite{Jha2025,Heidari2026} takes the form $F_{\rm lit}=1-h/r-K_H/(r+a)$. Substituting it into the density equation, we find
\begin{equation}
 \rho[F_{\rm lit}]=\frac{\rho_sa^4}{2r^2(r+a)^2}
 =\frac{r+a}{2r}\rho_H(r).
 \label{eq:Hmismatch}
\end{equation}
The density has the Jaffe radial dependence. No constant rescaling of $\rho_s$ can turn it into the Hernquist density. The positive zero of this lapse is
\begin{equation}
 r_{\rm lit}=\frac{h+K_H-a+\sqrt{(a-h-K_H)^2+4ah}}{2}
 =h+\frac{K_Hh}{h+a}+O(K_H^2).
 \label{eq:Jha-horizon}
\end{equation}
Using $T_{\rm lit}=F_{\rm lit}'(r_{\rm lit})/(4\pi)$, we find at fixed $h$
\begin{equation}
 4\pi h T_{\rm lit}=1-\frac{K_H(h+2a)}{(h+a)^2}+O(K_H^2).
 \label{eq:lit-temperature}
\end{equation}
In our GR solution the corresponding ratio is $1-\delta_c[P_H(x_t)-P_H(x_0)]+O(\rho_s^2)$, with $\chi_c=1$. Only the redshift changes the temperature at fixed $h$, since the inner vacuum keeps the horizon at $h$.

On the other hand, integrating the Hernquist density with $p_r=-\rho$ and untruncated support gives the radial dependence in Ref.~\cite{SenjayaHernquist2026}. Let $M_S$ be the central mass parameter in that metric and $h_S=2M_S$. The lapse is $F_S=1-h_S/r-K_Hr/(r+a)^2$. Its zeros satisfy $(r_S-h_S)(r_S+a)^2-K_Hr_S^2=0$. Expanding the root that tends to $h_S$ as $K_H\to0$, we obtain
\begin{equation}
 r_S=h_S+\frac{K_Hh_S^2}{(h_S+a)^2}+O(K_H^2).
 \label{eq:Senjaya-horizon}
\end{equation}
The radial function of our GR halo agrees with $F_S$ on the material interval for $M_S=\widehat M_H=M_0-M_H R_0^2/(R_0+a)^2$. However, our lapse includes $D^2$ because $p_r=0$. Moreover, the inner vacuum fixes the event horizon at $2M_0$, as in the circular particle construction of Cardoso et al.~\cite{Cardoso2022}, whose density includes an additional horizon factor.

%%%%%%%%%%%%%%%%%%%%%%%%%%%%%%%%%%%%%%%%%%%%%%%%%%%%%%%%%%%%%%%%%%%%%%%%%%%%%%%%%%%%%%%%%%%%%%%%%%%%%%%%%%%%%%%%%%%%%%%%%%%%%%%%%%%%%%%%%%%%%%%%%%%%%%%%%%%%%%%%%%%%%%%%%%%%%%%%%%%%%%%%%%%%%%%%%%%%%%%%%%%%%%%%%%%%%%%%%%%%%%%%%%%%%%%%%%%%%%%%%%%%%%%%%%%%%%%%%%%%%%%%%%%%%%%%%%%%%%%%%%%%%%%%%%%%%%%%%%%%%%%%%%%%%%%%%%%%%%%%%%%%%%%%%%%%%%%%%%%%%%%%%%%%%%%%%%%%%%%%%%%%%%%%%

\subsection{King and pseudo-isothermal halos with reciprocal metric coefficients}

For the King--type profile, we recover the mass of the algebraic modified Hubble density \cite{MikiUmemura2018}. Identifying the scale radius $r_s$ of Ref.~\cite{AlBadawiAhmed2026} with $a$, we integrate their density and obtain the dimensionless argument $r/a+\sqrt{1+r^2/a^2}$ in the logarithm. Let $K_{\rm rec}=\kappa\rho_sa^3$ and $h_{\rm lit}=2M_{\rm lit}$, where $M_{\rm lit}$ denotes the central mass parameter of the comparison metric. The rotation law of Al-Badawi and Ahmed~\cite{AlBadawiAhmed2026} gives the reciprocal lapse $f_{K,\rm rec}(r)=\exp[-(K_{\rm rec}/r)\operatorname{arsinh}(r/a)]-h_{\rm lit}/r$, where $\operatorname{arsinh}(r/a)=\log[\sqrt{1+r^2/a^2}+r/a]$. Its zero $r_K$ satisfies $r_K\exp[-(K_{\rm rec}/r_K)\operatorname{arsinh}(r_K/a)]=h_{\rm lit}$. To first order in $K_{\rm rec}$ we have
\begin{equation}
 r_K=h_{\rm lit}+K_{\rm rec}\operatorname{arsinh}\frac{h_{\rm lit}}{a}+O(K_{\rm rec}^2).
 \label{eq:King-literature-horizon}
\end{equation}
For the pseudo-isothermal profile, $a=r_0$ and $\rho_s=\rho_0$ correspond to the core radius and density in Ref.~\cite{Yang2024}. The mass $\mathfrak m_I=4\pi\rho_sa^2[r-a\arctan(r/a)]$ agrees with Eq.~(2.2) of Ref.~\cite{Yang2024}. For their reciprocal lapse, put $\eta_I=\kappa\rho_sa^2$. As above, $h_{\rm lit}$ is twice the central mass parameter of the corresponding comparison metric. Introducing a reference length $L_{\rm ref}$ in the dimensional power, we write $f_Y=e^{\eta_I\mathscr L_I}-h_{\rm lit}/r$. Its zero $r_Y$ satisfies $r_Ye^{\eta_I\mathscr L_I(r_Y;L_{\rm ref})}=h_{\rm lit}$. In this case we obtain
\begin{equation}
\begin{aligned}
 \mathscr L_I(r;L_{\rm ref})&=\frac12\log\frac{a^2+r^2}{L_{\rm ref}^2}+\frac ar\arctan\frac ra,\\
 r_Y&=h_{\rm lit}-\eta_Ih_{\rm lit}\mathscr L_I(h_{\rm lit};L_{\rm ref})+O(\eta_I^2).
\end{aligned}
\label{eq:Yang-literature-horizon}
\end{equation}
For $L_{\rm ref}=a$ the linear shift is negative. The untruncated lapse is not asymptotically flat, and changing $L_{\rm ref}$ changes both reciprocal metric coefficients. In Eqs.~\eqref{eq:King-literature-horizon} and~\eqref{eq:Yang-literature-horizon} the shifts refer to the corresponding extended sources.

%%%%%%%%%%%%%%%%%%%%%%%%%%%%%%%%%%%%%%%%%%%%%%%%%%%%%%%%%%%%%%%%%%%%%%%%%%%%%%%%%%%%%%%%%%%%%%%%%%%%%%%%%%%%%%%%%%%%%%%%%%%%%%%%%%%%%%%%%%%%%%%%%%%%%%%%%%%%%%%%%%%%%%%%%%%%%%%%%%%%%%%%%%%%%%%%%%%%%%%%%%%%%%%%%%%%%%%%%%%%%%%%%%%%%%%%%%%%%%%%%%%%%%%%%%%%%%%%%%%%%%%%%%%%%%%%%%%%%%%%%%%%%%%%%%%%%%%%%%%%%%%%%%%%%%%%%%%%%%%%%%%%%%%%%%%%%%%%%%%%%%%%%%%%%%%%%%%%%%%%%%%%%%%%%

\subsection{The bumblebee equation in the presence of the halo}\label{sec:vector-comparison}

Let us finally examine the NFW and Thomas--Fermi geometries of Ref.~\cite{Capozziello2023}, with $A=F=A_{\rm halo}-2M_0/r$, $B=C/F$, $C=1+\xi b^2$ for their purely radial field and $A_{\rm halo}$ the halo contribution normalized to unity in the absence of matter. If one carries the purely radial spacelike field $b_r=b\sqrt B$ of the vacuum seed into the halo and keeps $V=V_X=0$, Eq.~\eqref{eq:vector} gives
\begin{equation}
\frac{\mathcal V_r}{b_r}=-\frac{\xi}{2\kappa C}\left(A_{\rm halo}''+\frac{2A_{\rm halo}'}r\right).\label{eq:frozenlit}
\end{equation}
Here, $\mathcal V_r=g_{r\nu}\mathcal V^\nu$. For $\xi\ne0$, this residual vanishes only for $A_{\rm halo}=a_0+a_1/r$, where $a_0$ is a dimensionless constant and $a_1$ is a constant with dimensions of length. Neither halo function satisfies this condition for the assumed continuation of the radial vacuum field. On the other hand, our particle solutions have $\lambda>0$ in the halo and $\lambda=0$ in both vacua. Moreover, $(rU)'=qD$ relates the temporal component directly to the redshift responsible for the optical effects.

%%%%%%%%%%%%%%%%%%%%%%%%%%%%%%%%%%%%%%%%%%%%%%%%%%%%%%%%%%%%%%%%%%%%%%%%%%%%%%%%%%%%%%%%%%%%%%%%%%%%%%%%%%%%%%%%%%%%%%%%%%%%%%%%%%%%%%%%%%%%%%%%%%%%%%%%%%%%%%%%%%%%%%%%%%%%%%%%%%%%%%%%%%%%%%%%%%%%%%%%%%%%%%%%%%%%%%%%%%%%%%%%%%%%%%%%%%%%%%%%%%%%%%%%%%%%%%%%%%%%%%%%%%%%%%%%%%%%%%%%%%%%%%%%%%%%%%%%%%%%%%%%%%%%%%%%%%%%%%%%%%%%%%%%%%%%%%%%%%%%%%%%%%%%%%%%%%%%%%%%%%%%%%%%%

\section{Conclusions}\label{sec:conclusion}

In this work, we obtained nine exact static and spherically symmetric black hole solutions in metric bumblebee gravity. At $\xi=\kappa/2$, a first integral of the bumblebee equation allowed us to determine the two metric functions and the vector field for a prescribed density and radial pressure.

For particles moving along circular geodesics, we found that the Lagrange multiplier was proportional to the negative trace of the matter energy-momentum tensor. It vanished in both vacua and was positive inside the halo. For the Hernquist, Jaffe and Plummer profiles, we expressed the redshift in terms of polynomial roots and the temporal component of the field in terms of Lauricella functions. In addition, we derived convergent radial series at finite density and wrote the nine spherical line elements in closed form to first order in $\rho_s$.

At fixed central mass $M_0$, the event horizon and the photon sphere remained at $2M_0$ and $3M_0$, respectively. The halo lowered the Hawking temperature and increased the critical impact parameter. At fixed exterior mass $m_t$, both effects were reversed. As shown in Eq.~\eqref{eq:orbit-mass-sign}, each shell contributed $\dd m/m$ to the logarithmic mass ratio, while its redshift compensated only the fraction $v_{\rm circ}^2$ of this contribution. In the latter comparison, the timelike configuration gave the smallest horizon and critical impact parameter and the highest temperature.

At first order in the density, we recovered the exact radii of the horizon, the photon sphere and the innermost stable circular orbit. The orbital frequency at the ISCO had the same fractional change as the Hawking temperature. At fixed $m_t$, the first order expansion underestimated the increase in temperature and the decrease in the critical impact parameter for $R_0>3m_t$. For the parameters of the timelike pseudo isothermal halo in Table~\ref{tab:linear}, the expansion of $1/M_0$ accounted for almost the entire difference between the exact and linear temperature shifts.

By fixing both masses, we showed that the Jaffe halo produced a larger redshift than the Hernquist one for the same boundaries and scale radius. Nevertheless, the product $T_H b_{\rm crit}$ depended only on the asymptotic solid angle. Besides, the redshift canceled from the angular radius of the shadow for a static observer between the photon sphere and the inner edge. Just beyond this edge, the first correction to the ratio of the sines of the angular radii was quadratic in $r_{\rm obs}-R_0$.

Finally, all three vector configurations recovered the corresponding GR solution for each halo as the vector amplitudes vanished. Even at finite amplitudes, replacing $\rho_s$ by $\chi_c\rho_s$ in GR reproduced the lapse, while the radial metric coefficient acquired the additional factor $C_c$. The comparison with reciprocal metrics showed why the same weak field potential could arise from different relativistic sources. We established the stability of the individual circular orbits. 

%%%%%%%%%%%%%%%%%%%%%%%%%%%%%%%%%%%%%%%%%%%%%%%%%%%%%%%%%%%%%%%%%%%%%%%%%%%%%%%%%%%%%%%%%%%%%%%%%%%%%%%%%%%%%%%%%%%%%%%%%%%%%%%%%%%%%%%%%%%%%%%%%%%%%%%%%%%%%%%%%%%%%%%%%%%%%%%%%%%%%%%%%%%%%%%%%%%%%%%%%%%%%%%%%%%%%%%%%%%%%%%%%%%%%%%%%%%%%%%%%%%%%%%%%%%%%%%%%%%%%%%%%%%%%%%%%%%%%%%%%%%%%%%%%%%%%%%%%%%%%%%%%%%%%%%%%%%%%%%%%%%%%%%%%%%%%%%%%%%%%%%%%%%%%%%%%%%%%%%%%%%%%%%%%

\section*{Acknowledgments}

A. A. Ara\'{u}jo Filho is supported by Conselho Nacional de Desenvolvimento Cient\'{\i}fico e Tecnol\'{o}gico (CNPq), Grant No.~150223/2025-0.

%%%%%%%%%%%%%%%%%%%%%%%%%%%%%%%%%%%%%%%%%%%%%%%%%%%%%%%%%%%%%%%%%%%%%%%%%%%%%%%%%%%%%%%%%%%%%%%%%%%%%%%%%%%%%%%%%%%%%%%%%%%%%%%%%%%%%%%%%%%%%%%%%%%%%%%%%%%%%%%%%%%%%%%%%%%%%%%%%%%%%%%%%%%%%%%%%%%%%%%%%%%%%%%%%%%%%%%%%%%%%%%%%%%%%%%%%%%%%%%%%%%%%%%%%%%%%%%%%%%%%%%%%%%%%%%%%%%%%%%%%%%%%%%%%%%%%%%%%%%%%%%%%%%%%%%%%%%%%%%%%%%%%%%%%%%%%%%%%%%%%%%%%%%%%%%%%%%%%%%%%%%%%%%%%
\section*{Data Availability Statement}

The analytical expressions and numerical parameters are given in the text. We used the xCoba package of xAct to derive the field equations in spherical symmetry. The data for Tables~\ref{tab:individual-thermal-optical} and~\ref{tab:linear} and Figs.~\ref{fig:horizons}--\ref{fig:temperature-comparison}, together with the code used in this work, are available from the author upon request.

%%%%%%%%%%%%%%%%%%%%%%%%%%%%%%%%%%%%%%%%%%%%%%%%%%%%%%%%%%%%%%%%%%%%%%%%%%%%%%%%%%%%%%%%%%%%%%%%%%%%%%%%%%%%%%%%%%%%%%%%%%%%%%%%%%%%%%%%%%%%%%%%%%%%%%%%%%%%%%%%%%%%%%%%%%%%%%%%%%%%%%%%%%%%%%%%%%%%%%%%%%%%%%%%%%%%%%%%%%%%%%%%%%%%%%%%%%%%%%%%%%%%%%%%%%%%%%%%%%%%%%%%%%%%%%%%%%%%%%%%%%%%%%%%%%%%%%%%%%%%%%%%%%%%%%%%%%%%%%%%%%%%%%%%%%%%%%%%%%%%%%%%%%%%%%%%%%%%%%%%%%%%%%%%%
\appendix
\section{A check of the radial field equations}\label{app:fieldcheck}

We give an independent derivation for arbitrary $\xi$. In terms of $N=\sqrt{AB}$, the curvature coupling on the norm constraint reads
\begin{equation}
 b^\mu b^\nu R_{\mu\nu}=sR^r{}_r+\frac{2U^2N'}{rN^3}.
\end{equation}
Since $W$ and $\lambda$ enter the static action algebraically, Eqs.~\eqref{eq:W} and~\eqref{eq:reducedvector} allow us to eliminate them wherever $W\ne0$. Their equations of motion cancel the terms proportional to $\delta W$ and $\delta\lambda$. Up to a total derivative, the gravitational and vector Lagrangian per unit Killing time and solid angle reads
\begin{equation}
 \kappa\mathscr L_{\rm rad}=N+\frac{r(\mathcal L A+\xi U^2)N'}{N^2}
 +\frac{\kappa r^2(U')^2}{2N}.
\end{equation}
Since $B=N^2/A$, the matter variation per unit time and solid angle is
\begin{equation}
 \int\dd r\,r^2\left[p_r\delta N-\frac{N}{2A}(\rho+p_r)\delta A\right].
\end{equation}
The $A$ and $N$ equations reproduce Eqs.~\eqref{eq:product} and~\eqref{eq:radial}, respectively. The $U$ equation gives $(r^2U'/N)'=2\xi rUN'/(\kappa N^2)$, in agreement with Eq.~\eqref{eq:reducedvector}.

For $\mathcal L\ne0$, it is also convenient to write the equations as a first order system. Let $E_U=U'$ and $\mathcal G=A'/A$. With $\Pi=(\log AB)'$ as in Sec.~\ref{sec:theory}, we have $\Pi=2N'/N$. From Eq.~\eqref{eq:product}, we obtain $\Pi=\kappa rB(\rho+p_r)/\mathcal L$. The radial equation gives
\begin{equation}
 \mathcal G=\frac1{\mathcal Lr}\left[B(1+\kappa r^2p_r)-\mathcal L
 -\frac{\xi U^2}{A}-\frac{2r\xi UE_U}{A}-\frac{\kappa r^2E_U^2}{2A}\right].
 \label{eq:PG}
\end{equation}
The two metric functions obey $A'=A\mathcal G$ and $B'=B(\Pi-\mathcal G)$. For the temporal component of the vector we have $U'=E_U$, where
\begin{equation}
 E_U'=-\frac{2E_U}{r}+\Pi\left(\frac{E_U}{2}+\frac{\xi U}{\kappa r}\right).
 \label{eq:ODE}
\end{equation}
Once these four equations have been integrated, Eq.~\eqref{eq:conserve} gives the tangential pressure $p_t=p_r+rp_r'/2+r(\rho+p_r)\mathcal G/4$. The radial vector equation determines the multiplier,
\begin{equation}
 \lambda=\frac\xi{\kappa B}\left[-\frac{A''}{2A}+\frac{(A')^2}{4A^2}
 +\frac{A'B'}{4AB}+\frac{B'}{rB}\right].
 \label{eq:closure}
\end{equation}
Here $A''/A=\mathcal G'+\mathcal G^2$, with $\mathcal G'$ obtained by differentiating Eq.~\eqref{eq:PG}. The angular equation follows from the covariant divergence of the metric equation once the vector and norm equations hold, together with Eq.~\eqref{eq:conserve}.

%%%%%%%%%%%%%%%%%%%%%%%%%%%%%%%%%%%%%%%%%%%%%%%%%%%%%%%%%%%%%%%%%%%%%%%%%%%%%%%%%%%%%%%%%%%%%%%%%%%%%%%%%%%%%%%%%%%%%%%%%%%%%%%%%%%%%%%%%%%%%%%%%%%%%%%%%%%%%%%%%%%%%%%%%%%%%%%%%%%%%%%%%%%%%%%%%%%%%%%%%%%%%%%%%%%%%%%%%%%%%%%%%%%%%%%%%%%%%%%%%%%%%%%%%%%%%%%%%%%%%%%%%%%%%%%%%%%%%%%%%%%%%%%%%%%%%%%%%%%%%%%%%%%%%%%%%%%%%%%%%%%%%%%%%%%%%%%%%%%%%%%%%%%%%%%%%%%%%%%%%%%%%%%%%

\section{Pure fields and exceptional vacuum parameters}\label{app:exceptional}

\subsection{Causal character and the horizon}

In the static orthonormal frame, the norm constraint admits the following parametrization up to an overall sign. Let $\eta_b(r)$ be the rapidity of the nonnull field and $w_b(r)\geq0$ the local amplitude of a null field. We have
\begin{equation}
\begin{array}{c|cc|c}
 &U&W&b^\mu b_\mu\\ \hline
 \text{spacelike}&b\sqrt A\sinh\eta_b&b\sqrt B\cosh\eta_b&b^2\\
 \text{timelike}&b\sqrt A\cosh\eta_b&b\sqrt B\sinh\eta_b&-b^2\\
 \text{null}&w_b\sqrt A&\sigma_b w_b\sqrt B&0
\end{array}.\label{eq:causaltable}
\end{equation}
The equations of motion fix the radial dependence of these amplitudes. At fixed rapidity the limit $b\to0$ sends the nonnull field to zero. A null configuration can have a finite nonzero $w_b$ independently of its norm.

A purely radial spacelike field has $W=b\sqrt B$, which diverges at a regular Killing horizon in the ingoing chart. A purely temporal timelike field gives $\boldsymbol{b}=b\sqrt A\,\dd v-b\sqrt B\,\dd r$ and encounters the same obstruction. The norm potential precludes an electromagnetic gauge shift.

For a mixed configuration at a stationary vacuum of the potential with $\rho=p_r=0$, $\xi\ne0$ and $\mathcal L\ne0$, we have $AB=C$ and $R_{rr}=0$. Let us consider a constant temporal component $U=q$. After normalizing the Killing time, the lapse is $A=f_0=1-2M_0/r$ and the radial metric function is $B=C/f_0$, where $C=1+\xi(s+q^2)$. The norm constraint gives
\begin{equation}
 W=\sigma_b\frac{\sqrt C}{f_0}\sqrt{q^2+sf_0}.
 \label{eq:vacuum}
\end{equation}
This solution agrees with the generic vacuum family of Zhu and Li \cite{ZhuLi2026}. Setting $q=0$ and $s=b^2$ gives the radial Casana metric \cite{Casana2018}. Moreover, at $\xi=\kappa/2$ the temporal field can take the form $U=q+Q_{\rm out}/r$ with the same Schwarzschild lapse, since the curvature coupling cancels its additional kinetic contribution. These limits reproduce the two component results of Ref.~\cite{Liu2026} and place the halo family within the known vacuum solutions.
For $q\geq0$, the timelike constant temporal solution is real throughout the exterior if $q\geq b$ and $C>0$. Extension through the horizon is subject to Sec.~\ref{sec:regularity}.

%%%%%%%%%%%%%%%%%%%%%%%%%%%%%%%%%%%%%%%%%%%%%%%%%%%%%%%%%%%%%%%%%%%%%%%%%%%%%%%%%%%%%%%%%%%%%%%%%%%%%%%%%%%%%%%%%%%%%%%%%%%%%%%%%%%%%%%%%%%%%%%%%%%%%%%%%%%%%%%%%%%%%%%%%%%%%%%%%%%%%%%%%%%%%%%%%%%%%%%%%%%%%%%%%%%%%%%%%%%%%%%%%%%%%%%%%%%%%%%%%%%%%%%%%%%%%%%%%%%%%%%%%%%%%%%%%%%%%%%%%%%%%%%%%%%%%%%%%%%%%%%%%%%%%%%%%%%%%%%%%%%%%%%%%%%%%%%%%%%%%%%%%%%%%%%%%%%%%%%%%%%%%%%%%

\subsection{Exceptional norm and coupling}

Division by $\mathcal L$ would remove exceptional configurations. Before dividing, Eq.~\eqref{eq:product} implies $\rho+p_r=0$ on $\mathcal L=0$. In the mixed sector used to derive that identity, a nonempty particle halo with $p_r=0$ cannot occupy this surface. For a spacelike norm it corresponds to $\xi=-1/b^2$, and for a timelike norm to $\xi=1/b^2$. For a nonzero null field, $s=0$ and $\mathcal L=1$ identically.

Consider first a mixed field at a stationary vacuum of the potential, so that $V=V_X=0$. The radial vector equation imposes $R_{rr}=0$. On $\mathcal L=0$, this condition admits additional local solutions. Let $r_{\rm loc}$ be the local horizon radius and $x_{\rm loc}=r/r_{\rm loc}-1$. We put $H=1/B$ and normalize the linear coefficient of $A$ to unity. For $U_{\rm loc}=U(r_{\rm loc})\ne0$ we define $k_{\rm loc}=(\dd U/\dd x_{\rm loc})_{x_{\rm loc}=0}/U_{\rm loc}$. Away from the degenerate intersection, $u_\xi=\kappa/\xi\ne2$. The leading terms are
\begin{equation}
\begin{aligned}
 A&=x_{\rm loc}+\left(-1-\frac{u_\xi k_{\rm loc}^2}{4}\right)x_{\rm loc}^2+O(x_{\rm loc}^3),\\
 H&=H_1x_{\rm loc}+H_1\left(-1+\frac{3u_\xi k_{\rm loc}^2}{4}\right)x_{\rm loc}^2+O(x_{\rm loc}^3),\\
 U&=U_{\rm loc}\left[1+k_{\rm loc} x_{\rm loc}-\left(\frac{k_{\rm loc}(k_{\rm loc}+2)}2+\frac{u_\xi k_{\rm loc}^3}{4}\right)x_{\rm loc}^2+O(x_{\rm loc}^3)\right],
\end{aligned}\label{eq:criticalseries}
\end{equation}
where $H_1=2u_\xi/[\kappa U_{\rm loc}^2(2+4k_{\rm loc}+u_\xi k_{\rm loc}^2)]$. These coefficients follow from the independent metric equations and agree with the local vacuum expansion of Zhu and Li \cite{ZhuLi2026}. The condition $H_1>0$ selects a static exterior. It excludes $k_{\rm loc}=0$ in the exceptional spacelike case, whereas the timelike $k_{\rm loc}=0$ limit includes Eq.~\eqref{eq:vacuum}. To identify a global black hole, this local expansion must also satisfy the outer boundary conditions.

At the intersection $\xi=\kappa/2$ and $s=-2/\kappa$, the stationary vacuum equations lose an independent restriction. On an interval where $rA'+4A\ne0$, the condition $R_{rr}=0$ determines $B$ from an admissible $A(r)$. Combining this condition with the vector first integral and the norm constraint, we find
\begin{equation}
\begin{aligned}
 \frac{B'}B&=\frac{r[2AA''-(A')^2]}{A(rA'+4A)},\\
 U&=\frac1r\left[c_2\pm\sqrt{\frac2\kappa}\int\sqrt{AB}\,\dd r\right],\\
 W&=\sigma_b\sqrt{\frac BA}\sqrt{U^2-\frac{2A}{\kappa}}.
\end{aligned}\label{eq:degenerate}
\end{equation}
Here $c_2$ is an integration constant and $\sigma_b$ is the radial sign in Eq.~\eqref{eq:W}. In a region free of halo matter, the radial vector equation gives $\lambda=\xi R_{rr}/(\kappa B)$. At the degenerate intersection the product equation becomes an identity, and the radial metric equation gives $[(rU)']^2=2AB/\kappa$. The relation for $B'/B$ in Eq.~\eqref{eq:degenerate} selects the stationary subset with $\lambda=0$. All matched halos constructed in the main text have $\mathcal L>0$.
In this stationary subset, the functional freedom agrees with the degenerate case of Ref.~\cite{ZhuLi2026}. In the presence of matter, $\mathcal L=0$ gives $p_r=-\rho$, and the radial equation at $\xi=\kappa/2$ reduces to $\kappa j_b^2/2=1-\kappa r^2\rho$. A nonzero density in this sector would scale as $r^{-2}$ and have radial tension.

Allowing arbitrary $\xi$ again, we consider a purely temporal configuration with $b^2=2/\kappa$. This case admits the following vacuum metrics \cite{LiZhu2026}. Let $R_{\rm p}>0$ be a length scale and put $\ell_b=\xi b^2$. In both cases the vector is $\boldsymbol{b}=\sqrt{2/\kappa}\sqrt{-g_{tt}}\,\dd t$. With $f_\varrho=1-R_{\rm p}/\varrho$, we obtain
\begin{equation}
\begin{aligned}
 \dd s_1^2&=-\left(\frac r{R_{\rm p}}\right)^{2(2/\ell_b-1)}\dd t^2+\frac4{\ell_b^2}\dd r^2+r^2\dd\Omega^2,\\
 \dd s_2^2&=-f_\varrho^{\,2-\ell_b}\dd t^2+f_\varrho^{\,\ell_b-2}\dd\varrho^2+\varrho^2 f_\varrho^{\,\ell_b}\dd\Omega^2.
\end{aligned}\label{eq:puremetrics}
\end{equation}
The first expression holds for $\ell_b\ne0$. In the second metric $\varrho>R_{\rm p}$ is an auxiliary radial coordinate and $r=\varrho f_\varrho^{\ell_b/2}$ is the areal radius. Neither geometry belongs to the regular mixed family studied here.

%%%%%%%%%%%%%%%%%%%%%%%%%%%%%%%%%%%%%%%%%%%%%%%%%%%%%%%%%%%%%%%%%%%%%%%%%%%%%%%%%%%%%%%%%%%%%%%%%%%%%%%%%%%%%%%%%%%%%%%%%%%%%%%%%%%%%%%%%%%%%%%%%%%%%%%%%%%%%%%%%%%%%%%%%%%%%%%%%%%%%%%%%%%%%%%%%%%%%%%%%%%%%%%%%%%%%%%%%%%%%%%%%%%%%%%%%%%%%%%%%%%%%%%%%%%%%%%%%%%%%%%%%%%%%%%%%%%%%%%%%%%%%%%%%%%%%%%%%%%%%%%%%%%%%%%%%%%%%%%%%%%%%%%%%%%%%%%%%%%%%%%%%%%%%%%%%%%%%%%%%%%%%%%%%

\section{Analytic representations at finite density}\label{app:analytic}
\subsection{Lauricella primitive}\label{sec:analytic}

For the Hernquist, Jaffe and Plummer profiles, partial fraction decomposition gives the redshift as a product of powers when the polynomial roots are simple. Let $\boldsymbol n=(n_1,\ldots,n_m)$, with $|\boldsymbol n|=\sum_{j=1}^m n_j$. For parameters $a_D,c_D$ and $\boldsymbol\beta=(\beta_1,\ldots,\beta_m)$, the Lauricella function of $\boldsymbol x=(x_1,\ldots,x_m)$ is defined by \cite{Lauricella1893}
\begin{equation}
\mathrm F_D^{(m)}(a_D;\boldsymbol\beta;c_D;\boldsymbol x)=\sum_{n_1,\ldots,n_m\geq0}\frac{(a_D)_{|\boldsymbol n|}}{(c_D)_{|\boldsymbol n|}}\prod_{j=1}^{m}\frac{(\beta_j)_{n_j}x_j^{n_j}}{n_j!},
\label{eq:LauricellaDef}
\end{equation}
where $(a_D)_n$ is the rising factorial, $(a_D)_0=1$ and $(a_D)_n=\prod_{k=0}^{n-1}(a_D+k)$ for $n\geq1$. Here $c_D\notin\{0,-1,-2,\ldots\}$. All applications in the text have $c_D=2$. Equation~\eqref{eq:LauricellaDef} converges for $\max_j|x_j|<1$. Outside that domain the continuation is fixed from the normalized outer boundary, as in the general theory of $\mathrm F_D$ \cite{Bezrodnykh2018}.

For $\boldsymbol\nu=(\nu_1,\ldots,\nu_m)$ and nonzero constants $a_j$, termwise differentiation gives
\begin{equation}
\frac{\mathrm{d}}{\mathrm{d}\delta}\left[\delta\,\mathrm F_D^{(m)}\!\left(1;-\boldsymbol\nu;2;\left(-\frac\delta{a_j}\right)_{j=1}^{m}\right)\right]=\prod_{j=1}^{m}\left(1+\frac\delta{a_j}\right)^{\nu_j}.\label{eq:FDprimitive}
\end{equation}
The coefficient identity $(n+1)(1)_n/(2)_n=1$ proves Eq.~\eqref{eq:FDprimitive} term by term. In Eqs.~\eqref{eq:HclosedU} and~\eqref{eq:JclosedU} we take $a_j=R_t-\zeta_{i,j}$ for $i=H,J$, respectively. In Eq.~\eqref{eq:PlummerClosedU}, the increment is $\upsilon-\upsilon_t$ and $a_j=\upsilon_t-\widetilde\zeta_j$.

%%%%%%%%%%%%%%%%%%%%%%%%%%%%%%%%%%%%%%%%%%%%%%%%%%%%%%%%%%%%%%%%%%%%%%%%%%%%%%%%%%%%%%%%%%%%%%%%%%%%%%%%%%%%%%%%%%%%%%%%%%%%%%%%%%%%%%%%%%%%%%%%%%%%%%%%%%%%%%%%%%%%%%%%%%%%%%%%%%%%%%%%%%%%%%%%%%%%%%%%%%%%%%%%%%%%%%%%%%%%%%%%%%%%%%%%%%%%%%%%%%%%%%%%%%%%%%%%%%%%%%%%%%%%%%%%%%%%%%%%%%%%%%%%%%%%%%%%%%%%%%%%%%%%%%%%%%%%%%%%%%%%%%%%%%%%%%%%%%%%%%%%%%%%%%%%%%%%%%%%%%%%%%%%%

\subsection{Recurrence relations and their convergence}\label{sec:analyticseries}

At an expansion radius ${\mathcal R}$ in $[R_0,R_t]$, let $z=r-{\mathcal R}$ and $H_D=(\log D_{i,c})'$. We suppress the labels $i,c$ on the field coefficients and write the five Taylor series in the form
\begin{equation}
 \bigl(\rho_i,F_{i,c},H_D,D_{i,c},U_{i,c}\bigr)({\mathcal R}+z)
 =\sum_{n=0}^{\infty}\bigl(\varrho_{i,n},f_n^{({\mathcal R})},h_n,d_n,u_n\bigr)z^n .
 \label{eq:analyticSeries}
\end{equation}
In particular, $f_0^{({\mathcal R})}=F_{i,c}({\mathcal R})$ is distinct from the vacuum function $f_0(r)$. The mass and redshift equations give $(rF)'=1-\mathcal K_c r^2\rho_i$ and $FH_D=\mathcal K_c r\rho_i/2$. Substituting the series into these equations, together with $D'=H_D D$ and $(rU)'=qD$, we obtain
\begin{equation}
\begin{aligned}
f_{n+1}^{({\mathcal R})}&=\frac{\delta_{n0}-(n+1)f_n^{({\mathcal R})}-\mathcal K_c({\mathcal R}^2\varrho_{i,n}+2{\mathcal R}\varrho_{i,n-1}+\varrho_{i,n-2})}{{\mathcal R}(n+1)},\\
h_n&=\frac{\frac{\mathcal K_c}{2}({\mathcal R}\varrho_{i,n}+\varrho_{i,n-1})-\sum_{j=1}^{n}f_j^{({\mathcal R})}h_{n-j}}{f_0^{({\mathcal R})}},\\
d_{n+1}&=\frac1{n+1}\sum_{j=0}^{n}h_jd_{n-j},\\
u_{n+1}&=\frac{qd_n/(n+1)-u_n}{{\mathcal R}}.
\end{aligned}\label{eq:analyticRecurrence}
\end{equation}
Here $\delta_{n0}$ is the Kronecker delta and $\varrho_{i,n}=0$ for $n<0$. Let $\ell_{i,n}$ denote the coefficient of $z^n$ in $\dd\log\mathfrak h_i(({\mathcal R}+z)/a)/\dd z$, as illustrated for the NFW profile in Eq.~\eqref{eq:coeff-N}. Starting from $\varrho_{i,0}=\rho_i({\mathcal R})$, we obtain
\begin{equation}
\varrho_{i,n+1}=\frac1{n+1}\sum_{j=0}^{n}\ell_{i,j}\varrho_{i,n-j}.\label{eq:densityRecurrence}
\end{equation}
For Hernquist and Jaffe the remaining inputs are
\begin{equation}
\begin{aligned}
 \ell_{H,n}&=(-1)^{n+1}\left[\frac1{{\mathcal R}^{n+1}}+\frac3{({\mathcal R}+a)^{n+1}}\right],\\
 \ell_{J,n}&=2(-1)^{n+1}\left[\frac1{{\mathcal R}^{n+1}}+\frac1{({\mathcal R}+a)^{n+1}}\right].
\end{aligned}
\end{equation}
The Plummer coefficients are given just below Eq.~\eqref{eq:realPair}.

At ${\mathcal R}=R_t$ all density coefficients refer to the analytic continuation from inside the halo. Matching to the exterior gives $d_0=1$ and $u_0=q+Q_{\rm out}/{\mathcal R}$. With $h_0=\mathcal K_c{\mathcal R}\rho_i({\mathcal R})/(2f_0^{({\mathcal R})})$, the first terms are
\begin{equation}
\begin{aligned}
f_1^{({\mathcal R})}&=\frac{1-f_0^{({\mathcal R})}-\mathcal K_c{\mathcal R}^2\rho_i({\mathcal R})}{\mathcal R},\\
h_1&=h_0\left(\frac1{\mathcal R}+\ell_{i,0}-\frac{f_1^{({\mathcal R})}}{f_0^{({\mathcal R})}}\right),\\
D_{i,c}({\mathcal R}+z)&=1+h_0 z+\frac{h_0^2+h_1}{2}z^2+O(z^3),\\
U_{i,c}({\mathcal R}+z)&=q+\frac{Q_{\rm out}}{\mathcal R}-\frac{Q_{\rm out}}{{\mathcal R}^2}z+\left(\frac{Q_{\rm out}}{{\mathcal R}^3}+\frac{qh_0}{2{\mathcal R}}\right)z^2+O(z^3).
\end{aligned}\label{eq:analyticFirstTerms}
\end{equation}
The halo first contributes to $U$ at order $z^2$ because $U'(R_t)$ is fixed by $Q_{\rm out}$.

Positivity of $F$ on the real interval alone does not prescribe a convergence radius. Let $\sigma$ denote the radius of a complex disk with $0<\sigma<{\mathcal R}$. Suppose that the density continued from within the halo is holomorphic in a neighbourhood of $|z|\leq\sigma$ and let $\rho^{\rm bd}$ bound $|\rho_i({\mathcal R}+z)|$ there. A sufficient condition for $F$ to have no zeros in the disk is
\begin{equation}
E={\mathcal R}f_0^{({\mathcal R})}-\sigma\left[1+\mathcal K_c({\mathcal R}+\sigma)^2\rho^{\rm bd}\right]>0.\label{eq:analyticDisk}
\end{equation}
Indeed, integration along a straight segment gives $|({\mathcal R}+z)F({\mathcal R}+z)-{\mathcal R}f_0^{({\mathcal R})}|\leq\sigma[1+\mathcal K_c({\mathcal R}+\sigma)^2\rho^{\rm bd}]$. In this manner, $|F|\geq E/({\mathcal R}+\sigma)$ and the fields remain holomorphic in the disk.

The redshift equation now gives $|H_D|\leq H_\sigma$, where $H_\sigma=\mathcal K_c({\mathcal R}+\sigma)^2\rho^{\rm bd}/(2E)$. Integrating once, we find $|D|\leq M_D$ with $M_D=|d_0|e^{\sigma H_\sigma}$. The first integral $(rU)'=qD$ gives the corresponding bound on the temporal component,
\begin{equation}
 |U|\leq M_U\equiv\frac{{\mathcal R}|u_0|+|q|\sigma M_D}{{\mathcal R}-\sigma}.
 \label{eq:analyticBounds}
\end{equation}
Let $M_{\mathcal F}$ be $M_D$ for $\mathcal F=D$ and $M_U$ for $\mathcal F=U$. We put $\mathcal F_n=\mathcal F^{(n)}({\mathcal R})/n!$ and $\theta_z=|z|/\sigma<1$. For a truncation at order $n_*\geq0$, Cauchy's estimate gives
\begin{equation}
 \left|\mathcal F({\mathcal R}+z)-\sum_{n=0}^{n_*}\mathcal F_n z^n\right|\leq M_{\mathcal F}\frac{\theta_z^{n_*+1}}{1-\theta_z}.
 \label{eq:analyticError}
\end{equation}
Since the density is analytic and $f_0^{({\mathcal R})}>0$, overlapping disks cover the finite halo. Complex singularities or zeros of $F$ may prevent a single expansion about $R_t$ from reaching $R_0$. Equation~\eqref{eq:analyticError} assumes exact initial data in each disk. In numerical continuation one must also propagate the errors from the preceding disk.

We denote the density bound for each profile by $\rho_i^{\rm bd}$. For the Hernquist, Jaffe and NFW halos we may take
\begin{equation}
\begin{aligned}
 \rho_{H}^{\rm bd}&=\frac{\rho_sa^4}{({\mathcal R}-\sigma)({\mathcal R}+a-\sigma)^3},\\
 \rho_{J}^{\rm bd}&=\frac{\rho_sa^4}{({\mathcal R}-\sigma)^2({\mathcal R}+a-\sigma)^2},\\
 \rho_{N}^{\rm bd}&=\frac{\rho_sa^3}{({\mathcal R}-\sigma)({\mathcal R}+a-\sigma)^2}.
\end{aligned}
\end{equation}
Let $L_\sigma=\sqrt{{\mathcal R}^2+a^2}-\sigma$. For the King--type, Plummer and pseudo-isothermal profiles, we may take $\rho_{i}^{\rm bd}=\rho_s(a/L_\sigma)^p$ with $p=3,5,2$, respectively. The extra factor in the Burkert density gives $\rho_{B}^{\rm bd}=\rho_sa^3/[({\mathcal R}+a-\sigma)L_\sigma^2]$.

For Moore, let $S_\sigma={\mathcal R}^{3/2}+a^{3/2}-3\sigma\sqrt{{\mathcal R}+\sigma}/2>0$. The choice $\rho_{M}^{\rm bd}=\rho_sa^3/[({\mathcal R}-\sigma)^{3/2}S_\sigma]$ bounds the analytically continued density on $|z|\leq\sigma<{\mathcal R}$. It can be inserted directly into Eqs.~\eqref{eq:analyticDisk} and \eqref{eq:analyticError}.
For Einasto put $B_\sigma=\max\{({\mathcal R}-\sigma)^{\alpha_E-1},({\mathcal R}+\sigma)^{\alpha_E-1}\}$ and choose $\rho_{E}^{\rm bd}=\rho_E({\mathcal R})\exp(2\sigma a^{-\alpha_E}B_\sigma)$, with $0<\sigma<{\mathcal R}$. Bounding the logarithmic density variation along the complex line segment proves this choice.

As checks on the Einasto coefficients, we find
\begin{equation}
 \varrho_{E,n}=
 \begin{cases}
  \displaystyle\frac{\rho_E({\mathcal R})}{n!}\left(-\frac2a\right)^n, & \alpha_E=1,\\[6pt]
  \displaystyle\frac{(-1)^n\rho_E({\mathcal R})}{a^nn!}\,\mathrm H_n({\mathcal R}/a), & \alpha_E=2.
 \end{cases}
 \label{eq:EinastoSpecial}
\end{equation}
Here $\mathrm H_n$ denotes the physicists' Hermite polynomial, defined by $e^{2xt-t^2}=\sum_{n\geq0}\mathrm H_n(x)t^n/n!$.

%%%%%%%%%%%%%%%%%%%%%%%%%%%%%%%%%%%%%%%%%%%%%%%%%%%%%%%%%%%%%%%%%%%%%%%%%%%%%%%%%%%%%%%%%%%%%%%%%%%%%%%%%%%%%%%%%%%%%%%%%%%%%%%%%%%%%%%%%%%%%%%%%%%%%%%%%%%%%%%%%%%%%%%%%%%%%%%%%%%%%%%%%%%%%%%%%%%%%%%%%%%%%%%%%%%%%%%%%%%%%%%%%%%%%%%%%%%%%%%%%%%%%%%%%%%%%%%%%%%%%%%%%%%%%%%%%%%%%%%%%%%%%%%%%%%%%%%%%%%%%%%%%%%%%%%%%%%%%%%%%%%%%%%%%%%%%%%%%%%%%%%%%%%%%%%%%%%%%%%%%%%%%%%%%

\subsection{Generalized density law}
Several profiles are special cases of the density law $\mathfrak h(x)=x^{-\gamma}(1+x^\alpha)^{-(\beta-\gamma)/\alpha}$ \cite{Dehnen1993,Zhao1996}. The inner and outer logarithmic slopes are $-\gamma$ and $-\beta$, respectively. We take $\gamma<3$ for convergence of the mass integral at the origin and $\alpha>0$ for the transition between the two regimes. Integrating $x^2\mathfrak h(x)$ from the origin gives
\begin{equation}
 \mathcal H(x)=\frac{x^{3-\gamma}}{3-\gamma}
 {}_2F_1\!\left(\frac{3-\gamma}{\alpha},\frac{\beta-\gamma}{\alpha};
 1+\frac{3-\gamma}{\alpha};-x^\alpha\right),
\end{equation}
where $\!{}_2F_1$ is the Gauss hypergeometric function. The triples $(\alpha,\beta,\gamma)$ for $H,J,P,N,M,K,I$ are $(1,4,1)$, $(1,4,2)$, $(2,5,0)$, $(1,3,1)$, $(3/2,3,3/2)$, $(2,3,0)$ and $(2,2,0)$, respectively.

%%%%%%%%%%%%%%%%%%%%%%%%%%%%%%%%%%%%%%%%%%%%%%%%%%%%%%%%%%%%%%%%%%%%%%%%%%%%%%%%%%%%%%%%%%%%%%%%%%%%%%%%%%%%%%%%%%%%%%%%%%%%%%%%%%%%%%%%%%%%%%%%%%%%%%%%%%%%%%%%%%%%%%%%%%%%%%%%%%%%%%%%%%%%%%%%%%%%%%%%%%%%%%%%%%%%%%%%%%%%%%%%%%%%%%%%%%%%%%%%%%%%%%%%%%%%%%%%%%%%%%%%%%%%%%%%%%%%%%%%%%%%%%%%%%%%%%%%%%%%%%%%%%%%%%%%%%%%%%%%%%%%%%%%%%%%%%%%%%%%%%%%%%%%%%%%%%%%%%%%%%%%%%%%%

\section{Evaluation of the Einasto redshift}\label{app:primitives}

With $t_x=k_E x^{\alpha_E}$ as in Sec.~\ref{sec:weakmetrics} and $Z>0$, the incomplete $H$-function in Eq.~\eqref{eq:weakEinastoGeneral} has the Mellin representation~\cite{Srivastava2018IH}
\begin{equation}
\begin{aligned}
 \mathcal I(Z,t_x)&=\frac{1}{2\pi\mathrm i}\int_{\sigma_{\rm M}-\mathrm i\infty}^{\sigma_{\rm M}+\mathrm i\infty}
 \Gamma(s_{\rm M})\Gamma(1-s_{\rm M})\Gamma\!\left(\frac{3-s_{\rm M}}{\alpha_E},t_x\right)Z^{-s_{\rm M}}\dd s_{\rm M} =\int_{t_x}^\infty\frac{t^{3/\alpha_E-1}e^{-t}}{1+Zt^{1/\alpha_E}}\dd t ,
\end{aligned}
\label{eq:Einastocont}
\end{equation}
where $s_{\rm M}$ is the Mellin variable, $\operatorname{Re}s_{\rm M}=\sigma_{\rm M}$ and $0<\sigma_{\rm M}<1$. Here $\Gamma(s_{\rm M})$ is Euler's gamma function. For complex $p$ and $t_x>0$, $\Gamma(p,t_x)=\int_{t_x}^\infty t^{p-1}e^{-t}\dd t$ is the upper incomplete gamma function. To obtain the second line, we insert this integral into the first one and use the inverse Mellin transform of $\Gamma(s_{\rm M})\Gamma(1-s_{\rm M})$. The second line gives the analytic continuation of $\mathcal I$ to $Z=-1/(w k_E^{1/\alpha_E})$. The pole of the integrand at $t=k_Ew^{\alpha_E}$ lies below $t_x$ since $x>w$. Differentiating $c_E\mathcal I(Z,t_x)/w$ with respect to $x$ gives $x^2 e^{k_E-t_x}/(x-w)$, as in Eq.~\eqref{eq:compact-functions}.

For a positive integer Einasto index $n_E=1/\alpha_E$, the change of variable $t_x=k_E x^{1/n_E}$ gives a simpler expression. Writing $x^2/(x-w)=x+w+w^2/(x-w)$, we need only decompose $\dd\log(x-w)$ into simple poles. Their positions are $\omega_j=k_E w^{1/n_E}\exp(2\pi\mathrm i j/n_E)$ for $j=0,\ldots,n_E-1$. We obtain
\begin{equation}
\begin{aligned}
 P_E(x)=-e^{2n_E}\Biggl\{&
 \frac{n_E}{k_E^{2n_E}}\Gamma(2n_E,t_x)+\frac{n_E w}{k_E^{n_E}}\Gamma(n_E,t_x) +w^2\sum_{j=0}^{n_E-1}e^{-\omega_j}\Gamma(0,t_x-\omega_j)\Biggr\}.
\end{aligned}
\label{eq:Einasto-integer}
\end{equation}
Here $\operatorname{Re}(t_x-\omega_j)>0$, so we can use $\Gamma(0,z)=\int_1^\infty e^{-zt}\dd t/t$ for $\operatorname{Re}z>0$. The nonreal roots occur in conjugate pairs, giving a real sum. For $n_E=1$ we find $P_E(x)=-e^{2-2x}[(x+w)/2+1/4]+w^2 e^{2-2w}\operatorname{Ei}[-2(x-w)]$. For $n_E=2$ we recover Eq.~\eqref{eq:weakEinastoHalf}.

For any $\alpha_E>0$, put $k=k_E/a^{\alpha_E}$. Expanding Eq.~\eqref{eq:compact-functions} in $h/y$ gives
\begin{equation}
\Lambda_E(r)=\frac{e^{2/\alpha_E}}{\alpha_E}\sum_{n=0}^{\infty}h^nk^{(n-2)/\alpha_E}\left[\Gamma\!\left(\frac{2-n}{\alpha_E},kr^{\alpha_E}\right)-\Gamma\!\left(\frac{2-n}{\alpha_E},kR_t^{\alpha_E}\right)\right].\label{eq:weakEinastoGamma}
\end{equation}
The positive lower limits in the gamma integrals allow $(2-n)/\alpha_E\leq0$. Since $h/R_0<1$, the series converges absolutely and uniformly throughout the halo. For the sum $\Lambda_{E,n_*}$ through $n=n_*$, we find
\begin{equation}
0\leq\Lambda_E(r)-\Lambda_{E,n_*}(r)\leq\left(\frac hr\right)^{n_*+1}\frac{a^3[\mathcal H_E(R_t/a)-\mathcal H_E(r/a)]}{r-h}.\label{eq:weakEinastoTail}
\end{equation}
By Eq.~\eqref{eq:domain}, $(h/r)^{n_*+1}<3^{-(n_*+1)}$ everywhere in the halo.

\bibliography{main}

\begin{thebibliography}{90}%
\makeatletter
\providecommand \@ifxundefined [1]{%
 \@ifx{#1\undefined}
}%
\providecommand \@ifnum [1]{%
 \ifnum #1\expandafter \@firstoftwo
 \else \expandafter \@secondoftwo
 \fi
}%
\providecommand \@ifx [1]{%
 \ifx #1\expandafter \@firstoftwo
 \else \expandafter \@secondoftwo
 \fi
}%
\providecommand \natexlab [1]{#1}%
\providecommand \enquote  [1]{``#1''}%
\providecommand \bibnamefont  [1]{#1}%
\providecommand \bibfnamefont [1]{#1}%
\providecommand \citenamefont [1]{#1}%
\providecommand \href@noop [0]{\@secondoftwo}%
\providecommand \href [0]{\begingroup \@sanitize@url \@href}%
\providecommand \@href[1]{\@@startlink{#1}\@@href}%
\providecommand \@@href[1]{\endgroup#1\@@endlink}%
\providecommand \@sanitize@url [0]{\catcode `\\12\catcode `\$12\catcode
  `\&12\catcode `\#12\catcode `\^12\catcode `\_12\catcode `\%12\relax}%
\providecommand \@@startlink[1]{}%
\providecommand \@@endlink[0]{}%
\providecommand \url  [0]{\begingroup\@sanitize@url \@url }%
\providecommand \@url [1]{\endgroup\@href {#1}{\urlprefix }}%
\providecommand \urlprefix  [0]{URL }%
\providecommand \Eprint [0]{\href }%
\providecommand \doibase [0]{http://dx.doi.org/}%
\providecommand \selectlanguage [0]{\@gobble}%
\providecommand \bibinfo  [0]{\@secondoftwo}%
\providecommand \bibfield  [0]{\@secondoftwo}%
\providecommand \translation [1]{[#1]}%
\providecommand \BibitemOpen [0]{}%
\providecommand \bibitemStop [0]{}%
\providecommand \bibitemNoStop [0]{.\EOS\space}%
\providecommand \EOS [0]{\spacefactor3000\relax}%
\providecommand \BibitemShut  [1]{\csname bibitem#1\endcsname}%
\let\auto@bib@innerbib\@empty
%</preamble>
\bibitem [{\citenamefont {Visser}(1992)}]{Visser1992Halo}%
  \BibitemOpen
  \bibfield  {author} {\bibinfo {author} {\bibfnamefont {Matt}\ \bibnamefont
  {Visser}},\ }\bibfield  {title} {\enquote {\bibinfo {title} {{Dirty black
  holes: Thermodynamics and horizon structure}},}\ }\href {\doibase
  10.1103/PhysRevD.46.2445} {\bibfield  {journal} {\bibinfo  {journal}
  {Physical Review D}\ }\textbf {\bibinfo {volume} {46}},\ \bibinfo {pages}
  {2445--2451} (\bibinfo {year} {1992})}\BibitemShut {NoStop}%
\bibitem [{\citenamefont {Cardoso}\ \emph
  {et~al.}(2022{\natexlab{a}})\citenamefont {Cardoso}, \citenamefont
  {Destounis}, \citenamefont {Duque}, \citenamefont {Macedo},\ and\
  \citenamefont {Maselli}}]{Cardoso2022}%
  \BibitemOpen
  \bibfield  {author} {\bibinfo {author} {\bibfnamefont {Vitor}\ \bibnamefont
  {Cardoso}}, \bibinfo {author} {\bibfnamefont {Kyriakos}\ \bibnamefont
  {Destounis}}, \bibinfo {author} {\bibfnamefont {Francisco}\ \bibnamefont
  {Duque}}, \bibinfo {author} {\bibfnamefont {Rodrigo~Panosso}\ \bibnamefont
  {Macedo}}, \ and\ \bibinfo {author} {\bibfnamefont {Andrea}\ \bibnamefont
  {Maselli}},\ }\bibfield  {title} {\enquote {\bibinfo {title} {{Black holes in
  galaxies: Environmental impact on gravitational-wave generation and
  propagation}},}\ }\href {\doibase 10.1103/PhysRevD.105.L061501} {\bibfield
  {journal} {\bibinfo  {journal} {Physical Review D}\ }\textbf {\bibinfo
  {volume} {105}},\ \bibinfo {pages} {L061501} (\bibinfo {year}
  {2022}{\natexlab{a}})},\ \Eprint {http://arxiv.org/abs/2109.00005}
  {arXiv:2109.00005} \BibitemShut {NoStop}%
\bibitem [{\citenamefont {Maeda}\ \emph {et~al.}(2025)\citenamefont {Maeda},
  \citenamefont {Cardoso},\ and\ \citenamefont {Wang}}]{Maeda2025}%
  \BibitemOpen
  \bibfield  {author} {\bibinfo {author} {\bibfnamefont {Kei-ichi}\
  \bibnamefont {Maeda}}, \bibinfo {author} {\bibfnamefont {Vitor}\ \bibnamefont
  {Cardoso}}, \ and\ \bibinfo {author} {\bibfnamefont {Anzhong}\ \bibnamefont
  {Wang}},\ }\bibfield  {title} {\enquote {\bibinfo {title} {{Einstein cluster
  as central spiky distribution of galactic dark matter}},}\ }\href {\doibase
  10.1103/PhysRevD.111.044060} {\bibfield  {journal} {\bibinfo  {journal}
  {Physical Review D}\ }\textbf {\bibinfo {volume} {111}},\ \bibinfo {pages}
  {044060} (\bibinfo {year} {2025})},\ \Eprint
  {http://arxiv.org/abs/2410.04175} {arXiv:2410.04175 [gr-qc]} \BibitemShut
  {NoStop}%
\bibitem [{\citenamefont {Toshmatov}\ \emph {et~al.}(2026)\citenamefont
  {Toshmatov}, \citenamefont {Rahimov},\ and\ \citenamefont
  {Stuchl{\'i}k}}]{ToshmatovRahimovStuchlik2026}%
  \BibitemOpen
  \bibfield  {author} {\bibinfo {author} {\bibfnamefont {Bobir}\ \bibnamefont
  {Toshmatov}}, \bibinfo {author} {\bibfnamefont {Ozodbek}\ \bibnamefont
  {Rahimov}}, \ and\ \bibinfo {author} {\bibfnamefont {Zden{\v e}k}\
  \bibnamefont {Stuchl{\'i}k}},\ }\href@noop {} {\enquote {\bibinfo {title}
  {{Black hole surrounded by a galactic halo with an inner edge}},}\ }
  (\bibinfo {year} {2026}),\ \Eprint {http://arxiv.org/abs/2612.16367}
  {arXiv:2612.16367 [gr-qc]} \BibitemShut {NoStop}%
\bibitem [{\citenamefont {{GRAVITY Collaboration}}(2020)}]{GRAVITY2020}%
  \BibitemOpen
  \bibfield  {author} {\bibinfo {author} {\bibnamefont {{GRAVITY
  Collaboration}}},\ }\bibfield  {title} {\enquote {\bibinfo {title}
  {{Detection of the Schwarzschild precession in the orbit of the star S2 near
  the Galactic centre massive black hole}},}\ }\href {\doibase
  10.1051/0004-6361/202037813} {\bibfield  {journal} {\bibinfo  {journal}
  {Astronomy and Astrophysics}\ }\textbf {\bibinfo {volume} {636}},\ \bibinfo
  {pages} {L5} (\bibinfo {year} {2020})},\ \Eprint
  {http://arxiv.org/abs/2004.07187} {arXiv:2004.07187 [astro-ph.GA]}
  \BibitemShut {NoStop}%
\bibitem [{\citenamefont {{Event Horizon Telescope
  Collaboration}}(2019)}]{EHT2019M87}%
  \BibitemOpen
  \bibfield  {author} {\bibinfo {author} {\bibnamefont {{Event Horizon
  Telescope Collaboration}}},\ }\bibfield  {title} {\enquote {\bibinfo {title}
  {{First M87 Event Horizon Telescope Results. VI. The Shadow and Mass of the
  Central Black Hole}},}\ }\href {\doibase 10.3847/2041-8213/ab1141} {\bibfield
   {journal} {\bibinfo  {journal} {Astrophysical Journal Letters}\ }\textbf
  {\bibinfo {volume} {875}},\ \bibinfo {pages} {L6} (\bibinfo {year} {2019})},\
  \Eprint {http://arxiv.org/abs/1906.11243} {arXiv:1906.11243 [astro-ph.GA]}
  \BibitemShut {NoStop}%
\bibitem [{\citenamefont {{Event Horizon Telescope
  Collaboration}}(2022)}]{EHT2022SgrA}%
  \BibitemOpen
  \bibfield  {author} {\bibinfo {author} {\bibnamefont {{Event Horizon
  Telescope Collaboration}}},\ }\bibfield  {title} {\enquote {\bibinfo {title}
  {{First Sagittarius A* Event Horizon Telescope Results. VI. Testing the Black
  Hole Metric}},}\ }\href {\doibase 10.3847/2041-8213/ac6756} {\bibfield
  {journal} {\bibinfo  {journal} {Astrophysical Journal Letters}\ }\textbf
  {\bibinfo {volume} {930}},\ \bibinfo {pages} {L17} (\bibinfo {year}
  {2022})},\ \Eprint {http://arxiv.org/abs/2311.09484} {arXiv:2311.09484
  [astro-ph.HE]} \BibitemShut {NoStop}%
\bibitem [{\citenamefont {Sadeghi}\ \emph {et~al.}(2026)\citenamefont
  {Sadeghi}, \citenamefont {Firouzjaee},\ and\ \citenamefont
  {Fakhry}}]{SadeghiFirouzjaeeFakhry2026}%
  \BibitemOpen
  \bibfield  {author} {\bibinfo {author} {\bibfnamefont {Armin}\ \bibnamefont
  {Sadeghi}}, \bibinfo {author} {\bibfnamefont {Javad~T.}\ \bibnamefont
  {Firouzjaee}}, \ and\ \bibinfo {author} {\bibfnamefont {Saeed}\ \bibnamefont
  {Fakhry}},\ }\href@noop {} {\enquote {\bibinfo {title} {{Black hole shadows
  and quasinormal modes with dark matter at the horizon}},}\ } (\bibinfo {year}
  {2026}),\ \Eprint {http://arxiv.org/abs/2610.30312} {arXiv:2610.30312
  [gr-qc]} \BibitemShut {NoStop}%
\bibitem [{\citenamefont {Xu}\ \emph {et~al.}(2018)\citenamefont {Xu},
  \citenamefont {Hou}, \citenamefont {Gong},\ and\ \citenamefont
  {Wang}}]{Xu2018}%
  \BibitemOpen
  \bibfield  {author} {\bibinfo {author} {\bibfnamefont {Zhaoyi}\ \bibnamefont
  {Xu}}, \bibinfo {author} {\bibfnamefont {Xian}\ \bibnamefont {Hou}}, \bibinfo
  {author} {\bibfnamefont {Xiaobo}\ \bibnamefont {Gong}}, \ and\ \bibinfo
  {author} {\bibfnamefont {Jiancheng}\ \bibnamefont {Wang}},\ }\bibfield
  {title} {\enquote {\bibinfo {title} {{Black hole space-time in dark matter
  halo}},}\ }\href {\doibase 10.1088/1475-7516/2018/09/038} {\bibfield
  {journal} {\bibinfo  {journal} {Journal of Cosmology and Astroparticle
  Physics}\ }\textbf {\bibinfo {volume} {2018}},\ \bibinfo {pages} {038}
  (\bibinfo {year} {2018})},\ \Eprint {http://arxiv.org/abs/1803.00767}
  {arXiv:1803.00767} \BibitemShut {NoStop}%
\bibitem [{\citenamefont {Konoplya}\ and\ \citenamefont
  {Zhidenko}(2022)}]{KonoplyaZhidenko2022}%
  \BibitemOpen
  \bibfield  {author} {\bibinfo {author} {\bibfnamefont {R.~A.}\ \bibnamefont
  {Konoplya}}\ and\ \bibinfo {author} {\bibfnamefont {A.}~\bibnamefont
  {Zhidenko}},\ }\bibfield  {title} {\enquote {\bibinfo {title} {{Solutions of
  the Einstein equations for a black hole surrounded by a galactic halo}},}\
  }\href {\doibase 10.3847/1538-4357/ac76bc} {\bibfield  {journal} {\bibinfo
  {journal} {Astrophysical Journal}\ }\textbf {\bibinfo {volume} {933}},\
  \bibinfo {pages} {166} (\bibinfo {year} {2022})},\ \Eprint
  {http://arxiv.org/abs/2202.02205} {arXiv:2202.02205} \BibitemShut {NoStop}%
\bibitem [{\citenamefont {Figueiredo}\ \emph {et~al.}(2023)\citenamefont
  {Figueiredo}, \citenamefont {Maselli},\ and\ \citenamefont
  {Cardoso}}]{Figueiredo2023}%
  \BibitemOpen
  \bibfield  {author} {\bibinfo {author} {\bibfnamefont {Enzo}\ \bibnamefont
  {Figueiredo}}, \bibinfo {author} {\bibfnamefont {Andrea}\ \bibnamefont
  {Maselli}}, \ and\ \bibinfo {author} {\bibfnamefont {Vitor}\ \bibnamefont
  {Cardoso}},\ }\bibfield  {title} {\enquote {\bibinfo {title} {{Black holes
  surrounded by generic dark matter profiles: Appearance and gravitational-wave
  emission}},}\ }\href {\doibase 10.1103/PhysRevD.107.104033} {\bibfield
  {journal} {\bibinfo  {journal} {Physical Review D}\ }\textbf {\bibinfo
  {volume} {107}},\ \bibinfo {pages} {104033} (\bibinfo {year} {2023})},\
  \Eprint {http://arxiv.org/abs/2303.08183} {arXiv:2303.08183 [gr-qc]}
  \BibitemShut {NoStop}%
\bibitem [{\citenamefont {Barausse}\ \emph {et~al.}(2014)\citenamefont
  {Barausse}, \citenamefont {Cardoso},\ and\ \citenamefont
  {Pani}}]{BarausseCardosoPani2014}%
  \BibitemOpen
  \bibfield  {author} {\bibinfo {author} {\bibfnamefont {Enrico}\ \bibnamefont
  {Barausse}}, \bibinfo {author} {\bibfnamefont {Vitor}\ \bibnamefont
  {Cardoso}}, \ and\ \bibinfo {author} {\bibfnamefont {Paolo}\ \bibnamefont
  {Pani}},\ }\bibfield  {title} {\enquote {\bibinfo {title} {{Can environmental
  effects spoil precision gravitational-wave astrophysics?}}}\ }\href {\doibase
  10.1103/PhysRevD.89.104059} {\bibfield  {journal} {\bibinfo  {journal}
  {Physical Review D}\ }\textbf {\bibinfo {volume} {89}},\ \bibinfo {pages}
  {104059} (\bibinfo {year} {2014})},\ \Eprint {http://arxiv.org/abs/1404.7149}
  {arXiv:1404.7149 [gr-qc]} \BibitemShut {NoStop}%
\bibitem [{\citenamefont {Eda}\ \emph {et~al.}(2013)\citenamefont {Eda},
  \citenamefont {Itoh}, \citenamefont {Kuroyanagi},\ and\ \citenamefont
  {Silk}}]{Eda2013}%
  \BibitemOpen
  \bibfield  {author} {\bibinfo {author} {\bibfnamefont {Kazunari}\
  \bibnamefont {Eda}}, \bibinfo {author} {\bibfnamefont {Yousuke}\ \bibnamefont
  {Itoh}}, \bibinfo {author} {\bibfnamefont {Sachiko}\ \bibnamefont
  {Kuroyanagi}}, \ and\ \bibinfo {author} {\bibfnamefont {Joseph}\ \bibnamefont
  {Silk}},\ }\bibfield  {title} {\enquote {\bibinfo {title} {{New probe of
  dark-matter properties: Gravitational waves from an intermediate-mass black
  hole embedded in a dark-matter minispike}},}\ }\href {\doibase
  10.1103/PhysRevLett.110.221101} {\bibfield  {journal} {\bibinfo  {journal}
  {Physical Review Letters}\ }\textbf {\bibinfo {volume} {110}},\ \bibinfo
  {pages} {221101} (\bibinfo {year} {2013})},\ \Eprint
  {http://arxiv.org/abs/1301.5971} {arXiv:1301.5971 [gr-qc]} \BibitemShut
  {NoStop}%
\bibitem [{\citenamefont {Kavanagh}\ \emph {et~al.}(2020)\citenamefont
  {Kavanagh}, \citenamefont {Nichols}, \citenamefont {Bertone},\ and\
  \citenamefont {Gaggero}}]{Kavanagh2020}%
  \BibitemOpen
  \bibfield  {author} {\bibinfo {author} {\bibfnamefont {Bradley~J.}\
  \bibnamefont {Kavanagh}}, \bibinfo {author} {\bibfnamefont {David~A.}\
  \bibnamefont {Nichols}}, \bibinfo {author} {\bibfnamefont {Gianfranco}\
  \bibnamefont {Bertone}}, \ and\ \bibinfo {author} {\bibfnamefont {Daniele}\
  \bibnamefont {Gaggero}},\ }\bibfield  {title} {\enquote {\bibinfo {title}
  {{Detecting dark matter around black holes with gravitational waves: Effects
  of dark-matter dynamics on the gravitational waveform}},}\ }\href {\doibase
  10.1103/PhysRevD.102.083006} {\bibfield  {journal} {\bibinfo  {journal}
  {Physical Review D}\ }\textbf {\bibinfo {volume} {102}},\ \bibinfo {pages}
  {083006} (\bibinfo {year} {2020})},\ \Eprint
  {http://arxiv.org/abs/2002.12811} {arXiv:2002.12811 [gr-qc]} \BibitemShut
  {NoStop}%
\bibitem [{\citenamefont {Cardoso}\ \emph
  {et~al.}(2022{\natexlab{b}})\citenamefont {Cardoso}, \citenamefont
  {Destounis}, \citenamefont {Duque}, \citenamefont {Macedo},\ and\
  \citenamefont {Maselli}}]{CardosoEMRI2022}%
  \BibitemOpen
  \bibfield  {author} {\bibinfo {author} {\bibfnamefont {Vitor}\ \bibnamefont
  {Cardoso}}, \bibinfo {author} {\bibfnamefont {Kyriakos}\ \bibnamefont
  {Destounis}}, \bibinfo {author} {\bibfnamefont {Francisco}\ \bibnamefont
  {Duque}}, \bibinfo {author} {\bibfnamefont {Rodrigo~Panosso}\ \bibnamefont
  {Macedo}}, \ and\ \bibinfo {author} {\bibfnamefont {Andrea}\ \bibnamefont
  {Maselli}},\ }\bibfield  {title} {\enquote {\bibinfo {title} {{Gravitational
  Waves from Extreme-Mass-Ratio Systems in Astrophysical Environments}},}\
  }\href {\doibase 10.1103/PhysRevLett.129.241103} {\bibfield  {journal}
  {\bibinfo  {journal} {Physical Review Letters}\ }\textbf {\bibinfo {volume}
  {129}},\ \bibinfo {pages} {241103} (\bibinfo {year} {2022}{\natexlab{b}})},\
  \Eprint {http://arxiv.org/abs/2210.01133} {arXiv:2210.01133 [gr-qc]}
  \BibitemShut {NoStop}%
\bibitem [{\citenamefont {Zhao}\ \emph {et~al.}(2025)\citenamefont {Zhao},
  \citenamefont {Dai},\ and\ \citenamefont {Gong}}]{ZhaoDaiGong2025}%
  \BibitemOpen
  \bibfield  {author} {\bibinfo {author} {\bibfnamefont {Yang}\ \bibnamefont
  {Zhao}}, \bibinfo {author} {\bibfnamefont {Ning}\ \bibnamefont {Dai}}, \ and\
  \bibinfo {author} {\bibfnamefont {Yungui}\ \bibnamefont {Gong}},\ }\bibfield
  {title} {\enquote {\bibinfo {title} {{Distinguishing dark matter haloes with
  extreme mass ratio inspirals}},}\ }\href {\doibase 10.1093/mnras/staf1471}
  {\bibfield  {journal} {\bibinfo  {journal} {Monthly Notices of the Royal
  Astronomical Society}\ }\textbf {\bibinfo {volume} {543}},\ \bibinfo {pages}
  {2326--2337} (\bibinfo {year} {2025})},\ \Eprint
  {http://arxiv.org/abs/2410.06882} {arXiv:2410.06882 [gr-qc]} \BibitemShut
  {NoStop}%
\bibitem [{\citenamefont {{LIGO Scientific Collaboration}}\ and\ \citenamefont
  {{Virgo Collaboration}}(2016)}]{LIGO2016}%
  \BibitemOpen
  \bibfield  {author} {\bibinfo {author} {\bibnamefont {{LIGO Scientific
  Collaboration}}}\ and\ \bibinfo {author} {\bibnamefont {{Virgo
  Collaboration}}},\ }\bibfield  {title} {\enquote {\bibinfo {title}
  {{Observation of Gravitational Waves from a Binary Black Hole Merger}},}\
  }\href {\doibase 10.1103/PhysRevLett.116.061102} {\bibfield  {journal}
  {\bibinfo  {journal} {Physical Review Letters}\ }\textbf {\bibinfo {volume}
  {116}},\ \bibinfo {pages} {061102} (\bibinfo {year} {2016})},\ \Eprint
  {http://arxiv.org/abs/1602.03837} {arXiv:1602.03837 [gr-qc]} \BibitemShut
  {NoStop}%
\bibitem [{\citenamefont {{LIGO Scientific Collaboration}}\ \emph
  {et~al.}(2026)\citenamefont {{LIGO Scientific Collaboration}}, \citenamefont
  {{Virgo Collaboration}},\ and\ \citenamefont {{KAGRA
  Collaboration}}}]{LVK2026GWTC5}%
  \BibitemOpen
  \bibfield  {author} {\bibinfo {author} {\bibnamefont {{LIGO Scientific
  Collaboration}}}, \bibinfo {author} {\bibnamefont {{Virgo Collaboration}}}, \
  and\ \bibinfo {author} {\bibnamefont {{KAGRA Collaboration}}},\ }\href
  {\doibase 10.48550/arXiv.2607.19293} {\enquote {\bibinfo {title} {{GWTC-5.0:
  Tests of General Relativity}},}\ } (\bibinfo {year} {2026}),\ \Eprint
  {http://arxiv.org/abs/2607.19293} {arXiv:2607.19293 [gr-qc]} \BibitemShut
  {NoStop}%
\bibitem [{\citenamefont {{Castillo Alarc{\'o}n}}\ \emph
  {et~al.}(2026)\citenamefont {{Castillo Alarc{\'o}n}}, \citenamefont {Bixano},
  \citenamefont {Sarmiento-Alvarado}, \citenamefont {Salas-P{\'e}rez},\ and\
  \citenamefont {Matos}}]{CastilloAlarcon2026}%
  \BibitemOpen
  \bibfield  {author} {\bibinfo {author} {\bibfnamefont {M.}~\bibnamefont
  {{Castillo Alarc{\'o}n}}}, \bibinfo {author} {\bibfnamefont {Leonel}\
  \bibnamefont {Bixano}}, \bibinfo {author} {\bibfnamefont {I.~A.}\
  \bibnamefont {Sarmiento-Alvarado}}, \bibinfo {author} {\bibfnamefont
  {Claudio}\ \bibnamefont {Salas-P{\'e}rez}}, \ and\ \bibinfo {author}
  {\bibfnamefont {Tonatiuh}\ \bibnamefont {Matos}},\ }\bibfield  {title}
  {\enquote {\bibinfo {title} {{Determination of the metric of a Schwarzschild
  black hole surrounded by a halo of dark matter}},}\ }\href {\doibase
  10.1140/epjc/s10052-026-16375-8} {\bibfield  {journal} {\bibinfo  {journal}
  {European Physical Journal C}\ }\textbf {\bibinfo {volume} {86}},\ \bibinfo
  {pages} {1100} (\bibinfo {year} {2026})}\BibitemShut {NoStop}%
\bibitem [{\citenamefont {Pantig}(2026)}]{Pantig2026Halo}%
  \BibitemOpen
  \bibfield  {author} {\bibinfo {author} {\bibfnamefont {Reggie~C.}\
  \bibnamefont {Pantig}},\ }\bibfield  {title} {\enquote {\bibinfo {title} {{A
  relativistic reconstruction of Schwarzschild black holes surrounded by dark
  matter halos}},}\ }\href {\doibase 10.1016/j.physletb.2026.140802} {\bibfield
   {journal} {\bibinfo  {journal} {Physics Letters B}\ }\textbf {\bibinfo
  {volume} {880}},\ \bibinfo {pages} {140802} (\bibinfo {year}
  {2026})}\BibitemShut {NoStop}%
\bibitem [{\citenamefont {Einstein}(1939)}]{Einstein1939Halo}%
  \BibitemOpen
  \bibfield  {author} {\bibinfo {author} {\bibfnamefont {Albert}\ \bibnamefont
  {Einstein}},\ }\bibfield  {title} {\enquote {\bibinfo {title} {{On a
  stationary system with spherical symmetry consisting of many gravitating
  masses}},}\ }\href {\doibase 10.2307/1968902} {\bibfield  {journal} {\bibinfo
   {journal} {Annals of Mathematics}\ }\textbf {\bibinfo {volume} {40}},\
  \bibinfo {pages} {922--936} (\bibinfo {year} {1939})}\BibitemShut {NoStop}%
\bibitem [{\citenamefont {B{\"o}hmer}\ and\ \citenamefont
  {Harko}(2007)}]{BohmerHarko2007}%
  \BibitemOpen
  \bibfield  {author} {\bibinfo {author} {\bibfnamefont {Christian~G.}\
  \bibnamefont {B{\"o}hmer}}\ and\ \bibinfo {author} {\bibfnamefont {Tiberiu}\
  \bibnamefont {Harko}},\ }\bibfield  {title} {\enquote {\bibinfo {title} {{On
  Einstein clusters as galactic dark matter haloes}},}\ }\href {\doibase
  10.1111/j.1365-2966.2007.11977.x} {\bibfield  {journal} {\bibinfo  {journal}
  {Monthly Notices of the Royal Astronomical Society}\ }\textbf {\bibinfo
  {volume} {379}},\ \bibinfo {pages} {393--398} (\bibinfo {year}
  {2007})}\BibitemShut {NoStop}%
\bibitem [{\citenamefont {Xiong}\ and\ \citenamefont {Li}(2026)}]{XiongLi2026}%
  \BibitemOpen
  \bibfield  {author} {\bibinfo {author} {\bibfnamefont {Wei}\ \bibnamefont
  {Xiong}}\ and\ \bibinfo {author} {\bibfnamefont {Peng-Cheng}\ \bibnamefont
  {Li}},\ }\bibfield  {title} {\enquote {\bibinfo {title} {{Black hole
  spacetimes with dark matter spikes: Energy-momentum tensor and backreaction
  effects}},}\ }\href {\doibase 10.1103/dn3c-h4t7} {\bibfield  {journal}
  {\bibinfo  {journal} {Physical Review D}\ }\textbf {\bibinfo {volume}
  {113}},\ \bibinfo {pages} {124045} (\bibinfo {year} {2026})}\BibitemShut
  {NoStop}%
\bibitem [{\citenamefont {Konoplya}\ and\ \citenamefont
  {Zhidenko}(2026)}]{KonoplyaZhidenkoRegular2026}%
  \BibitemOpen
  \bibfield  {author} {\bibinfo {author} {\bibfnamefont {R.~A.}\ \bibnamefont
  {Konoplya}}\ and\ \bibinfo {author} {\bibfnamefont {A.}~\bibnamefont
  {Zhidenko}},\ }\bibfield  {title} {\enquote {\bibinfo {title} {{Dark matter
  halo as a source of regular black-hole geometries}},}\ }\href {\doibase
  10.1103/7ptp-9j1t} {\bibfield  {journal} {\bibinfo  {journal} {Physical
  Review D}\ }\textbf {\bibinfo {volume} {113}},\ \bibinfo {pages} {043011}
  (\bibinfo {year} {2026})}\BibitemShut {NoStop}%
\bibitem [{\citenamefont {Bolokhov}(2026)}]{Bolokhov2026}%
  \BibitemOpen
  \bibfield  {author} {\bibinfo {author} {\bibfnamefont {S.~V.}\ \bibnamefont
  {Bolokhov}},\ }\bibfield  {title} {\enquote {\bibinfo {title} {{Revisiting
  black holes in dark-matter halos: on consistent solutions to the Einstein
  equations}},}\ }\href {\doibase 10.1140/epjc/s10052-026-15831-9} {\bibfield
  {journal} {\bibinfo  {journal} {European Physical Journal C}\ }\textbf
  {\bibinfo {volume} {86}},\ \bibinfo {pages} {576} (\bibinfo {year} {2026})},\
  \Eprint {http://arxiv.org/abs/2512.06930} {arXiv:2512.06930} \BibitemShut
  {NoStop}%
\bibitem [{\citenamefont {Jha}(2025)}]{Jha2025}%
  \BibitemOpen
  \bibfield  {author} {\bibinfo {author} {\bibfnamefont {Sohan~Kumar}\
  \bibnamefont {Jha}},\ }\bibfield  {title} {\enquote {\bibinfo {title}
  {{Thermodynamics, weak gravitational lensing, and parameter estimation of a
  Schwarzschild black hole immersed in Hernquist dark matter halo}},}\ }\href
  {\doibase 10.1088/1475-7516/2025/06/033} {\bibfield  {journal} {\bibinfo
  {journal} {Journal of Cosmology and Astroparticle Physics}\ }\textbf
  {\bibinfo {volume} {2025}},\ \bibinfo {pages} {033} (\bibinfo {year}
  {2025})},\ \Eprint {http://arxiv.org/abs/2503.19938} {arXiv:2503.19938
  [gr-qc]} \BibitemShut {NoStop}%
\bibitem [{\citenamefont {Heidari}\ \emph {et~al.}(2026)\citenamefont
  {Heidari}, \citenamefont {Ara\'{u}jo~Filho},\ and\ \citenamefont
  {Barros}}]{Heidari2026}%
  \BibitemOpen
  \bibfield  {author} {\bibinfo {author} {\bibfnamefont {N.}~\bibnamefont
  {Heidari}}, \bibinfo {author} {\bibfnamefont {A.~A.}\ \bibnamefont
  {Ara\'{u}jo~Filho}}, \ and\ \bibinfo {author} {\bibfnamefont {P.~H.~M.}\
  \bibnamefont {Barros}},\ }\bibfield  {title} {\enquote {\bibinfo {title}
  {{Particle production, absorption, scattering, and geodesics in a
  Schwarzschild-Hernquist black hole}},}\ }\href {\doibase
  10.1140/epjc/s10052-026-15664-6} {\bibfield  {journal} {\bibinfo  {journal}
  {European Physical Journal C}\ }\textbf {\bibinfo {volume} {86}},\ \bibinfo
  {pages} {486} (\bibinfo {year} {2026})}\BibitemShut {NoStop}%
\bibitem [{\citenamefont {Gondolo}\ and\ \citenamefont
  {Silk}(1999)}]{GondoloSilk1999}%
  \BibitemOpen
  \bibfield  {author} {\bibinfo {author} {\bibfnamefont {Paolo}\ \bibnamefont
  {Gondolo}}\ and\ \bibinfo {author} {\bibfnamefont {Joseph}\ \bibnamefont
  {Silk}},\ }\bibfield  {title} {\enquote {\bibinfo {title} {{Dark matter
  annihilation at the galactic center}},}\ }\href {\doibase
  10.1103/PhysRevLett.83.1719} {\bibfield  {journal} {\bibinfo  {journal}
  {Physical Review Letters}\ }\textbf {\bibinfo {volume} {83}},\ \bibinfo
  {pages} {1719--1722} (\bibinfo {year} {1999})},\ \Eprint
  {http://arxiv.org/abs/astro-ph/9906391} {arXiv:astro-ph/9906391} \BibitemShut
  {NoStop}%
\bibitem [{\citenamefont {Sadeghian}\ \emph {et~al.}(2013)\citenamefont
  {Sadeghian}, \citenamefont {Ferrer},\ and\ \citenamefont
  {Will}}]{Sadeghian2013}%
  \BibitemOpen
  \bibfield  {author} {\bibinfo {author} {\bibfnamefont {Laleh}\ \bibnamefont
  {Sadeghian}}, \bibinfo {author} {\bibfnamefont {Francesc}\ \bibnamefont
  {Ferrer}}, \ and\ \bibinfo {author} {\bibfnamefont {Clifford~M.}\
  \bibnamefont {Will}},\ }\bibfield  {title} {\enquote {\bibinfo {title}
  {{Dark-matter distributions around massive black holes: A general
  relativistic analysis}},}\ }\href {\doibase 10.1103/PhysRevD.88.063522}
  {\bibfield  {journal} {\bibinfo  {journal} {Physical Review D}\ }\textbf
  {\bibinfo {volume} {88}},\ \bibinfo {pages} {063522} (\bibinfo {year}
  {2013})},\ \Eprint {http://arxiv.org/abs/1305.2619} {arXiv:1305.2619}
  \BibitemShut {NoStop}%
\bibitem [{\citenamefont {Yu}\ and\ \citenamefont {Wang}(2025)}]{YuWang2025}%
  \BibitemOpen
  \bibfield  {author} {\bibinfo {author} {\bibfnamefont {Ming-Hong}\
  \bibnamefont {Yu}}\ and\ \bibinfo {author} {\bibfnamefont {Towe}\
  \bibnamefont {Wang}},\ }\bibfield  {title} {\enquote {\bibinfo {title} {{Dark
  matter distributions around Schwarzschild-like black holes in bumblebee and
  Kalb-Ramond models}},}\ }\href {\doibase 10.1140/epjc/s10052-025-14548-5}
  {\bibfield  {journal} {\bibinfo  {journal} {European Physical Journal C}\
  }\textbf {\bibinfo {volume} {85}},\ \bibinfo {pages} {823} (\bibinfo {year}
  {2025})},\ \Eprint {http://arxiv.org/abs/2503.09104} {arXiv:2503.09104}
  \BibitemShut {NoStop}%
\bibitem [{\citenamefont {Fonseca}\ \emph {et~al.}(2026)\citenamefont
  {Fonseca}, \citenamefont {Macedo}, \citenamefont {Corr{\^e}a},\ and\
  \citenamefont {Rubiera-Garcia}}]{Fonseca2026}%
  \BibitemOpen
  \bibfield  {author} {\bibinfo {author} {\bibfnamefont {Dylan~S.}\
  \bibnamefont {Fonseca}}, \bibinfo {author} {\bibfnamefont {Caio F.~B.}\
  \bibnamefont {Macedo}}, \bibinfo {author} {\bibfnamefont {Mateus~Malato}\
  \bibnamefont {Corr{\^e}a}}, \ and\ \bibinfo {author} {\bibfnamefont {Diego}\
  \bibnamefont {Rubiera-Garcia}},\ }\bibfield  {title} {\enquote {\bibinfo
  {title} {{Matter environments around black holes: Geodesics, light rings, and
  ultracompact configurations}},}\ }\href {\doibase 10.1103/x95d-ry14}
  {\bibfield  {journal} {\bibinfo  {journal} {Physical Review D}\ }\textbf
  {\bibinfo {volume} {113}},\ \bibinfo {pages} {124039} (\bibinfo {year}
  {2026})},\ \Eprint {http://arxiv.org/abs/2512.22267} {arXiv:2512.22267
  [gr-qc]} \BibitemShut {NoStop}%
\bibitem [{\citenamefont {Shen}\ \emph {et~al.}(2025)\citenamefont {Shen},
  \citenamefont {Wang},\ and\ \citenamefont {Yin}}]{ShenWangYin2025}%
  \BibitemOpen
  \bibfield  {author} {\bibinfo {author} {\bibfnamefont {Zibo}\ \bibnamefont
  {Shen}}, \bibinfo {author} {\bibfnamefont {Anzhong}\ \bibnamefont {Wang}}, \
  and\ \bibinfo {author} {\bibfnamefont {Shaoyu}\ \bibnamefont {Yin}},\
  }\bibfield  {title} {\enquote {\bibinfo {title} {{Inner radius and energy
  conditions of dark matter halos surrounding Schwarzschild black holes}},}\
  }\href {\doibase 10.1016/j.physletb.2025.139300} {\bibfield  {journal}
  {\bibinfo  {journal} {Physics Letters B}\ }\textbf {\bibinfo {volume}
  {862}},\ \bibinfo {pages} {139300} (\bibinfo {year} {2025})}\BibitemShut
  {NoStop}%
\bibitem [{\citenamefont {Hassanabadi}\ and\ \citenamefont
  {Zare}(2026)}]{HassanabadiZare2026}%
  \BibitemOpen
  \bibfield  {author} {\bibinfo {author} {\bibfnamefont {Hassan}\ \bibnamefont
  {Hassanabadi}}\ and\ \bibinfo {author} {\bibfnamefont {Soroush}\ \bibnamefont
  {Zare}},\ }\href@noop {} {\enquote {\bibinfo {title} {{Black holes in
  depleted Dehnen dark matter halos with physical inner edges and strong-field
  observables}},}\ } (\bibinfo {year} {2026}),\ \Eprint
  {http://arxiv.org/abs/2609.23750} {arXiv:2609.23750} \BibitemShut {NoStop}%
\bibitem [{\citenamefont {Bluhm}\ and\ \citenamefont
  {Kosteleck\'{y}}(2005)}]{BluhmKostelecky2005}%
  \BibitemOpen
  \bibfield  {author} {\bibinfo {author} {\bibfnamefont {Robert}\ \bibnamefont
  {Bluhm}}\ and\ \bibinfo {author} {\bibfnamefont {V.~Alan}\ \bibnamefont
  {Kosteleck\'{y}}},\ }\bibfield  {title} {\enquote {\bibinfo {title}
  {{Spontaneous Lorentz violation, Nambu-Goldstone modes, and gravity}},}\
  }\href {\doibase 10.1103/PhysRevD.71.065008} {\bibfield  {journal} {\bibinfo
  {journal} {Physical Review D}\ }\textbf {\bibinfo {volume} {71}},\ \bibinfo
  {pages} {065008} (\bibinfo {year} {2005})},\ \Eprint
  {http://arxiv.org/abs/hep-th/0412320} {arXiv:hep-th/0412320} \BibitemShut
  {NoStop}%
\bibitem [{\citenamefont {Bluhm}\ \emph {et~al.}(2008)\citenamefont {Bluhm},
  \citenamefont {Fung},\ and\ \citenamefont
  {Kosteleck\'{y}}}]{BluhmFungKostelecky2008}%
  \BibitemOpen
  \bibfield  {author} {\bibinfo {author} {\bibfnamefont {Robert}\ \bibnamefont
  {Bluhm}}, \bibinfo {author} {\bibfnamefont {Shu-Hong}\ \bibnamefont {Fung}},
  \ and\ \bibinfo {author} {\bibfnamefont {V.~Alan}\ \bibnamefont
  {Kosteleck\'{y}}},\ }\bibfield  {title} {\enquote {\bibinfo {title}
  {{Spontaneous Lorentz and diffeomorphism violation, massive modes, and
  gravity}},}\ }\href {\doibase 10.1103/PhysRevD.77.065020} {\bibfield
  {journal} {\bibinfo  {journal} {Physical Review D}\ }\textbf {\bibinfo
  {volume} {77}},\ \bibinfo {pages} {065020} (\bibinfo {year} {2008})},\
  \Eprint {http://arxiv.org/abs/0712.4119} {arXiv:0712.4119} \BibitemShut
  {NoStop}%
\bibitem [{\citenamefont {Kosteleck\'{y}}\ and\ \citenamefont
  {Samuel}(1989)}]{KosteleckySamuel1989}%
  \BibitemOpen
  \bibfield  {author} {\bibinfo {author} {\bibfnamefont {V.~Alan}\ \bibnamefont
  {Kosteleck\'{y}}}\ and\ \bibinfo {author} {\bibfnamefont {Stuart}\
  \bibnamefont {Samuel}},\ }\bibfield  {title} {\enquote {\bibinfo {title}
  {{Spontaneous breaking of Lorentz symmetry in string theory}},}\ }\href
  {\doibase 10.1103/PhysRevD.39.683} {\bibfield  {journal} {\bibinfo  {journal}
  {Physical Review D}\ }\textbf {\bibinfo {volume} {39}},\ \bibinfo {pages}
  {683--685} (\bibinfo {year} {1989})}\BibitemShut {NoStop}%
\bibitem [{\citenamefont {Kosteleck\'{y}}(2004)}]{Kostelecky2004}%
  \BibitemOpen
  \bibfield  {author} {\bibinfo {author} {\bibfnamefont {V.~Alan}\ \bibnamefont
  {Kosteleck\'{y}}},\ }\bibfield  {title} {\enquote {\bibinfo {title}
  {{Gravity, Lorentz violation, and the standard model}},}\ }\href {\doibase
  10.1103/PhysRevD.69.105009} {\bibfield  {journal} {\bibinfo  {journal}
  {Physical Review D}\ }\textbf {\bibinfo {volume} {69}},\ \bibinfo {pages}
  {105009} (\bibinfo {year} {2004})},\ \Eprint
  {http://arxiv.org/abs/hep-th/0312310} {arXiv:hep-th/0312310} \BibitemShut
  {NoStop}%
\bibitem [{\citenamefont {Bailey}\ and\ \citenamefont
  {Kosteleck\'{y}}(2006)}]{BaileyKostelecky2006}%
  \BibitemOpen
  \bibfield  {author} {\bibinfo {author} {\bibfnamefont {Quentin~G.}\
  \bibnamefont {Bailey}}\ and\ \bibinfo {author} {\bibfnamefont {V.~Alan}\
  \bibnamefont {Kosteleck\'{y}}},\ }\bibfield  {title} {\enquote {\bibinfo
  {title} {{Signals for Lorentz violation in post-Newtonian gravity}},}\ }\href
  {\doibase 10.1103/PhysRevD.74.045001} {\bibfield  {journal} {\bibinfo
  {journal} {Physical Review D}\ }\textbf {\bibinfo {volume} {74}},\ \bibinfo
  {pages} {045001} (\bibinfo {year} {2006})},\ \Eprint
  {http://arxiv.org/abs/gr-qc/0603030} {arXiv:gr-qc/0603030} \BibitemShut
  {NoStop}%
\bibitem [{\citenamefont {Maluf}\ \emph {et~al.}(2014)\citenamefont {Maluf},
  \citenamefont {Almeida}, \citenamefont {Casana},\ and\ \citenamefont
  {Ferreira}}]{MalufGraviton2014}%
  \BibitemOpen
  \bibfield  {author} {\bibinfo {author} {\bibfnamefont {R.~V.}\ \bibnamefont
  {Maluf}}, \bibinfo {author} {\bibfnamefont {C.~A.~S.}\ \bibnamefont
  {Almeida}}, \bibinfo {author} {\bibfnamefont {R.}~\bibnamefont {Casana}}, \
  and\ \bibinfo {author} {\bibfnamefont {M.~M.}\ \bibnamefont {Ferreira},
  \bibfnamefont {Jr.}},\ }\bibfield  {title} {\enquote {\bibinfo {title}
  {{Einstein-Hilbert graviton modes modified by the Lorentz-violating bumblebee
  field}},}\ }\href {\doibase 10.1103/PhysRevD.90.025007} {\bibfield  {journal}
  {\bibinfo  {journal} {Physical Review D}\ }\textbf {\bibinfo {volume} {90}},\
  \bibinfo {pages} {025007} (\bibinfo {year} {2014})},\ \Eprint
  {http://arxiv.org/abs/1402.3554} {arXiv:1402.3554 [hep-th]} \BibitemShut
  {NoStop}%
\bibitem [{\citenamefont {Amarilo}\ \emph {et~al.}(2024)\citenamefont
  {Amarilo}, \citenamefont {Ferreira~Filho}, \citenamefont {Ara\'{u}jo~Filho},\
  and\ \citenamefont {Reis}}]{AmariloAraujoWaves2024}%
  \BibitemOpen
  \bibfield  {author} {\bibinfo {author} {\bibfnamefont {K.~M.}\ \bibnamefont
  {Amarilo}}, \bibinfo {author} {\bibfnamefont {M.~B.}\ \bibnamefont
  {Ferreira~Filho}}, \bibinfo {author} {\bibfnamefont {A.~A.}\ \bibnamefont
  {Ara\'{u}jo~Filho}}, \ and\ \bibinfo {author} {\bibfnamefont {J.~A. A.~S.}\
  \bibnamefont {Reis}},\ }\bibfield  {title} {\enquote {\bibinfo {title}
  {{Gravitational waves effects in a Lorentz-violating scenario}},}\ }\href
  {\doibase 10.1016/j.physletb.2024.138785} {\bibfield  {journal} {\bibinfo
  {journal} {Physics Letters B}\ }\textbf {\bibinfo {volume} {855}},\ \bibinfo
  {pages} {138785} (\bibinfo {year} {2024})},\ \Eprint
  {http://arxiv.org/abs/2307.10937} {arXiv:2307.10937 [gr-qc]} \BibitemShut
  {NoStop}%
\bibitem [{\citenamefont {Kosteleck\'{y}}\ and\ \citenamefont
  {Russell}(2011)}]{KosteleckyRussell2011}%
  \BibitemOpen
  \bibfield  {author} {\bibinfo {author} {\bibfnamefont {V.~Alan}\ \bibnamefont
  {Kosteleck\'{y}}}\ and\ \bibinfo {author} {\bibfnamefont {Neil}\ \bibnamefont
  {Russell}},\ }\bibfield  {title} {\enquote {\bibinfo {title} {{Data Tables
  for Lorentz and CPT Violation}},}\ }\href {\doibase 10.1103/RevModPhys.83.11}
  {\bibfield  {journal} {\bibinfo  {journal} {Reviews of Modern Physics}\
  }\textbf {\bibinfo {volume} {83}},\ \bibinfo {pages} {11} (\bibinfo {year}
  {2011})},\ \bibinfo {note} {2026 edition, arXiv version 19},\ \Eprint
  {http://arxiv.org/abs/0801.0287} {arXiv:0801.0287 [hep-ph]} \BibitemShut
  {NoStop}%
\bibitem [{\citenamefont {{LIGO Scientific Collaboration}}\ \emph
  {et~al.}(2017)\citenamefont {{LIGO Scientific Collaboration}}, \citenamefont
  {{Virgo Collaboration}}, \citenamefont {{Fermi Gamma-Ray Burst Monitor}},\
  and\ \citenamefont {{INTEGRAL}}}]{GW170817Speed2017}%
  \BibitemOpen
  \bibfield  {author} {\bibinfo {author} {\bibnamefont {{LIGO Scientific
  Collaboration}}}, \bibinfo {author} {\bibnamefont {{Virgo Collaboration}}},
  \bibinfo {author} {\bibnamefont {{Fermi Gamma-Ray Burst Monitor}}}, \ and\
  \bibinfo {author} {\bibnamefont {{INTEGRAL}}},\ }\bibfield  {title} {\enquote
  {\bibinfo {title} {{Gravitational Waves and Gamma-rays from a Binary Neutron
  Star Merger: GW170817 and GRB 170817A}},}\ }\href {\doibase
  10.3847/2041-8213/aa920c} {\bibfield  {journal} {\bibinfo  {journal}
  {Astrophysical Journal Letters}\ }\textbf {\bibinfo {volume} {848}},\
  \bibinfo {pages} {L13} (\bibinfo {year} {2017})},\ \Eprint
  {http://arxiv.org/abs/1710.05834} {arXiv:1710.05834 [astro-ph.HE]}
  \BibitemShut {NoStop}%
\bibitem [{\citenamefont {Casana}\ \emph {et~al.}(2018)\citenamefont {Casana},
  \citenamefont {Cavalcante}, \citenamefont {Poulis},\ and\ \citenamefont
  {Santos}}]{Casana2018}%
  \BibitemOpen
  \bibfield  {author} {\bibinfo {author} {\bibfnamefont {R.}~\bibnamefont
  {Casana}}, \bibinfo {author} {\bibfnamefont {A.}~\bibnamefont {Cavalcante}},
  \bibinfo {author} {\bibfnamefont {F.~P.}\ \bibnamefont {Poulis}}, \ and\
  \bibinfo {author} {\bibfnamefont {E.~B.}\ \bibnamefont {Santos}},\ }\bibfield
   {title} {\enquote {\bibinfo {title} {{Exact Schwarzschild-like solution in a
  bumblebee gravity model}},}\ }\href {\doibase 10.1103/PhysRevD.97.104001}
  {\bibfield  {journal} {\bibinfo  {journal} {Physical Review D}\ }\textbf
  {\bibinfo {volume} {97}},\ \bibinfo {pages} {104001} (\bibinfo {year}
  {2018})},\ \Eprint {http://arxiv.org/abs/1711.02273} {arXiv:1711.02273}
  \BibitemShut {NoStop}%
\bibitem [{\citenamefont {Maluf}\ and\ \citenamefont
  {Neves}(2021)}]{MalufNeves2021}%
  \BibitemOpen
  \bibfield  {author} {\bibinfo {author} {\bibfnamefont {R.~V.}\ \bibnamefont
  {Maluf}}\ and\ \bibinfo {author} {\bibfnamefont {J.~C.~S.}\ \bibnamefont
  {Neves}},\ }\bibfield  {title} {\enquote {\bibinfo {title} {{Black holes with
  a cosmological constant in bumblebee gravity}},}\ }\href {\doibase
  10.1103/PhysRevD.103.044002} {\bibfield  {journal} {\bibinfo  {journal}
  {Physical Review D}\ }\textbf {\bibinfo {volume} {103}},\ \bibinfo {pages}
  {044002} (\bibinfo {year} {2021})},\ \Eprint
  {http://arxiv.org/abs/2011.12841} {arXiv:2011.12841} \BibitemShut {NoStop}%
\bibitem [{\citenamefont {Ara{\'u}jo~Filho}\ \emph {et~al.}(2026)\citenamefont
  {Ara{\'u}jo~Filho}, \citenamefont {Heidari}, \citenamefont {Lobo},
  \citenamefont {Shi},\ and\ \citenamefont {Lobo}}]{AraujoFilho:2025rvn}%
  \BibitemOpen
  \bibfield  {author} {\bibinfo {author} {\bibfnamefont {A.~A.}\ \bibnamefont
  {Ara{\'u}jo~Filho}}, \bibinfo {author} {\bibfnamefont {N.}~\bibnamefont
  {Heidari}}, \bibinfo {author} {\bibfnamefont {Iarley~P.}\ \bibnamefont
  {Lobo}}, \bibinfo {author} {\bibfnamefont {Yuxuan}\ \bibnamefont {Shi}}, \
  and\ \bibinfo {author} {\bibfnamefont {Francisco S.~N.}\ \bibnamefont
  {Lobo}},\ }\bibfield  {title} {\enquote {\bibinfo {title} {{The flight of the
  bumblebee in a non-commutative geometry: A new black hole solution}},}\
  }\href {\doibase 10.1016/j.aop.2026.170487} {\bibfield  {journal} {\bibinfo
  {journal} {Annals of Physics}\ }\textbf {\bibinfo {volume} {490}},\ \bibinfo
  {pages} {170487} (\bibinfo {year} {2026})},\ \Eprint
  {http://arxiv.org/abs/2509.17867} {arXiv:2509.17867 [gr-qc]} \BibitemShut
  {NoStop}%
\bibitem [{\citenamefont {Li}\ and\ \citenamefont {Zhu}(2026)}]{LiZhu2026}%
  \BibitemOpen
  \bibfield  {author} {\bibinfo {author} {\bibfnamefont {Hao}\ \bibnamefont
  {Li}}\ and\ \bibinfo {author} {\bibfnamefont {Jie}\ \bibnamefont {Zhu}},\
  }\bibfield  {title} {\enquote {\bibinfo {title} {{Static spherical vacuum
  solution to bumblebee gravity with time-like VEVs}},}\ }\href {\doibase
  10.1140/epjc/s10052-025-15229-z} {\bibfield  {journal} {\bibinfo  {journal}
  {European Physical Journal C}\ }\textbf {\bibinfo {volume} {86}},\ \bibinfo
  {pages} {2} (\bibinfo {year} {2026})}\BibitemShut {NoStop}%
\bibitem [{\citenamefont {Liu}\ \emph {et~al.}(2026)\citenamefont {Liu},
  \citenamefont {Wu}, \citenamefont {Wei},\ and\ \citenamefont
  {Liu}}]{Liu2026}%
  \BibitemOpen
  \bibfield  {author} {\bibinfo {author} {\bibfnamefont {Jia-Zhou}\
  \bibnamefont {Liu}}, \bibinfo {author} {\bibfnamefont {Shan-Ping}\
  \bibnamefont {Wu}}, \bibinfo {author} {\bibfnamefont {Shao-Wen}\ \bibnamefont
  {Wei}}, \ and\ \bibinfo {author} {\bibfnamefont {Yu-Xiao}\ \bibnamefont
  {Liu}},\ }\bibfield  {title} {\enquote {\bibinfo {title} {{Exact black hole
  solutions in bumblebee gravity with lightlike or spacelike VEVs}},}\ }\href
  {\doibase 10.1007/s11433-026-2961-8} {\bibfield  {journal} {\bibinfo
  {journal} {Science China Physics, Mechanics and Astronomy}\ }\textbf
  {\bibinfo {volume} {69}},\ \bibinfo {pages} {270411} (\bibinfo {year}
  {2026})},\ \Eprint {http://arxiv.org/abs/2510.16731} {arXiv:2510.16731
  [gr-qc]} \BibitemShut {NoStop}%
\bibitem [{\citenamefont {Ara\'{u}jo~Filho}\ \emph {et~al.}(2026)\citenamefont
  {Ara\'{u}jo~Filho}, \citenamefont {Heidari}, \citenamefont {Lobo},\ and\
  \citenamefont {Bezerra}}]{AraujoAspects2026}%
  \BibitemOpen
  \bibfield  {author} {\bibinfo {author} {\bibfnamefont {A.~A.}\ \bibnamefont
  {Ara\'{u}jo~Filho}}, \bibinfo {author} {\bibfnamefont {N.}~\bibnamefont
  {Heidari}}, \bibinfo {author} {\bibfnamefont {Iarley~P.}\ \bibnamefont
  {Lobo}}, \ and\ \bibinfo {author} {\bibfnamefont {V.~B.}\ \bibnamefont
  {Bezerra}},\ }\bibfield  {title} {\enquote {\bibinfo {title} {{Gravitational
  aspects of a new bumblebee black hole}},}\ }\href {\doibase
  10.1016/j.aop.2026.170469} {\bibfield  {journal} {\bibinfo  {journal} {Annals
  of Physics}\ }\textbf {\bibinfo {volume} {489}},\ \bibinfo {pages} {170469}
  (\bibinfo {year} {2026})},\ \Eprint {http://arxiv.org/abs/2511.12839}
  {arXiv:2511.12839 [gr-qc]} \BibitemShut {NoStop}%
\bibitem [{\citenamefont {Zhu}\ and\ \citenamefont {Li}(2026)}]{ZhuLi2026}%
  \BibitemOpen
  \bibfield  {author} {\bibinfo {author} {\bibfnamefont {Jie}\ \bibnamefont
  {Zhu}}\ and\ \bibinfo {author} {\bibfnamefont {Hao}\ \bibnamefont {Li}},\
  }\bibfield  {title} {\enquote {\bibinfo {title} {{Full classification of
  static spherical vacuum solutions to bumblebee gravity with general VEVs}},}\
  }\href {\doibase 10.1016/j.physletb.2026.140396} {\bibfield  {journal}
  {\bibinfo  {journal} {Physics Letters B}\ }\textbf {\bibinfo {volume}
  {876}},\ \bibinfo {pages} {140396} (\bibinfo {year} {2026})},\ \Eprint
  {http://arxiv.org/abs/2511.03231} {arXiv:2511.03231 [gr-qc]} \BibitemShut
  {NoStop}%
\bibitem [{\citenamefont {Ara\'{u}jo~Filho}\ \emph {et~al.}(2023)\citenamefont
  {Ara\'{u}jo~Filho}, \citenamefont {Nascimento}, \citenamefont {Petrov},\ and\
  \citenamefont {Porf\'{i}rio}}]{AraujoMetricAffine2023}%
  \BibitemOpen
  \bibfield  {author} {\bibinfo {author} {\bibfnamefont {A.~A.}\ \bibnamefont
  {Ara\'{u}jo~Filho}}, \bibinfo {author} {\bibfnamefont {J.~R.}\ \bibnamefont
  {Nascimento}}, \bibinfo {author} {\bibfnamefont {A.~Yu.}\ \bibnamefont
  {Petrov}}, \ and\ \bibinfo {author} {\bibfnamefont {P.~J.}\ \bibnamefont
  {Porf\'{i}rio}},\ }\bibfield  {title} {\enquote {\bibinfo {title} {{Vacuum
  solution within a metric-affine bumblebee gravity}},}\ }\href {\doibase
  10.1103/PhysRevD.108.085010} {\bibfield  {journal} {\bibinfo  {journal}
  {Physical Review D}\ }\textbf {\bibinfo {volume} {108}},\ \bibinfo {pages}
  {085010} (\bibinfo {year} {2023})}\BibitemShut {NoStop}%
\bibitem [{\citenamefont {Ara{\'u}jo~Filho}\ \emph {et~al.}(2024)\citenamefont
  {Ara{\'u}jo~Filho}, \citenamefont {Nascimento}, \citenamefont {Petrov},\ and\
  \citenamefont {Porf{\'\i}rio}}]{AraujoFilho:2024ykw}%
  \BibitemOpen
  \bibfield  {author} {\bibinfo {author} {\bibfnamefont {A.~A.}\ \bibnamefont
  {Ara{\'u}jo~Filho}}, \bibinfo {author} {\bibfnamefont {J.~R.}\ \bibnamefont
  {Nascimento}}, \bibinfo {author} {\bibfnamefont {A.~Yu.}\ \bibnamefont
  {Petrov}}, \ and\ \bibinfo {author} {\bibfnamefont {P.~J.}\ \bibnamefont
  {Porf{\'\i}rio}},\ }\bibfield  {title} {\enquote {\bibinfo {title} {{An exact
  stationary axisymmetric vacuum solution within a metric-affine bumblebee
  gravity}},}\ }\href {\doibase 10.1088/1475-7516/2024/07/004} {\bibfield
  {journal} {\bibinfo  {journal} {Journal of Cosmology and Astroparticle
  Physics}\ }\textbf {\bibinfo {volume} {2024}},\ \bibinfo {pages} {004}
  (\bibinfo {year} {2024})},\ \Eprint {http://arxiv.org/abs/2402.13014}
  {arXiv:2402.13014 [gr-qc]} \BibitemShut {NoStop}%
\bibitem [{\citenamefont {Ara\'{u}jo~Filho}\ \emph {et~al.}(2024)\citenamefont
  {Ara\'{u}jo~Filho}, \citenamefont {Hassanabadi}, \citenamefont {Heidari},
  \citenamefont {Kr\'{i}z},\ and\ \citenamefont {Zare}}]{AraujoTraces2024}%
  \BibitemOpen
  \bibfield  {author} {\bibinfo {author} {\bibfnamefont {A.~A.}\ \bibnamefont
  {Ara\'{u}jo~Filho}}, \bibinfo {author} {\bibfnamefont {H.}~\bibnamefont
  {Hassanabadi}}, \bibinfo {author} {\bibfnamefont {N.}~\bibnamefont
  {Heidari}}, \bibinfo {author} {\bibfnamefont {J.}~\bibnamefont {Kr\'{i}z}}, \
  and\ \bibinfo {author} {\bibfnamefont {S.}~\bibnamefont {Zare}},\ }\bibfield
  {title} {\enquote {\bibinfo {title} {{Gravitational traces of bumblebee
  gravity in metric-affine formalism}},}\ }\href {\doibase
  10.1088/1361-6382/ad1712} {\bibfield  {journal} {\bibinfo  {journal}
  {Classical and Quantum Gravity}\ }\textbf {\bibinfo {volume} {41}},\ \bibinfo
  {pages} {055003} (\bibinfo {year} {2024})},\ \Eprint
  {http://arxiv.org/abs/2305.18871} {arXiv:2305.18871 [gr-qc]} \BibitemShut
  {NoStop}%
\bibitem [{\citenamefont {Heidari}\ \emph {et~al.}(2024)\citenamefont
  {Heidari}, \citenamefont {Macedo}, \citenamefont {Ara\'{u}jo~Filho},\ and\
  \citenamefont {Hassanabadi}}]{HeidariScattering2024}%
  \BibitemOpen
  \bibfield  {author} {\bibinfo {author} {\bibfnamefont {N.}~\bibnamefont
  {Heidari}}, \bibinfo {author} {\bibfnamefont {Caio F.~B.}\ \bibnamefont
  {Macedo}}, \bibinfo {author} {\bibfnamefont {A.~A.}\ \bibnamefont
  {Ara\'{u}jo~Filho}}, \ and\ \bibinfo {author} {\bibfnamefont
  {H.}~\bibnamefont {Hassanabadi}},\ }\bibfield  {title} {\enquote {\bibinfo
  {title} {{Scattering effects of bumblebee gravity in metric-affine
  formalism}},}\ }\href {\doibase 10.1140/epjc/s10052-024-13580-1} {\bibfield
  {journal} {\bibinfo  {journal} {European Physical Journal C}\ }\textbf
  {\bibinfo {volume} {84}},\ \bibinfo {pages} {1221} (\bibinfo {year}
  {2024})},\ \Eprint {http://arxiv.org/abs/2407.05321} {arXiv:2407.05321
  [gr-qc]} \BibitemShut {NoStop}%
\bibitem [{\citenamefont
  {Ara\'{u}jo~Filho}(2026{\natexlab{a}})}]{AraujoWaves2026}%
  \BibitemOpen
  \bibfield  {author} {\bibinfo {author} {\bibfnamefont {A.~A.}\ \bibnamefont
  {Ara\'{u}jo~Filho}},\ }\bibfield  {title} {\enquote {\bibinfo {title}
  {{Gravitational waves in metric-affine bumblebee gravity}},}\ }\href
  {\doibase 10.1140/epjc/s10052-026-15814-w} {\bibfield  {journal} {\bibinfo
  {journal} {European Physical Journal C}\ }\textbf {\bibinfo {volume} {86}},\
  \bibinfo {pages} {578} (\bibinfo {year} {2026}{\natexlab{a}})}\BibitemShut
  {NoStop}%
\bibitem [{\citenamefont {Ara\'{u}jo~Filho}(2025)}]{AraujoEvaporation2025}%
  \BibitemOpen
  \bibfield  {author} {\bibinfo {author} {\bibfnamefont {A.~A.}\ \bibnamefont
  {Ara\'{u}jo~Filho}},\ }\bibfield  {title} {\enquote {\bibinfo {title} {{How
  does non-metricity affect particle creation and evaporation in bumblebee
  gravity?}}}\ }\href {\doibase 10.1088/1475-7516/2025/06/026} {\bibfield
  {journal} {\bibinfo  {journal} {Journal of Cosmology and Astroparticle
  Physics}\ }\textbf {\bibinfo {volume} {2025}},\ \bibinfo {pages} {026}
  (\bibinfo {year} {2025})},\ \Eprint {http://arxiv.org/abs/2501.00927}
  {arXiv:2501.00927 [gr-qc]} \BibitemShut {NoStop}%
\bibitem [{\citenamefont {Shi}\ and\ \citenamefont
  {Ara\'{u}jo~Filho}(2025)}]{ShiAraujoNeutrinos2025}%
  \BibitemOpen
  \bibfield  {author} {\bibinfo {author} {\bibfnamefont {Yuxuan}\ \bibnamefont
  {Shi}}\ and\ \bibinfo {author} {\bibfnamefont {A.~A.}\ \bibnamefont
  {Ara\'{u}jo~Filho}},\ }\bibfield  {title} {\enquote {\bibinfo {title}
  {{Effects of bumblebee gravity on neutrino motion}},}\ }\href {\doibase
  10.1088/1475-7516/2025/11/045} {\bibfield  {journal} {\bibinfo  {journal}
  {Journal of Cosmology and Astroparticle Physics}\ }\textbf {\bibinfo {volume}
  {2025}},\ \bibinfo {pages} {045} (\bibinfo {year} {2025})},\ \Eprint
  {http://arxiv.org/abs/2505.02290} {arXiv:2505.02290 [gr-qc]} \BibitemShut
  {NoStop}%
\bibitem [{\citenamefont {Capozziello}\ \emph {et~al.}(2023)\citenamefont
  {Capozziello}, \citenamefont {Zare}, \citenamefont {Mota},\ and\
  \citenamefont {Hassanabadi}}]{Capozziello2023}%
  \BibitemOpen
  \bibfield  {author} {\bibinfo {author} {\bibfnamefont {S.}~\bibnamefont
  {Capozziello}}, \bibinfo {author} {\bibfnamefont {S.}~\bibnamefont {Zare}},
  \bibinfo {author} {\bibfnamefont {D.~F.}\ \bibnamefont {Mota}}, \ and\
  \bibinfo {author} {\bibfnamefont {H.}~\bibnamefont {Hassanabadi}},\
  }\bibfield  {title} {\enquote {\bibinfo {title} {{Dark matter spike around
  Bumblebee black holes}},}\ }\href {\doibase 10.1088/1475-7516/2023/05/027}
  {\bibfield  {journal} {\bibinfo  {journal} {Journal of Cosmology and
  Astroparticle Physics}\ }\textbf {\bibinfo {volume} {2023}},\ \bibinfo
  {pages} {027} (\bibinfo {year} {2023})},\ \Eprint
  {http://arxiv.org/abs/2303.13554} {arXiv:2303.13554} \BibitemShut {NoStop}%
\bibitem [{\citenamefont {Capozziello}\ \emph {et~al.}(2025)\citenamefont
  {Capozziello}, \citenamefont {Zare}, \citenamefont {Nieto},\ and\
  \citenamefont {Hassanabadi}}]{Capozziello2025}%
  \BibitemOpen
  \bibfield  {author} {\bibinfo {author} {\bibfnamefont {S.}~\bibnamefont
  {Capozziello}}, \bibinfo {author} {\bibfnamefont {S.}~\bibnamefont {Zare}},
  \bibinfo {author} {\bibfnamefont {L.~M.}\ \bibnamefont {Nieto}}, \ and\
  \bibinfo {author} {\bibfnamefont {H.}~\bibnamefont {Hassanabadi}},\
  }\bibfield  {title} {\enquote {\bibinfo {title} {{Modified Kerr black holes
  surrounded by dark matter spike}},}\ }\href {\doibase
  10.1016/j.dark.2025.102065} {\bibfield  {journal} {\bibinfo  {journal}
  {Physics of the Dark Universe}\ }\textbf {\bibinfo {volume} {50}},\ \bibinfo
  {pages} {102065} (\bibinfo {year} {2025})},\ \Eprint
  {http://arxiv.org/abs/2311.12896} {arXiv:2311.12896} \BibitemShut {NoStop}%
\bibitem [{\citenamefont
  {Ara\'{u}jo~Filho}(2026{\natexlab{b}})}]{AraujoNeutralRadiation2026}%
  \BibitemOpen
  \bibfield  {author} {\bibinfo {author} {\bibfnamefont {A.~A.}\ \bibnamefont
  {Ara\'{u}jo~Filho}},\ }\href {\doibase 10.48550/arXiv.2611.05676} {\enquote
  {\bibinfo {title} {{Bumblebee radiation from neutral matter around a black
  hole}},}\ } (\bibinfo {year} {2026}{\natexlab{b}}),\ \Eprint
  {http://arxiv.org/abs/2611.05676} {arXiv:2611.05676 [gr-qc]} \BibitemShut
  {NoStop}%
\bibitem [{\citenamefont {Ara{\'u}jo~Filho}\ \emph {et~al.}(2026)\citenamefont
  {Ara{\'u}jo~Filho}, \citenamefont {Siquieri}, \citenamefont {Heidari},
  \citenamefont {Bezerra},\ and\ \citenamefont
  {Santos}}]{AraujoBornInfeld2026}%
  \BibitemOpen
  \bibfield  {author} {\bibinfo {author} {\bibfnamefont {A.~A.}\ \bibnamefont
  {Ara{\'u}jo~Filho}}, \bibinfo {author} {\bibfnamefont {E.~M.}\ \bibnamefont
  {Siquieri}}, \bibinfo {author} {\bibfnamefont {N.}~\bibnamefont {Heidari}},
  \bibinfo {author} {\bibfnamefont {V.~B.}\ \bibnamefont {Bezerra}}, \ and\
  \bibinfo {author} {\bibfnamefont {A.~F.}\ \bibnamefont {Santos}},\ }\href
  {\doibase 10.48550/arXiv.2611.06659} {\enquote {\bibinfo {title}
  {{Born-Infeld black holes in bumblebee gravity}},}\ } (\bibinfo {year}
  {2026}),\ \Eprint {http://arxiv.org/abs/2611.06659} {arXiv:2611.06659
  [gr-qc]} \BibitemShut {NoStop}%
\bibitem [{\citenamefont {Fernandes}\ and\ \citenamefont
  {Cardoso}(2026)}]{FernandesCardoso2026}%
  \BibitemOpen
  \bibfield  {author} {\bibinfo {author} {\bibfnamefont {Pedro G.~S.}\
  \bibnamefont {Fernandes}}\ and\ \bibinfo {author} {\bibfnamefont {Vitor}\
  \bibnamefont {Cardoso}},\ }\href {\doibase 10.48550/arXiv.2505.00563}
  {\enquote {\bibinfo {title} {{Dark matter and modified gravity: Einstein
  clusters from a non-minimally coupled vector field}},}\ } (\bibinfo {year}
  {2026}),\ \bibinfo {note} {revised 16 April 2026},\ \Eprint
  {http://arxiv.org/abs/2505.00563} {arXiv:2505.00563 [gr-qc]} \BibitemShut
  {NoStop}%
\bibitem [{\citenamefont {Li}\ and\ \citenamefont {L\"{u}}(2026)}]{LiLu2026}%
  \BibitemOpen
  \bibfield  {author} {\bibinfo {author} {\bibfnamefont {Zhi-Chao}\
  \bibnamefont {Li}}\ and\ \bibinfo {author} {\bibfnamefont {H.}~\bibnamefont
  {L\"{u}}},\ }\bibfield  {title} {\enquote {\bibinfo {title} {{When bumblebee
  meets NLED: Lorentz-violating black holes and regular spacetimes}},}\ }\href
  {\doibase 10.1140/epjc/s10052-026-16219-5} {\bibfield  {journal} {\bibinfo
  {journal} {European Physical Journal C}\ }\textbf {\bibinfo {volume} {86}},\
  \bibinfo {pages} {959} (\bibinfo {year} {2026})}\BibitemShut {NoStop}%
\bibitem [{\citenamefont {Mart\'{i}n-Garc\'{i}a}(2008)}]{MartinGarcia2008}%
  \BibitemOpen
  \bibfield  {author} {\bibinfo {author} {\bibfnamefont {Jos\'{e}~M.}\
  \bibnamefont {Mart\'{i}n-Garc\'{i}a}},\ }\bibfield  {title} {\enquote
  {\bibinfo {title} {{xPerm: fast index canonicalization for tensor computer
  algebra}},}\ }\href {\doibase 10.1016/j.cpc.2008.05.009} {\bibfield
  {journal} {\bibinfo  {journal} {Computer Physics Communications}\ }\textbf
  {\bibinfo {volume} {179}},\ \bibinfo {pages} {597--603} (\bibinfo {year}
  {2008})},\ \Eprint {http://arxiv.org/abs/0803.0862} {arXiv:0803.0862}
  \BibitemShut {NoStop}%
\bibitem [{\citenamefont {Nutma}(2014)}]{Nutma2014}%
  \BibitemOpen
  \bibfield  {author} {\bibinfo {author} {\bibfnamefont {Teake}\ \bibnamefont
  {Nutma}},\ }\bibfield  {title} {\enquote {\bibinfo {title} {{xTras: A
  field-theory inspired xAct package for Mathematica}},}\ }\href {\doibase
  10.1016/j.cpc.2014.02.006} {\bibfield  {journal} {\bibinfo  {journal}
  {Computer Physics Communications}\ }\textbf {\bibinfo {volume} {185}},\
  \bibinfo {pages} {1719--1738} (\bibinfo {year} {2014})},\ \Eprint
  {http://arxiv.org/abs/1308.3493} {arXiv:1308.3493} \BibitemShut {NoStop}%
\bibitem [{\citenamefont {Hernquist}(1990)}]{Hernquist1990}%
  \BibitemOpen
  \bibfield  {author} {\bibinfo {author} {\bibfnamefont {Lars}\ \bibnamefont
  {Hernquist}},\ }\bibfield  {title} {\enquote {\bibinfo {title} {{An
  analytical model for spherical galaxies and bulges}},}\ }\href {\doibase
  10.1086/168845} {\bibfield  {journal} {\bibinfo  {journal} {Astrophysical
  Journal}\ }\textbf {\bibinfo {volume} {356}},\ \bibinfo {pages} {359--364}
  (\bibinfo {year} {1990})}\BibitemShut {NoStop}%
\bibitem [{\citenamefont {Jaffe}(1983)}]{Jaffe1983}%
  \BibitemOpen
  \bibfield  {author} {\bibinfo {author} {\bibfnamefont {Walter}\ \bibnamefont
  {Jaffe}},\ }\bibfield  {title} {\enquote {\bibinfo {title} {{A simple model
  for the distribution of light in spherical galaxies}},}\ }\href {\doibase
  10.1093/mnras/202.4.995} {\bibfield  {journal} {\bibinfo  {journal} {Monthly
  Notices of the Royal Astronomical Society}\ }\textbf {\bibinfo {volume}
  {202}},\ \bibinfo {pages} {995--999} (\bibinfo {year} {1983})}\BibitemShut
  {NoStop}%
\bibitem [{\citenamefont {Plummer}(1911)}]{Plummer1911}%
  \BibitemOpen
  \bibfield  {author} {\bibinfo {author} {\bibfnamefont {H.~C.}\ \bibnamefont
  {Plummer}},\ }\bibfield  {title} {\enquote {\bibinfo {title} {{On the problem
  of distribution in globular star clusters}},}\ }\href {\doibase
  10.1093/mnras/71.5.460} {\bibfield  {journal} {\bibinfo  {journal} {Monthly
  Notices of the Royal Astronomical Society}\ }\textbf {\bibinfo {volume}
  {71}},\ \bibinfo {pages} {460--470} (\bibinfo {year} {1911})}\BibitemShut
  {NoStop}%
\bibitem [{\citenamefont {Navarro}\ \emph {et~al.}(1996)\citenamefont
  {Navarro}, \citenamefont {Frenk},\ and\ \citenamefont {White}}]{NFW1996}%
  \BibitemOpen
  \bibfield  {author} {\bibinfo {author} {\bibfnamefont {Julio~F.}\
  \bibnamefont {Navarro}}, \bibinfo {author} {\bibfnamefont {Carlos~S.}\
  \bibnamefont {Frenk}}, \ and\ \bibinfo {author} {\bibfnamefont {Simon D.~M.}\
  \bibnamefont {White}},\ }\bibfield  {title} {\enquote {\bibinfo {title} {{The
  structure of cold dark matter halos}},}\ }\href {\doibase 10.1086/177173}
  {\bibfield  {journal} {\bibinfo  {journal} {Astrophysical Journal}\ }\textbf
  {\bibinfo {volume} {462}},\ \bibinfo {pages} {563--575} (\bibinfo {year}
  {1996})},\ \Eprint {http://arxiv.org/abs/astro-ph/9508025}
  {arXiv:astro-ph/9508025} \BibitemShut {NoStop}%
\bibitem [{\citenamefont {Navarro}\ \emph {et~al.}(1997)\citenamefont
  {Navarro}, \citenamefont {Frenk},\ and\ \citenamefont {White}}]{NFW1997}%
  \BibitemOpen
  \bibfield  {author} {\bibinfo {author} {\bibfnamefont {Julio~F.}\
  \bibnamefont {Navarro}}, \bibinfo {author} {\bibfnamefont {Carlos~S.}\
  \bibnamefont {Frenk}}, \ and\ \bibinfo {author} {\bibfnamefont {Simon D.~M.}\
  \bibnamefont {White}},\ }\bibfield  {title} {\enquote {\bibinfo {title} {{A
  universal density profile from hierarchical clustering}},}\ }\href {\doibase
  10.1086/304888} {\bibfield  {journal} {\bibinfo  {journal} {Astrophysical
  Journal}\ }\textbf {\bibinfo {volume} {490}},\ \bibinfo {pages} {493--508}
  (\bibinfo {year} {1997})},\ \Eprint {http://arxiv.org/abs/astro-ph/9611107}
  {arXiv:astro-ph/9611107} \BibitemShut {NoStop}%
\bibitem [{\citenamefont {Moore}\ \emph {et~al.}(1999)\citenamefont {Moore},
  \citenamefont {Quinn}, \citenamefont {Governato}, \citenamefont {Stadel},\
  and\ \citenamefont {Lake}}]{Moore1999}%
  \BibitemOpen
  \bibfield  {author} {\bibinfo {author} {\bibfnamefont {Ben}\ \bibnamefont
  {Moore}}, \bibinfo {author} {\bibfnamefont {Tom}\ \bibnamefont {Quinn}},
  \bibinfo {author} {\bibfnamefont {Fabio}\ \bibnamefont {Governato}}, \bibinfo
  {author} {\bibfnamefont {Joachim}\ \bibnamefont {Stadel}}, \ and\ \bibinfo
  {author} {\bibfnamefont {George}\ \bibnamefont {Lake}},\ }\bibfield  {title}
  {\enquote {\bibinfo {title} {{Cold collapse and the core catastrophe}},}\
  }\href {\doibase 10.1046/j.1365-8711.1999.03039.x} {\bibfield  {journal}
  {\bibinfo  {journal} {Monthly Notices of the Royal Astronomical Society}\
  }\textbf {\bibinfo {volume} {310}},\ \bibinfo {pages} {1147--1152} (\bibinfo
  {year} {1999})},\ \Eprint {http://arxiv.org/abs/astro-ph/9903164}
  {arXiv:astro-ph/9903164} \BibitemShut {NoStop}%
\bibitem [{\citenamefont {King}(1962)}]{King1962}%
  \BibitemOpen
  \bibfield  {author} {\bibinfo {author} {\bibfnamefont {Ivan}\ \bibnamefont
  {King}},\ }\bibfield  {title} {\enquote {\bibinfo {title} {{The structure of
  star clusters. I. An empirical density law}},}\ }\href {\doibase
  10.1086/108756} {\bibfield  {journal} {\bibinfo  {journal} {Astronomical
  Journal}\ }\textbf {\bibinfo {volume} {67}},\ \bibinfo {pages} {471--485}
  (\bibinfo {year} {1962})}\BibitemShut {NoStop}%
\bibitem [{\citenamefont {Miki}\ and\ \citenamefont
  {Umemura}(2018)}]{MikiUmemura2018}%
  \BibitemOpen
  \bibfield  {author} {\bibinfo {author} {\bibfnamefont {Yohei}\ \bibnamefont
  {Miki}}\ and\ \bibinfo {author} {\bibfnamefont {Masayuki}\ \bibnamefont
  {Umemura}},\ }\bibfield  {title} {\enquote {\bibinfo {title} {{MAGI:
  many-component galaxy initializer}},}\ }\href {\doibase
  10.1093/mnras/stx3327} {\bibfield  {journal} {\bibinfo  {journal} {Monthly
  Notices of the Royal Astronomical Society}\ }\textbf {\bibinfo {volume}
  {475}},\ \bibinfo {pages} {2269--2281} (\bibinfo {year} {2018})}\BibitemShut
  {NoStop}%
\bibitem [{\citenamefont {King}(1966)}]{King1966}%
  \BibitemOpen
  \bibfield  {author} {\bibinfo {author} {\bibfnamefont {Ivan~R.}\ \bibnamefont
  {King}},\ }\bibfield  {title} {\enquote {\bibinfo {title} {{The structure of
  star clusters. III. Some simple dynamical models}},}\ }\href {\doibase
  10.1086/109857} {\bibfield  {journal} {\bibinfo  {journal} {Astronomical
  Journal}\ }\textbf {\bibinfo {volume} {71}},\ \bibinfo {pages} {64--75}
  (\bibinfo {year} {1966})}\BibitemShut {NoStop}%
\bibitem [{\citenamefont {Begeman}\ \emph {et~al.}(1991)\citenamefont
  {Begeman}, \citenamefont {Broeils},\ and\ \citenamefont
  {Sanders}}]{Begeman1991}%
  \BibitemOpen
  \bibfield  {author} {\bibinfo {author} {\bibfnamefont {K.~G.}\ \bibnamefont
  {Begeman}}, \bibinfo {author} {\bibfnamefont {A.~H.}\ \bibnamefont
  {Broeils}}, \ and\ \bibinfo {author} {\bibfnamefont {R.~H.}\ \bibnamefont
  {Sanders}},\ }\bibfield  {title} {\enquote {\bibinfo {title} {{Extended
  rotation curves of spiral galaxies: dark haloes and modified dynamics}},}\
  }\href {\doibase 10.1093/mnras/249.3.523} {\bibfield  {journal} {\bibinfo
  {journal} {Monthly Notices of the Royal Astronomical Society}\ }\textbf
  {\bibinfo {volume} {249}},\ \bibinfo {pages} {523--537} (\bibinfo {year}
  {1991})}\BibitemShut {NoStop}%
\bibitem [{\citenamefont {Burkert}(1995)}]{Burkert1995}%
  \BibitemOpen
  \bibfield  {author} {\bibinfo {author} {\bibfnamefont {Andreas}\ \bibnamefont
  {Burkert}},\ }\bibfield  {title} {\enquote {\bibinfo {title} {{The structure
  of dark matter halos in dwarf galaxies}},}\ }\href {\doibase 10.1086/309560}
  {\bibfield  {journal} {\bibinfo  {journal} {Astrophysical Journal Letters}\
  }\textbf {\bibinfo {volume} {447}},\ \bibinfo {pages} {L25--L28} (\bibinfo
  {year} {1995})},\ \Eprint {http://arxiv.org/abs/astro-ph/9504041}
  {arXiv:astro-ph/9504041} \BibitemShut {NoStop}%
\bibitem [{\citenamefont {Merritt}\ \emph {et~al.}(2006)\citenamefont
  {Merritt}, \citenamefont {Graham}, \citenamefont {Moore}, \citenamefont
  {Diemand},\ and\ \citenamefont {Terzi\'{c}}}]{Merritt2006}%
  \BibitemOpen
  \bibfield  {author} {\bibinfo {author} {\bibfnamefont {David}\ \bibnamefont
  {Merritt}}, \bibinfo {author} {\bibfnamefont {Alister~W.}\ \bibnamefont
  {Graham}}, \bibinfo {author} {\bibfnamefont {Ben}\ \bibnamefont {Moore}},
  \bibinfo {author} {\bibfnamefont {J\"{u}rg}\ \bibnamefont {Diemand}}, \ and\
  \bibinfo {author} {\bibfnamefont {Balsa}\ \bibnamefont {Terzi\'{c}}},\
  }\bibfield  {title} {\enquote {\bibinfo {title} {{Empirical models for dark
  matter halos. I. Nonparametric construction of density profiles and
  comparison with parametric models}},}\ }\href {\doibase 10.1086/508988}
  {\bibfield  {journal} {\bibinfo  {journal} {Astronomical Journal}\ }\textbf
  {\bibinfo {volume} {132}},\ \bibinfo {pages} {2685--2700} (\bibinfo {year}
  {2006})},\ \Eprint {http://arxiv.org/abs/astro-ph/0509417}
  {arXiv:astro-ph/0509417} \BibitemShut {NoStop}%
\bibitem [{\citenamefont {Israel}(1966)}]{Israel1966}%
  \BibitemOpen
  \bibfield  {author} {\bibinfo {author} {\bibfnamefont {W.}~\bibnamefont
  {Israel}},\ }\bibfield  {title} {\enquote {\bibinfo {title} {{Singular
  hypersurfaces and thin shells in general relativity}},}\ }\href {\doibase
  10.1007/BF02710419} {\bibfield  {journal} {\bibinfo  {journal} {Il Nuovo
  Cimento B}\ }\textbf {\bibinfo {volume} {44}},\ \bibinfo {pages} {1--14}
  (\bibinfo {year} {1966})}\BibitemShut {NoStop}%
\bibitem [{\citenamefont {Bardeen}\ \emph {et~al.}(1973)\citenamefont
  {Bardeen}, \citenamefont {Carter},\ and\ \citenamefont
  {Hawking}}]{BardeenCarterHawking1973}%
  \BibitemOpen
  \bibfield  {author} {\bibinfo {author} {\bibfnamefont {J.~M.}\ \bibnamefont
  {Bardeen}}, \bibinfo {author} {\bibfnamefont {B.}~\bibnamefont {Carter}}, \
  and\ \bibinfo {author} {\bibfnamefont {S.~W.}\ \bibnamefont {Hawking}},\
  }\bibfield  {title} {\enquote {\bibinfo {title} {{The four laws of black hole
  mechanics}},}\ }\href {\doibase 10.1007/BF01645742} {\bibfield  {journal}
  {\bibinfo  {journal} {Communications in Mathematical Physics}\ }\textbf
  {\bibinfo {volume} {31}},\ \bibinfo {pages} {161--170} (\bibinfo {year}
  {1973})}\BibitemShut {NoStop}%
\bibitem [{\citenamefont {Hawking}(1975)}]{Hawking1975}%
  \BibitemOpen
  \bibfield  {author} {\bibinfo {author} {\bibfnamefont {S.~W.}\ \bibnamefont
  {Hawking}},\ }\bibfield  {title} {\enquote {\bibinfo {title} {{Particle
  creation by black holes}},}\ }\href {\doibase 10.1007/BF02345020} {\bibfield
  {journal} {\bibinfo  {journal} {Communications in Mathematical Physics}\
  }\textbf {\bibinfo {volume} {43}},\ \bibinfo {pages} {199--220} (\bibinfo
  {year} {1975})}\BibitemShut {NoStop}%
\bibitem [{\citenamefont {Yang}\ and\ \citenamefont
  {L{\"u}}(2020)}]{YangLu2020Halo}%
  \BibitemOpen
  \bibfield  {author} {\bibinfo {author} {\bibfnamefont {Run-Qiu}\ \bibnamefont
  {Yang}}\ and\ \bibinfo {author} {\bibfnamefont {H.}~\bibnamefont {L{\"u}}},\
  }\bibfield  {title} {\enquote {\bibinfo {title} {{Universal bounds on the
  size of a black hole}},}\ }\href {\doibase 10.1140/epjc/s10052-020-08521-7}
  {\bibfield  {journal} {\bibinfo  {journal} {European Physical Journal C}\
  }\textbf {\bibinfo {volume} {80}},\ \bibinfo {pages} {949} (\bibinfo {year}
  {2020})}\BibitemShut {NoStop}%
\bibitem [{\citenamefont {Srivastava}\ \emph {et~al.}(2018)\citenamefont
  {Srivastava}, \citenamefont {Saxena},\ and\ \citenamefont
  {Parmar}}]{Srivastava2018IH}%
  \BibitemOpen
  \bibfield  {author} {\bibinfo {author} {\bibfnamefont {H.~M.}\ \bibnamefont
  {Srivastava}}, \bibinfo {author} {\bibfnamefont {R.~K.}\ \bibnamefont
  {Saxena}}, \ and\ \bibinfo {author} {\bibfnamefont {R.~K.}\ \bibnamefont
  {Parmar}},\ }\bibfield  {title} {\enquote {\bibinfo {title} {Some families of
  the incomplete {$H$}-functions and the incomplete {$\overline{H}$}-functions
  and associated integral transforms and operators of fractional calculus with
  applications},}\ }\href {\doibase 10.1134/S1061920818010119} {\bibfield
  {journal} {\bibinfo  {journal} {Russ. J. Math. Phys.}\ }\textbf {\bibinfo
  {volume} {25}},\ \bibinfo {pages} {116--138} (\bibinfo {year}
  {2018})}\BibitemShut {NoStop}%
\bibitem [{\citenamefont {Senjaya}(2026)}]{SenjayaHernquist2026}%
  \BibitemOpen
  \bibfield  {author} {\bibinfo {author} {\bibfnamefont {David}\ \bibnamefont
  {Senjaya}},\ }\bibfield  {title} {\enquote {\bibinfo {title} {{Hernquist dark
  matter halo: New self-consistent black hole exact solution of Einstein
  equation, optical and ringing signatures and thermodynamics}},}\ }\href
  {\doibase 10.1088/1674-1137/ae8824} {\bibfield  {journal} {\bibinfo
  {journal} {Chinese Physics C}\ }\textbf {\bibinfo {volume} {50}},\ \bibinfo
  {pages} {105105} (\bibinfo {year} {2026})}\BibitemShut {NoStop}%
\bibitem [{\citenamefont {Hassanabadi}\ \emph {et~al.}(2026)\citenamefont
  {Hassanabadi}, \citenamefont {Chen}, \citenamefont {Zare},\ and\
  \citenamefont {Perlick}}]{HassanabadiChenZarePerlick2026}%
  \BibitemOpen
  \bibfield  {author} {\bibinfo {author} {\bibfnamefont {Hassan}\ \bibnamefont
  {Hassanabadi}}, \bibinfo {author} {\bibfnamefont {Che-Yu}\ \bibnamefont
  {Chen}}, \bibinfo {author} {\bibfnamefont {Soroush}\ \bibnamefont {Zare}}, \
  and\ \bibinfo {author} {\bibfnamefont {Volker}\ \bibnamefont {Perlick}},\
  }\href@noop {} {\enquote {\bibinfo {title} {{Imprints of core/cusp dark
  matter distributions on black hole signatures in galaxies}},}\ } (\bibinfo
  {year} {2026}),\ \Eprint {http://arxiv.org/abs/2608.11430} {arXiv:2608.11430}
  \BibitemShut {NoStop}%
\bibitem [{\citenamefont {Senjaya}\ and\ \citenamefont
  {Sereewat}(2026)}]{SenjayaSereewat2026}%
  \BibitemOpen
  \bibfield  {author} {\bibinfo {author} {\bibfnamefont {David}\ \bibnamefont
  {Senjaya}}\ and\ \bibinfo {author} {\bibfnamefont {Phongsakorn}\ \bibnamefont
  {Sereewat}},\ }\bibfield  {title} {\enquote {\bibinfo {title} {{Black hole in
  cored Plummer dark matter environment: Novel solution, light ring, shadow,
  lensing, Lyapunov exponent, eikonal quasinormal modes and
  thermodynamics-phase transition}},}\ }\href {\doibase
  10.1016/j.dark.2026.102264} {\bibfield  {journal} {\bibinfo  {journal}
  {Physics of the Dark Universe}\ }\textbf {\bibinfo {volume} {52}},\ \bibinfo
  {pages} {102264} (\bibinfo {year} {2026})}\BibitemShut {NoStop}%
\bibitem [{\citenamefont {Al-Badawi}\ and\ \citenamefont
  {Ahmed}(2026)}]{AlBadawiAhmed2026}%
  \BibitemOpen
  \bibfield  {author} {\bibinfo {author} {\bibfnamefont {A.}~\bibnamefont
  {Al-Badawi}}\ and\ \bibinfo {author} {\bibfnamefont {Faizuddin}\ \bibnamefont
  {Ahmed}},\ }\bibfield  {title} {\enquote {\bibinfo {title} {{Spherically
  symmetric black hole with King dark matter halo}},}\ }\href {\doibase
  10.1140/epjc/s10052-026-15361-4} {\bibfield  {journal} {\bibinfo  {journal}
  {European Physical Journal C}\ }\textbf {\bibinfo {volume} {86}},\ \bibinfo
  {pages} {139} (\bibinfo {year} {2026})}\BibitemShut {NoStop}%
\bibitem [{\citenamefont {Yang}\ \emph {et~al.}(2024)\citenamefont {Yang},
  \citenamefont {Liu}, \citenamefont {{\"O}vg{\"u}n}, \citenamefont
  {Lambiase},\ and\ \citenamefont {Long}}]{Yang2024}%
  \BibitemOpen
  \bibfield  {author} {\bibinfo {author} {\bibfnamefont {Yi}~\bibnamefont
  {Yang}}, \bibinfo {author} {\bibfnamefont {Dong}\ \bibnamefont {Liu}},
  \bibinfo {author} {\bibfnamefont {Ali}\ \bibnamefont {{\"O}vg{\"u}n}},
  \bibinfo {author} {\bibfnamefont {Gaetano}\ \bibnamefont {Lambiase}}, \ and\
  \bibinfo {author} {\bibfnamefont {Zheng-Wen}\ \bibnamefont {Long}},\
  }\bibfield  {title} {\enquote {\bibinfo {title} {{Black hole surrounded by
  the pseudo-isothermal dark matter halo}},}\ }\href {\doibase
  10.1140/epjc/s10052-024-12412-6} {\bibfield  {journal} {\bibinfo  {journal}
  {European Physical Journal C}\ }\textbf {\bibinfo {volume} {84}},\ \bibinfo
  {pages} {63} (\bibinfo {year} {2024})}\BibitemShut {NoStop}%
\bibitem [{\citenamefont {Lauricella}(1893)}]{Lauricella1893}%
  \BibitemOpen
  \bibfield  {author} {\bibinfo {author} {\bibfnamefont {G.}~\bibnamefont
  {Lauricella}},\ }\bibfield  {title} {\enquote {\bibinfo {title} {{Sulle
  funzioni ipergeometriche a pi{\`u} variabili}},}\ }\href {\doibase
  10.1007/BF03012437} {\bibfield  {journal} {\bibinfo  {journal} {Rendiconti
  del Circolo Matematico di Palermo}\ }\textbf {\bibinfo {volume} {7}},\
  \bibinfo {pages} {111--158} (\bibinfo {year} {1893})}\BibitemShut {NoStop}%
\bibitem [{\citenamefont {Bezrodnykh}(2018)}]{Bezrodnykh2018}%
  \BibitemOpen
  \bibfield  {author} {\bibinfo {author} {\bibfnamefont {S.~I.}\ \bibnamefont
  {Bezrodnykh}},\ }\bibfield  {title} {\enquote {\bibinfo {title} {{The
  Lauricella hypergeometric function $F_D^{(N)}$, the Riemann--Hilbert problem,
  and some applications}},}\ }\href {\doibase 10.1070/RM9841} {\bibfield
  {journal} {\bibinfo  {journal} {Russian Mathematical Surveys}\ }\textbf
  {\bibinfo {volume} {73}},\ \bibinfo {pages} {941--1031} (\bibinfo {year}
  {2018})}\BibitemShut {NoStop}%
\bibitem [{\citenamefont {Dehnen}(1993)}]{Dehnen1993}%
  \BibitemOpen
  \bibfield  {author} {\bibinfo {author} {\bibfnamefont {Walter}\ \bibnamefont
  {Dehnen}},\ }\bibfield  {title} {\enquote {\bibinfo {title} {{A family of
  potential-density pairs for spherical galaxies and bulges}},}\ }\href
  {\doibase 10.1093/mnras/265.1.250} {\bibfield  {journal} {\bibinfo  {journal}
  {Monthly Notices of the Royal Astronomical Society}\ }\textbf {\bibinfo
  {volume} {265}},\ \bibinfo {pages} {250--256} (\bibinfo {year}
  {1993})}\BibitemShut {NoStop}%
\bibitem [{\citenamefont {Zhao}(1996)}]{Zhao1996}%
  \BibitemOpen
  \bibfield  {author} {\bibinfo {author} {\bibfnamefont {HongSheng}\
  \bibnamefont {Zhao}},\ }\bibfield  {title} {\enquote {\bibinfo {title}
  {{Analytical models for galactic nuclei}},}\ }\href {\doibase
  10.1093/mnras/278.2.488} {\bibfield  {journal} {\bibinfo  {journal} {Monthly
  Notices of the Royal Astronomical Society}\ }\textbf {\bibinfo {volume}
  {278}},\ \bibinfo {pages} {488--496} (\bibinfo {year} {1996})},\ \Eprint
  {http://arxiv.org/abs/astro-ph/9509122} {arXiv:astro-ph/9509122} \BibitemShut
  {NoStop}%
\end{thebibliography}%
\end{document}